\documentclass[sigconf,nonacm]{acmart}
\setcopyright{none}
\renewcommand\footnotetextcopyrightpermission[1]{}

\usepackage{booktabs}
\usepackage{tabularx}
\usepackage{fontawesome5}
\usepackage{graphicx}
\usepackage{subcaption}
\usepackage{amsfonts}
\usepackage{booktabs,multirow,longtable}

\begin{document}

\title{Can AI Reduce Risk in Anticipatory Medium-Term Quantitative Trading?}

\author{Yue Deng
\href{https://www.linkedin.com/in/yue-deng-b79943320/}{\faIcon{linkedin}}\,
  \href{https://scholar.google.com/citations?hl=en&user=UX_SMSAAAAAJ}{\faIcon{graduation-cap}}
}
\email{dengyue1@msu.edu}
\orcid{0000-0002-8263-1871}
% \correspondingauthor
% \authornotemark[1]
\affiliation{%
  \institution{Michigan State University}
  \city{East Lansing}
  \state{Michigan}
  \country{USA}
}

\begin{abstract}
% This work studies anticipatory medium-term quantitative trading. 
Anticipatory trading aims to buy or sell stocks near potential price turning points to maximize returns or minimize losses in the future, while medium-term holding periods help reduce exposure to unexpected market shocks through timely profit-taking and stop-loss, with lower execution costs than high-frequency trading. However, anticipatory trading is usually riskier because stock prices may continue moving against expectations rather than reversing. To address this challenge, this work develops a two-stage meta-labeling framework that supports transparent market entry decisions and identifies trading opportunities with lower risk. In the primary stage, interpretable event construction methods based on technical indicators, statistical signals, and market microstructure measures are proposed to identify candidate market entries near potential price turning points. In the secondary stage, learning-based (i.e., AI-driven) approaches determine whether each candidate entry should be taken or passed, considering predefined return targets and holding-period constraints. In practice, the proposed approach aims to better manage the trade-off between returns and risk while minimizing large drawdowns caused by unexpected market shocks.
\end{abstract}


\maketitle

\section{Introduction}
\label{sec：Introduction}

Learning-based financial time-series forecasting has become increasingly useful in quantitative trading~\cite{de2018advances, yang2020qlib, jiang2021applications, kumbure2022machine, sun2023trademaster, cao2025deep, hua2026agentic} by capturing nonlinear, high-order patterns in historical market data to predict future price movements. However, it remains challenging due to the non-stationarity, low signal-to-noise ratio, and high volatility of market data~\cite{isufaj2026two}. For models trained on such data, forecasting errors can arise from three sources~\cite{de2018advances}: \textit{bias} caused by simplified assumptions about complex market evolution, \textit{variance} caused by model sensitivity to small perturbations in historical market data, and \textit{noise} arising from unexpected market shocks and random fluctuations. These challenges can increase the risk of underfitting or overfitting historical market data, limiting model generalization under out-of-distribution (OOD) market conditions in live trading. In rare cases, such generalization failures may result in severe trading losses.

\begin{figure}[tb]
\centering
\begin{subfigure}{0.49\columnwidth}
    \centering
    \includegraphics[width=\linewidth]{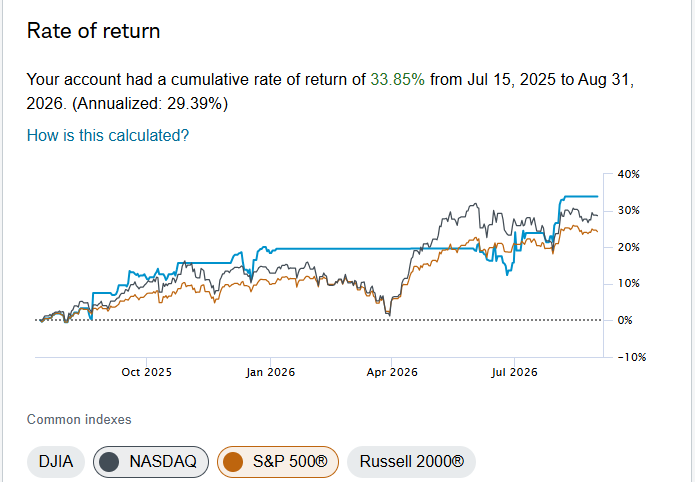}
    % \caption{My history}
\end{subfigure}
\hfill
\begin{subfigure}{0.49\columnwidth}
    \centering
    \includegraphics[width=\linewidth]{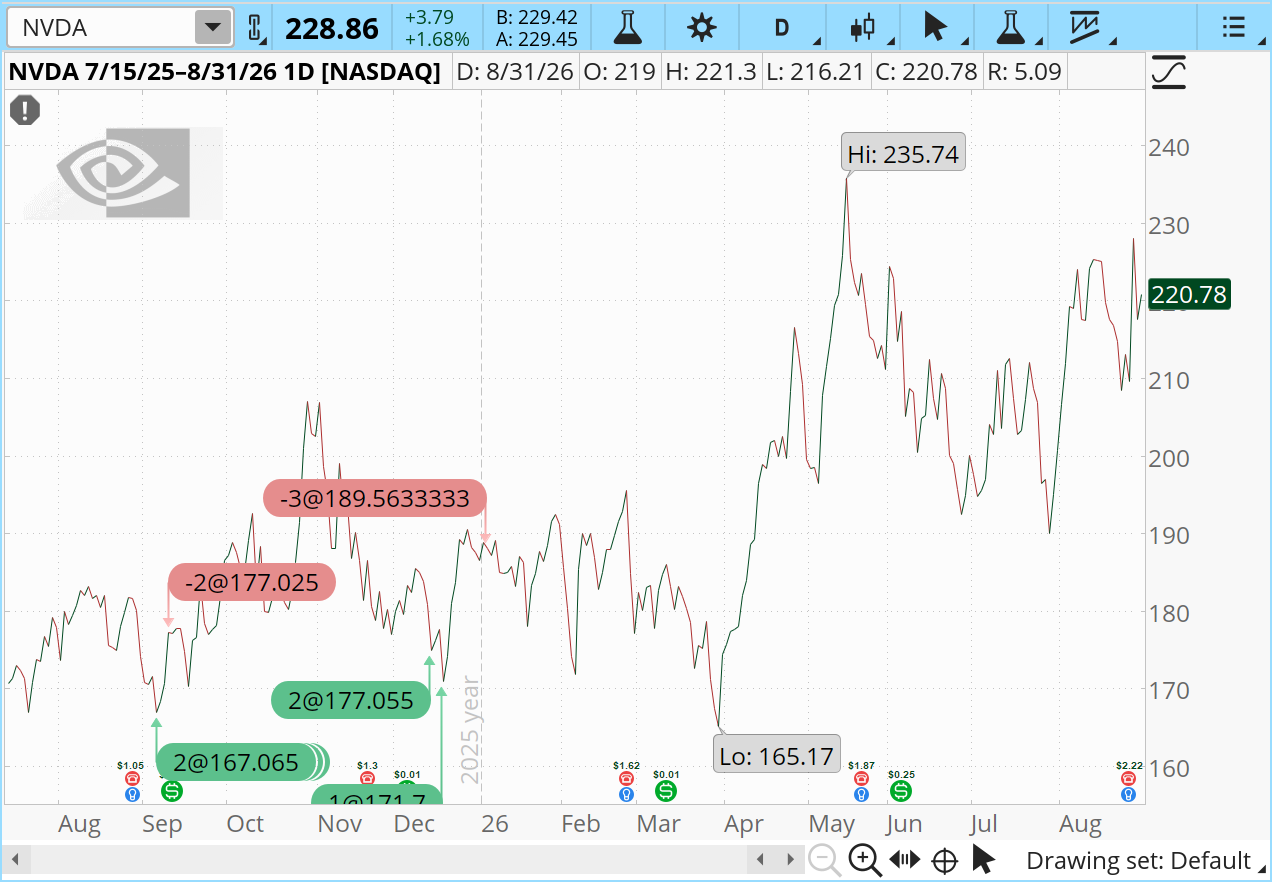}
    % \caption{NVDA}
\end{subfigure}
\begin{subfigure}{0.49\columnwidth}
    \centering
    \includegraphics[width=\linewidth]{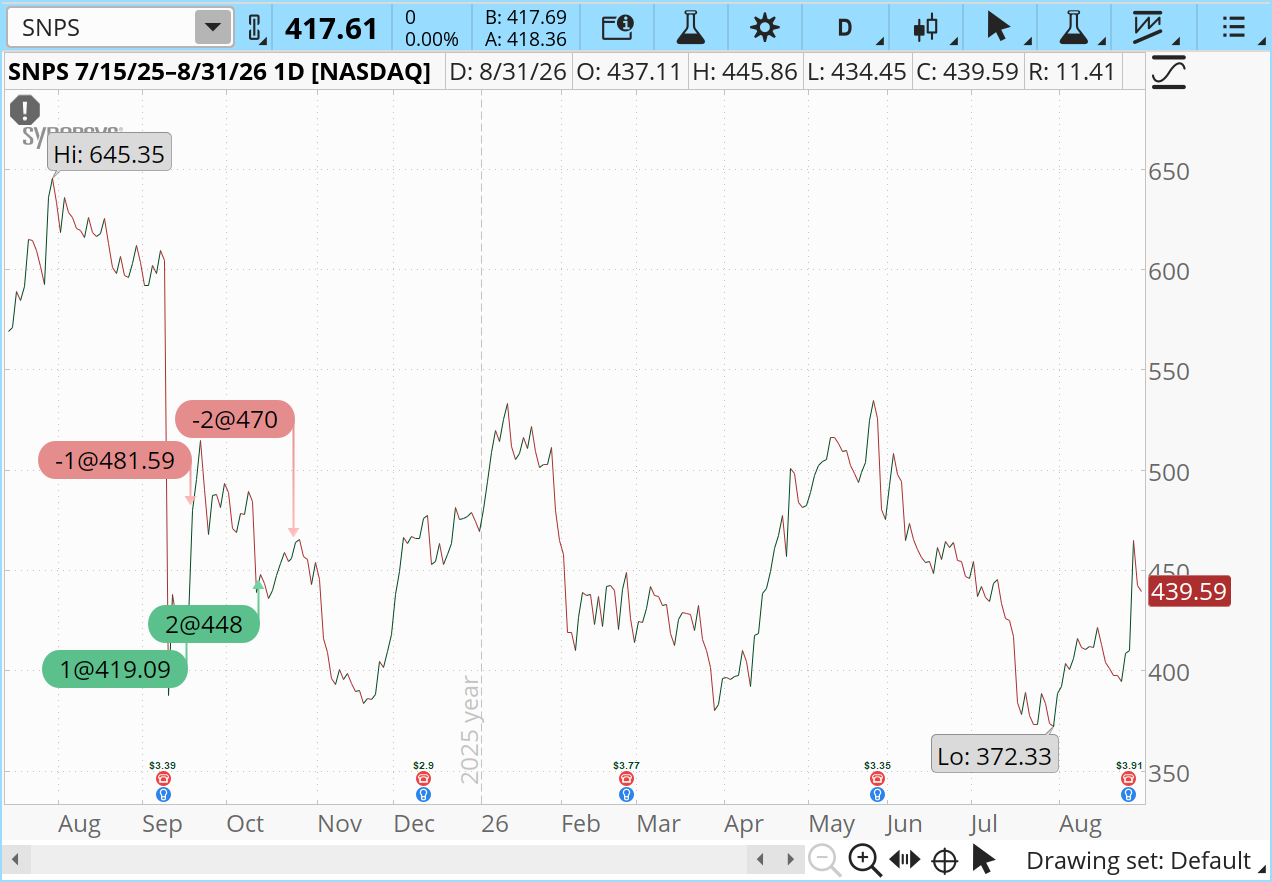}
    % \caption{SNPS}
\end{subfigure}
\hfill
\begin{subfigure}{0.49\columnwidth}
    \centering
    \includegraphics[width=\linewidth]{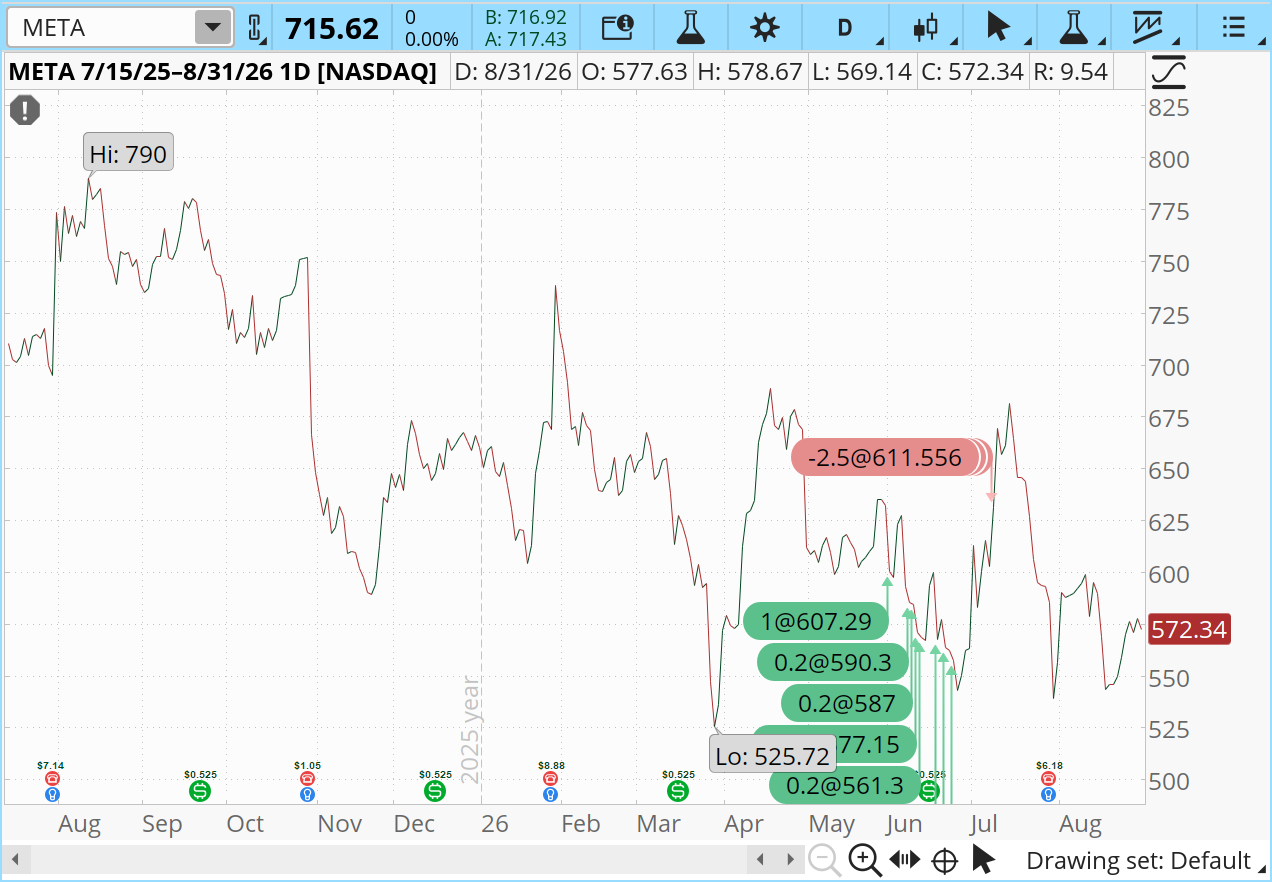}
    % \caption{META}
\end{subfigure}
\begin{subfigure}{0.49\columnwidth}
    \centering
    \includegraphics[width=\linewidth]{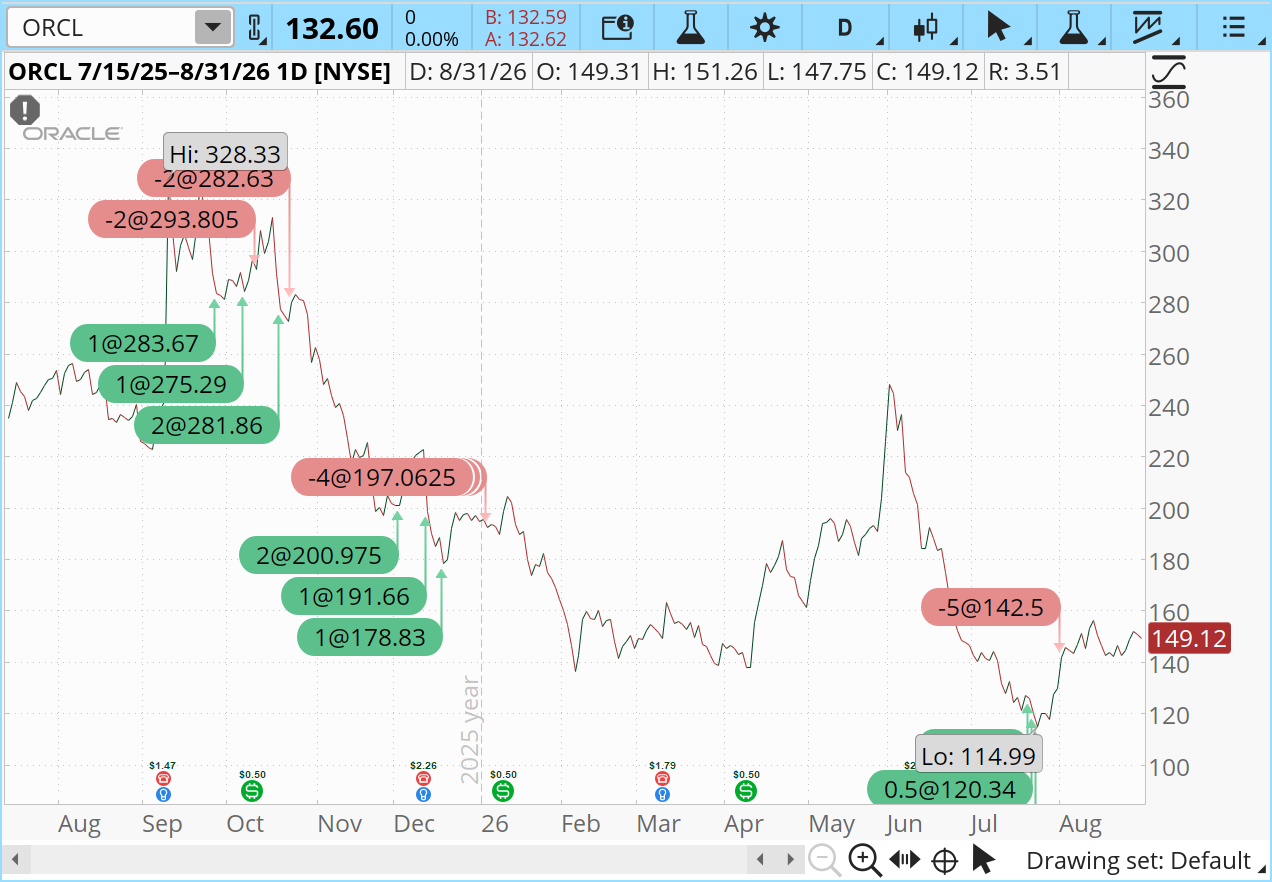}
    % \caption{ORCL}
\end{subfigure}
\hfill
\begin{subfigure}{0.49\columnwidth}
    \centering
    \includegraphics[width=\linewidth]{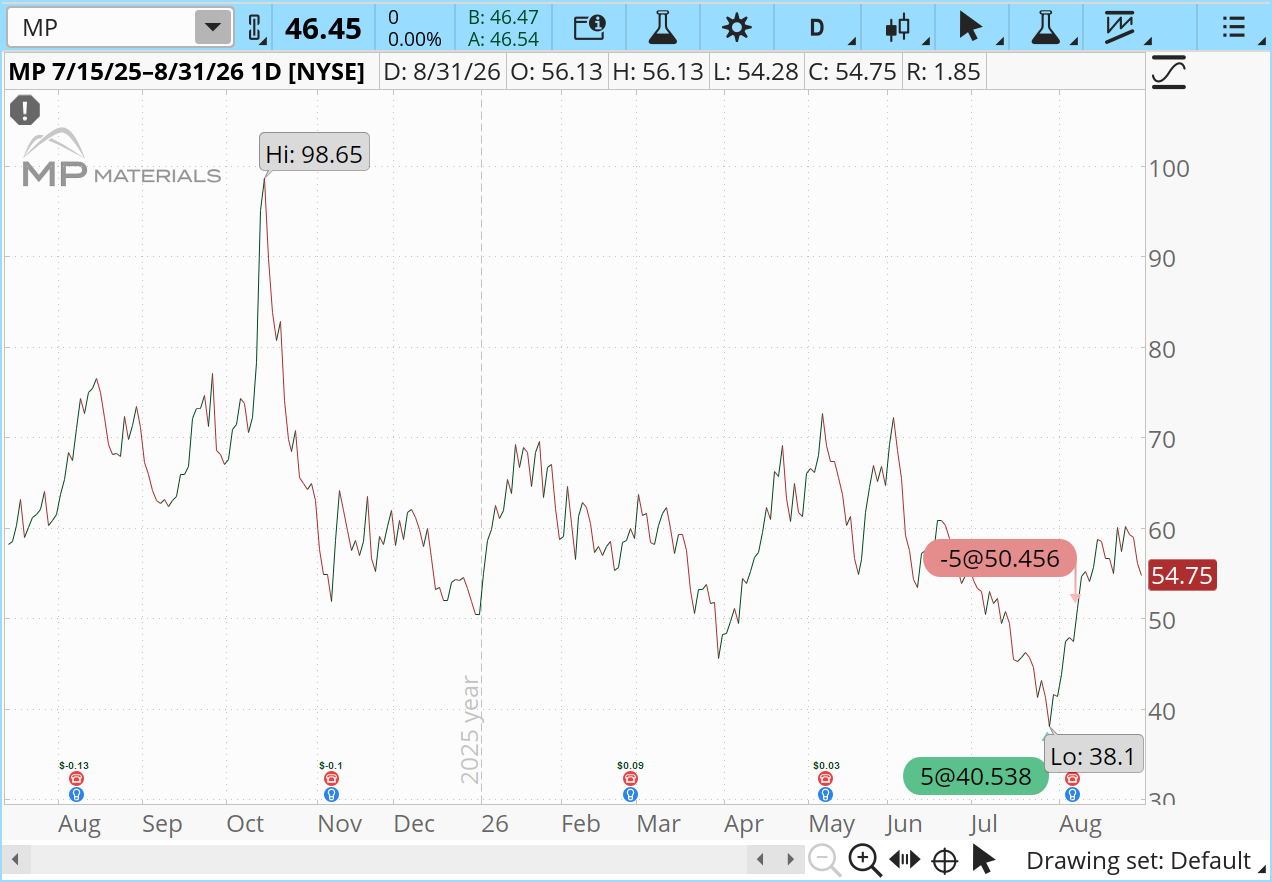}
    % \caption{MP}
\end{subfigure}
\begin{subfigure}{0.49\columnwidth}
    \centering
    \includegraphics[width=\linewidth]{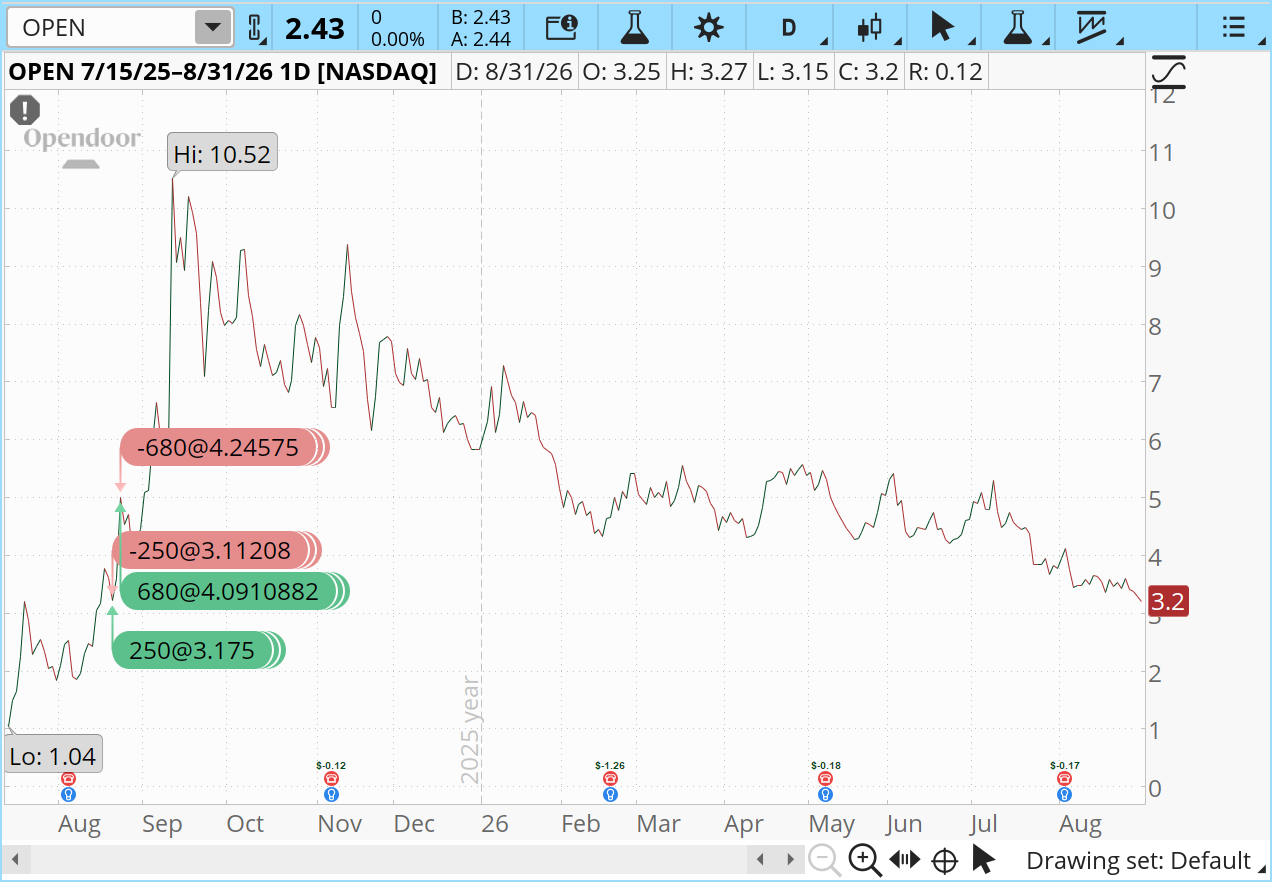}
    % \caption{OPEN}
\end{subfigure}
\hfill
\begin{subfigure}{0.49\columnwidth}
    \centering
    \includegraphics[width=\linewidth]{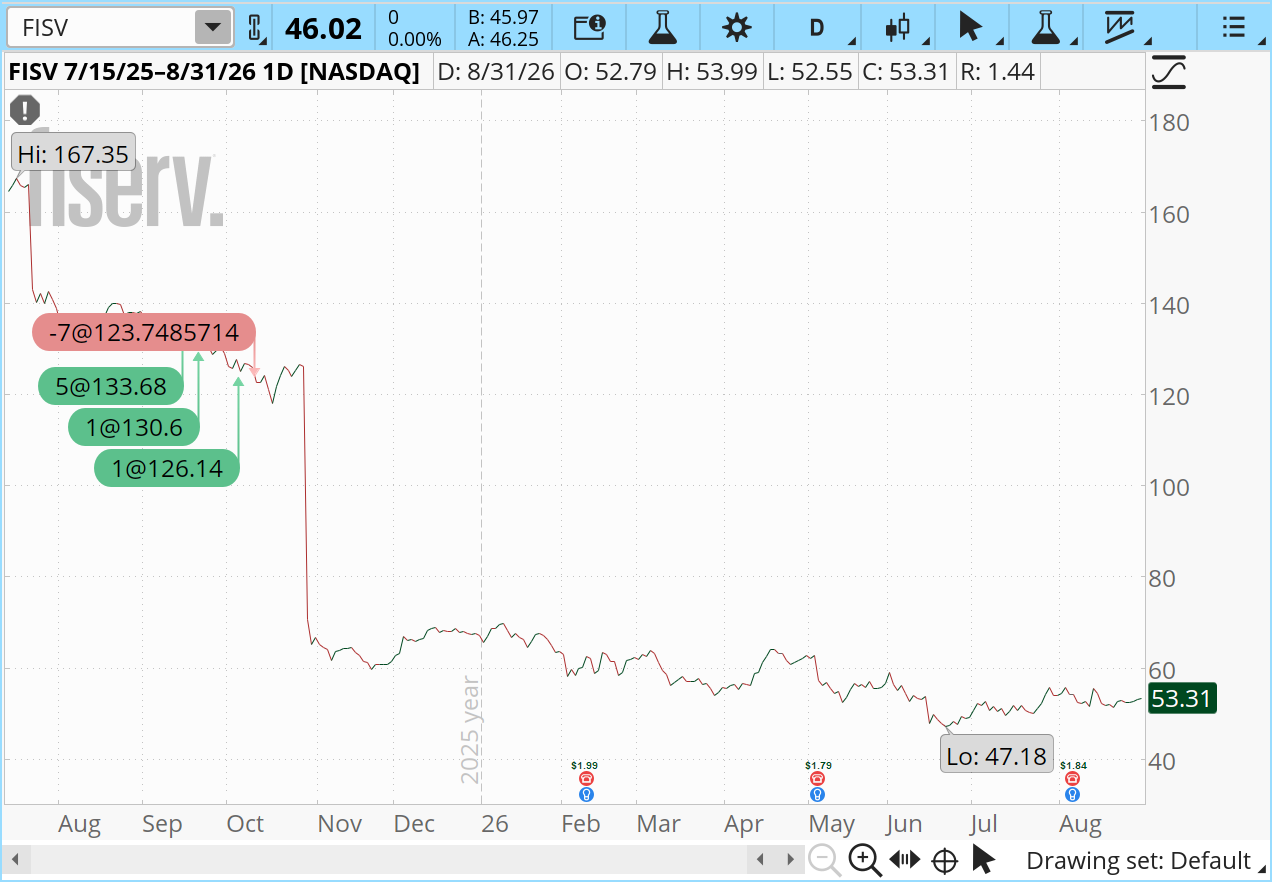}
    % \caption{FISV}
\end{subfigure}
\caption{
% \textbf{Portfolio performance with the anticipatory medium-term trading approach proposed in this work.} 
The upper-left panel reports cumulative returns from July 15, 2025 to August 31, 2026, as reported by \textit{Charles Schwab}'s portfolio performance tool.
The blue, black, and orange lines represent the returns of the self-directed investment account managed using the proposed approach, NASDAQ, and S\&P~500 benchmarks, respectively. 
% Anticipatory trading helps trade near market turning points to maximize returns and minimize losses, while medium-term holding periods reduce exposure to unexpected market shocks, as shown by the account's smaller drawdown during the major market decline around April 2026. 
The remaining panels show trading executions in several instruments. Green and red labels indicate buy and sell executions, respectively, and $\text{shares}@\text{price}$ indicates the daily order quantity and execution price.}
\label{fig:my_example}
\end{figure}

To address these challenges, this work is grounded in two principles. First, rather than solely praying for black-box learning models to fit market data and generalize well magically, 
% through brute-force trial-and-error tuning, 
interpretable trading strategies from hands-on experience should be incorporated into modeling to improve decision transparency and generalizability. Second, inspired by Deng et al.~\cite{deng2024unraveling}, future return extrema, defined as the maximum potential gains or losses over a future horizon, are hypothesized to be intrinsically related to patterns in historical extreme price movements, such as panic selling or euphoric buying. Focusing on this relationship may help reduce the contribution of market noise and improve prediction robustness~\cite{han2024selective}.
Building on these principles, this work focuses on anticipatory medium-term quantitative trading, aiming to identify interpretable market entries 
% that maximize future returns 
% before price reversals are confidently confirmed
with lower risk.

\textit{Meta labeling}~\cite{de2018advances} provides a two-stage framework for achieving these goals. Typically, this approach first fits a primary model that signals trading directions (e.g., buy long or sell short) with an emphasis on high recall, and then corrects its low precision with a secondary model that filters out false-positive signals. 
Built upon this framework, this work proposes interpretable event construction methods as the primary stage. The constructed events aim to signal market entries near potential price turning points. 
However, anticipatory trading usually has greater risk, and traders often rely on individual experiences to determine whether a given opportunity is likely to succeed or not~\cite{sang2019improving}. 
To reduce this reliance on subjective judgment, this work proposes a learning-based framework 
% established on a mixture of experts 
as the secondary stage to classify whether a candidate market entry should be taken or passed, constrained by target returns and holding periods. It is expected to learn complex, hidden market patterns that may be difficult for human traders to recognize and leverage them to estimate trading risks.

The proposed approach in this work differs from existing meta-labeling-based methods in several aspects. First, at the primary stage, some works do not explicitly identify market entries but instead use daily closing prices to learn directional predictions~\cite{sang2019improving, isufaj2026two, cagliero2023shortlisting, han2024selective, liu2025llm, zheng2026factormoe}. Such approaches are susceptible to the low signal-to-noise ratio of market data, potentially generating frequent false-positive signals and increasing trading risks. Other works employ time-series foundation models or automated factor-discovery methods to identify trading signals and determine market entries~\cite{cagliero2023shortlisting, han2024selective, isufaj2026two, zheng2026factormoe}. However, these learning-based primary models may reduce decision transparency while propagating model-specific biases into the secondary meta-labeling stage, increasing uncontrollable trading risks. In contrast, this work proposes interpretable event construction to identify candidate market entries, improving decision transparency. Second, while several works construct market entries based on trend-following (right-side) events~\cite{sang2019improving, joubert2022meta, meyer2022meta, thumm2023ensemble}, this work focuses on anticipatory (left-side) trading near potential market turning points. Such extrema help reduce the contribution of regular market noise and thus improve prediction robustness~\cite{han2024selective}. Although anticipatory trading has been explored in high-frequency pairs trading~\cite{hadad2024machine}, its application to medium-term quantitative trading remains relatively underexplored. 
% Moreover, unlike studies relying on synthetic market data~\cite{joubert2022meta, meyer2022meta, thumm2023ensemble}, this work targets live-trading applications using real-world stock market data. 
A more detailed comparison with related works is provided in Appendix~\ref{appendix：Related Works}.

Altogether, the proposed approach in this work offers several advantages: interpretable market entry events improve decision transparency; trading near extrema (i.e., potential price turning points) helps reduce the contribution of regular market noise and therefore improve prediction robustness; and learning-based (i.e., AI-driven) meta-labeling helps identify lower-risk trading opportunities by recognizing complex, hidden market patterns. Eventually, the goal of this approach is to help buy stocks near local lows and sell near local highs to maximize returns and minimize losses. The medium-term holding periods help reduce exposure to unexpected market shocks and mitigate drawdowns. Figure~\ref{fig:my_example} exemplifies the live trading performance achieved by the proposed approach.

% \section{Preliminaries}
% \label{sec:Preliminaries}

\section{Problem Formulation}
\label{sec:Problem Formulation}

\textit{Tick data} consist of an inhomogeneous series of trades that arrive at irregular frequency, denoted by
\begin{equation}
\mathcal{D}=\{(\tau_i,\text{pri}_i,\text{vol}_i)\}_{i=1}^{I},\nonumber
\end{equation}
where $i=1,2,...,I$ is the tick index, $\tau_i$, $\text{pri}_i$, and $\text{vol}_i$ are the timestamp, price, and traded volume associated with tick $i$, respectively. 
\textit{Bars} transform an inhomogeneous series into a homogeneous series by sampling and aggregation: each tick is associated with a sampling quantity $s_i$; the ending tick sampled for the $t$-th bar is defined as
\begin{equation}
i_t=
\min\left\{
i>i_{t-1}:
\bigl|\sum_{j=i_{t-1}+1}^{i}s_j\bigr|\geq\theta_t
\right\},\nonumber
\end{equation}
where $i_0=0$, and $\theta_t>0$ is the sampling threshold for bar $t$. The $t$-th bar is then constructed by aggregating the sampled ticks satisfying $i_{t-1}<i\leq i_t$, yielding the following bar series:
\begin{equation}
\label{eq:bars}
\mathcal{B}=\{\text{Bar}_t\}_{t=1}^{T}, \qquad
\text{Bar}_t=(\tau_{i_t},O_t,H_t,L_t,C_t,V_t,W_t), 
\end{equation}
where $T$ is the number of bars, $\tau_{i_t}$ is the timestamp of bar $t$, $O_t=\text{pri}_{i_{t-1}+1}$ is the open price, $H_t=\max_{i_{t-1}<i\leq i_t}\text{pri}_i$ is the high price, $L_t=\min_{i_{t-1}<i\leq i_t}\text{pri}_i$ is the low price, $C_t=\text{pri}_{i_t}$ is the close price, $V_t=\sum_{i=i_{t-1}+1}^{i_t}\text{vol}_i$ is the volume, and $W_t=(\sum_{i=i_{t-1}+1}^{i_t}\text{pri}_i \text{vol}_i)/V_t$ is the volume-weighted average price (VWAP).

\textit{Events} $\{e_t^{\text{(entry)}}:t=1,2,\ldots,T\}$ are associated with bars and can be used as market-entry signals to determine trading directions. Each entry event $e_t^{\text{(entry)}}$ is associated with a direction  $d_t^{\text{(entry)}}\in\{-1,0, 1\}$, where $d_t^{\text{(entry)}}=1$ indicates a buy-long event, $d_t^{\text{(entry)}}=0$ indicates no entry event, and $d_t^{\text{(entry)}}=-1$ indicates a sell-short event. Similarly, $\{e_t^{\text{(confirm)}}:t=1,2,\ldots,T\}$ are associated with bars and can be used as market-confirmation signals. Each confirmation event $e_t^{\text{(confirm)}}$ is associated with an indicator $d_t^{\text{(confirm)}}\in\{0,1\}$, where $d_t^{\text{(confirm)}}=1$ indicates that a confirmation event occurs and $d_t^{\text{(confirm)}}=0$ indicates no confirmation event.

For an effective market-entry event $e_{t_0}$ with $d_{t_0}^{\text{(entry)}}\neq 0$, a predictor window of length $\alpha$ is defined over $[t_0-\alpha+1,t_0]$. Let $\mathbf{C}_{t_0}^{(\alpha)}=(C_{t_0-\alpha+1},\ldots,C_{t_0})^\top\in\mathbb{R}^{\alpha}$ denote the close-price vector following the notation in Equation~(\ref{eq:bars}), let $\mathbf{F}_{t_0}^{(\alpha)}=[F_j^{(m)}]_{j=t_0-\alpha+1,\ldots,t_0;\,m=1,\ldots,M}\in\mathbb{R}^{\alpha\times M}$ denote the matrix of $M$ features. The predictor associated with the market-entry event is therefore defined as
\begin{equation}
\mathbf{X}_{t_0}^{(\alpha)}=[\mathbf{C}_{t_0}^{(\alpha)},\mathbf{F}_{t_0}^{(\alpha)}]\in\mathbb{R}^{\alpha\times(M+1)}.
\end{equation}
A forecast window of length $\beta$ is then defined over $[t_0+1,t_0+\beta]$, with the future close-price path $\mathbf{C}_{t_0}^{(\beta)}=(C_{t_0+1},\ldots,C_{t_0+\beta})^\top \in\mathbb{R}^{\beta}$ and the corresponding label
\begin{equation}
\label{eq:labeling}
\ell_{t_0}^{(\beta)}=\ell\!\left(\mathbf{C}_{t_0}^{(\beta)},d_{t_0}^{\text{(entry)}}\right)\in\mathcal{Y},
\end{equation}
where $\mathcal{Y}$ denotes the label space. A model $g_\theta$ learns the mapping
\begin{equation}
g_\theta:\mathbb{R}^{\alpha\times(M+1)}\rightarrow\mathcal{Y},\qquad \hat{\ell}_{t_0}^{(\beta)}=g_\theta\!\left(\mathbf{X}_{t_0}^{(\alpha)}\right).
\end{equation}

Table~\ref{tab:event_notation} summarizes the common notation used in this paper.

\begin{table}[tb]
\centering
\small
\caption{Common notation used.}
\label{tab:event_notation}
\begin{tabular}{@{}p{0.16\columnwidth} p{0.80\columnwidth}@{}}
\toprule
\textbf{Notation} & \textbf{Description} \\
\midrule
$i,j,m,l,s$ & Generic integer indices when used as sub- or super-scripts.\\
$\theta$ & Threshold or parameters. \\
$t$ & Bar index, with bars ordered chronologically. \\
$\tau_t$ & Timestamp associated with bar $t$.\\
$k$ & Scaling factor. \\
$N$ & Rolling-window length. \\
$J$ & Look-back horizon used to define feature changes and the corresponding $J$-bar log return. \\
$C_t$ & Closing price associated with bar $t$. \\
$R_t$ & Return associated with bar $t$, $R_t=\log C_t-\log C_{t-1}$. \\
$R_{t,J}$ & Return associated with bar $t$ over the $J$-bar look-back horizon, $R_{t,J}=\log C_t-\log C_{t-J}$. \\
$r_{t, J}$ & Rate of return associated with bar $t$ over the $J$-bar look-back horizon, $r_{t,J}=C_t/C_{t-J}-1$.\\
$e_t$ & Event associated with bar $t$. \\
$d_t$ & Trading direction associated with bar $t$. \\
$\sigma_t$ & Volatility associated with bar $t$. \\
$B_t$ & Binary qualifying state for the corresponding event rule. \\
$l_t(B)$ & Consecutive run length of the qualifying state $B_t$. \\
$\mathcal{O}_t^{(m,q)}(B)$ & Run-confirmed event indicator; an event is generated when the qualifying state first reaches a run length of $m$ bars and the previous event occurred more than $q$ bars earlier. \\
$m_{\mathrm{conf}}$ & Run length $m$ used for confirmation events. \\
$q_{\mathrm{ref}}$ & Refractory distance used between events generated by the same rule. \\
$\alpha$ & Significance level used in statistical tests. \\
$\eta$ & Tail probability used to define empirical quantiles estimated from the training sample. \\
$c$ & Method-specific critical value or empirical quantile threshold. \\
$\mathbf{X}_{t_0}^{(\alpha)}$ & Predictor $\mathbf{X}_{t_0}^{(\alpha)}=[\mathbf{C}_{t_0}^{(\alpha)},\mathbf{F}_{t_0}^{(\alpha)}]$ associated with an effective event $e_{t_0}$ and a predictor window length of $\alpha$, where $\mathbf{F}_{t_0}^{(\alpha)}$ is the included features.\\
$\ell_{t_0}^{(\beta)}$ & Label associated with an effective event $e_{t_0}$ and a forecast window of length $\beta$.\\
\bottomrule
\end{tabular}
\end{table}

\section{Proposed Approach}
\label{sec:Proposed Approach}

\subsection{Event Construction}
\label{sec:Event Construction}

Following the notation introduced in Section~\ref{sec:Problem Formulation},
% and the bars constructed in Section~\ref{sec:Bar Construction}
events are constructed from technical indicators, statistical signals, and market-microstructure measures.

\subsubsection{Technical Indicator-Based Events}
\label{sec:Technical Indicator-Based Events}

Three technical indicators are used for event construction. 
The first technical indicator is {\textit{Relative Strength Index (RSI)}}~\cite{murphy1999technical,chong2008technical}, a momentum oscillator calculated as $RSI_t=100-\frac{100}{1+RS_t}$, where 
$
    RS_t=
    \frac{\sum_{i=0}^{N_{\mathrm{RSI}}-1}\max(C_{t-i}-C_{t-i-1},0)}
    {\sum_{i=0}^{N_{\mathrm{RSI}}-1}\max(C_{t-i-1}-C_{t-i},0)}
$.
\textbf{\textit{The RSI-based event}} associated with bar $t$ is constructed as
\begin{equation}
    e_t^{\text{RSI(entry)}}=
    \begin{cases}
        \text{Buy long}, & RSI_{t-1}\geq c_{\mathrm{low}}^{\text{RSI}} \ \text{and}\ RSI_t<c_{\mathrm{low}}^{\text{RSI}},\\
        \text{Sell short}, & RSI_{t-1}\leq c_{\mathrm{up}}^{\text{RSI}} \ \text{and}\ RSI_t>c_{\mathrm{up}}^{\text{RSI}},\\
        \text{No event}, & \text{otherwise},
    \end{cases}
\end{equation}
where $c_{\mathrm{low}}^{\text{RSI}}$ and $c_{\mathrm{up}}^{\text{RSI}}$ denote the lower and upper RSI thresholds, respectively.

The second technical indicator is {\textit{Moving Average Convergence /Divergence (MACD)}}~\cite{appel1985moving, murphy1999technical, chong2008technical}, which is a trend-following momentum indicator consisting of two lines. The faster line (the MACD line) calculates the difference between exponentially weighted moving averages (EWMAs) of closing prices as $MACD_t=EWMA_t^{(N_s)}-EWMA_t^{(N_l)}$, where $N_s<N_l$. The $N$-period EWMA is defined recursively as $EWMA_t^{(N)}=k_N C_t+(1-k_N)EWMA_{t-1}^{(N)}$, where $k_N=\frac{2}{N+1}$, initialized at $EWMA_{1}^{(N)}=C_1$. The slower line (the signal line) is usually an $N_{\text{sig}}$-period EWMA of the MACD line calculated as $Signal_t=k_{N_{\text{sig}}}MACD_t+(1-k_{N_{\text{sig}}})Signal_{t-1}$, initialized at $Signal_1=MACD_1$. Define the MACD histogram $Hist_t=MACD_t-Signal_t$ and its one-bar change $\Delta Hist_t=Hist_t-Hist_{t-1}$. \textbf{\textit{{The MACD-based event}}} associated with bar $t$ is constructed as
\begin{equation}
    e_t^{\text{MACD(entry)}}=
    \begin{cases}
        \text{Buy long}, &
        \substack{
        MACD_t<0 \ \text{and}\ Hist_t<-c_t^{\text{MACD}}\\
        \text{and}\ \Delta Hist_{t-1}\leq0 \ \text{and}\ \Delta Hist_t>0
        },\\[2pt]
        \text{Sell short}, &
        \substack{
        MACD_t>0 \ \text{and}\ Hist_t>c_t^{\text{MACD}}\\
        \text{and}\ \Delta Hist_{t-1}\geq0 \ \text{and}\ \Delta Hist_t<0
        },\\[2pt]
        \text{No event}, & \text{otherwise}.
    \end{cases}
\end{equation}

The third technical indicator is {\textit{Bollinger Bands}}~\cite{bollinger2002bollinger}, a volatility-based indicator that is placed $k_{\mathrm{BB}}$ standard deviations above and below the moving average. The middle, upper, and lower bands associated with bar $t$ are calculated respectively as $MB_t = \frac{1}{N_{\mathrm{BB}}}\sum_{i=0}^{N_{\mathrm{BB}}-1} C_{t-i}$, $UB_t = MB_t + k_{\mathrm{BB}}\,\sigma_t^{\mathrm{BB}}$, and $LB_t = MB_t - k_{\mathrm{BB}}\,\sigma_t^{\mathrm{BB}}$, 
where $\sigma_t^{\mathrm{BB}}=\sqrt{\frac{1}{N_{\mathrm{BB}}}\sum_{i=0}^{N_{\mathrm{BB}}-1}\left(C_{t-i}-MB_t\right)^2}$.
\textbf{\textit{{The Bollinger Bands-based event}}} associated with bar $t$ is constructed as
\begin{equation}
    e_t^{\text{BB(entry)}}=
    \begin{cases}
        \text{Buy long}, & C_{t-1}\geq LB_{t-1} \ \text{and}\ C_t<LB_t,\\
        \text{Sell short}, & C_{t-1}\leq UB_{t-1} \ \text{and}\ C_t>UB_t,\\
        \text{No event}, & \text{otherwise}.
    \end{cases}
\end{equation}

% \textit{Average Directional Index (ADX)}~\cite{wilder1978new} XXX. \textit{Average True Range (ATR)}~\cite{wilder1978new} XXX.

\subsubsection{Statistical Signal-Based Events}
\label{sec:Statistical Events}

From a statistical perspective, events can be constructed based on structural breaks and entropy features. For the state-based event rules below that use episode filtering, let
$B_t\in\{0,1\}$ denote a qualifying state and define its consecutive
run length as
$l_t(B)=
\begin{cases}
    l_{t-1}(B)+1, & B_t=1,\\
    0, & B_t=0,
\end{cases}
$
where $l_0(B)=0$.
Let $t_{\mathrm{prev}}^{(B)}$ denote the most recent event time generated by the same rule.
% , with $t_{\mathrm{prev}}^{(B)}=-\infty$ before the first event. 
Define the run-confirmed event indicator as 
\begin{equation*}
\mathcal{O}_t^{(m,q)}(B)=\mathbb{I}\!\left\{l_t(B)=m\right\}\mathbb{I}\!\left\{t-t_{\mathrm{prev}}^{(B)}>q\right\}.
\end{equation*}
Thus, an event is generated only when the qualifying state first reaches a run length of $m$ bars and the previous event occurred more than $q$ bars earlier. 
% If this onset occurs within the refractory period, the same episode does not generate an event later after the refractory period expires.

{\textit{The CUSUM filter}}~\cite{page1954continuous} is applied to a sequence of observations that arise from a locally stationary process. Let $R_t=\log C_t-\log C_{t-1}$ denote the logarithmic return associated with bar $t$. Define $G_t^{+}=\max\left\{0,\ G_{t-1}^{+}+R_t\right\}$, $G_t^{-}=\min\left\{0,\ G_{t-1}^{-}+R_t\right\}$, with $G_0^{+}=G_0^{-}=0$. \textbf{\textit{{The CUSUM filter-based event}}} associated with bar $t$ is constructed as
\begin{equation}
    e_t^{\text{CUSUM filter(entry)}}=
    \begin{cases}
        \text{Buy long}, & -G_t^{-}\geq h_t,\\
        \text{Sell short}, & G_t^{+}\geq h_t,\\
        \text{No event}, & \text{otherwise},
    \end{cases}
\end{equation}
followed by $G_t^{+}\leftarrow G_t^{+}\,\mathbb{I}\!\left\{G_t^{+}<h_t\right\}$, $G_t^{-}\leftarrow G_t^{-}\,\mathbb{I}\!\left\{-G_t^{-}<h_t\right\}$,
where $h_t$ is a threshold and $\mathbb{I}\{\cdot\}$ denotes the indicator function. $h_t$ is set to $h_t=k_{\mathrm{CUSUM}}\sqrt{\frac{1}{N_{\mathrm{CUSUM}}-1}\sum_{i=t-N_{\mathrm{CUSUM}}}^{t-1}\left(R_i-\bar{R}_{t-1}\right)^2}$,
where $\bar{R}_{t-1}=\frac{1}{N_{\mathrm{CUSUM}}}\sum_{i=t-N_{\mathrm{CUSUM}}}^{t-1}R_i$.
% If both thresholds are reached at the same bar, the direction associated with the larger cumulative excursion is selected.
% in the case of a tie, the positive-CUSUM condition is selected, and the event is classified as Sell short.

\textit{Chu--Stinchcombe--White CUSUM Test on Levels}~\cite{chu1996monitoring} tests whether the cumulative forecasting errors significantly deviate from white noise. 
For $t\geq2$, define the effective look-back horizon as $J_{\mathrm{CSW}}$, and $\widehat{\sigma}_t=\sqrt{\frac{1}{J_{\mathrm{CSW}}}\sum_{i=t-J_{\mathrm{CSW}}+1}^{t}(\log C_i-\log C_{i-1})^2}$.
For each candidate reference bar $n\in\{t-J_{\mathrm{CSW}},\ldots,t-1\}$, define the standardized one-sided departure $S_{n,t}=\frac{\log C_t-\log C_n}{\widehat{\sigma}_t\sqrt{t-n}}$.
The localized backward-supremum statistic is $S_t=\sup_{n\in\{t-J_{\mathrm{CSW}},\ldots,t-1\}}S_{n,t}$, and its maximizing reference bar is $n_t^*=\operatorname*{arg\,max}_{n\in\{t-J_{\mathrm{CSW}},\ldots,t-1\}}S_{n,t}$.
The derivation of the underlying CSW statistic is presented in Appendix~\ref{appendix:Derivation of the Chu–Stinchcombe–White CUSUM Test on Levels}. Define the qualifying state as $B_t^{\mathrm{CSW}}=\mathbb{I}\left\{S_t\geq c_{\alpha,t}^{\mathrm{CSW}}\right\}$.
\textbf{\textit{The CSW CUSUM-based confirmation event}} associated with bar $t$ is constructed as
\begin{equation}
e_t^{\mathrm{CSW(confirm)}}=\mathcal{O}_t^{(m_{\mathrm{conf}},q_{\mathrm{ref}})}\left(B^{\mathrm{CSW}}\right),
\end{equation}
where $\alpha$ is the significance level and $c_{\alpha,t}^{\mathrm{CSW}}$ is the corresponding one-sided critical value.
% calibrated under the null hypothesis by Monte Carlo simulation of the same localized statistic. Critical values are simulated over a grid of available horizons and log-interpolated for intermediate values of $m_t$.

\textit{Supremum Augmented Dickey--Fuller Test}~\cite{phillips2011explosive} tests for explosive behavior while assuming an autoregressive specification. For a sample starting at $t_0$ and ending at $t$, the ADF regression is $\Delta\log C_s=\mu+\beta\log C_{s-1}+\sum_{l=1}^{L}\gamma_l\Delta\log C_{s-l}+\epsilon_s$, where $s=t_0+L+1,\ldots,t$, $\beta$ is the coefficient on the lagged log price. The right-tailed test considers $H_0:\beta\leq0$, $H_1:\beta>0$.
For a candidate starting point $t_0$, define $ADF_{t_0,t}=\frac{\widehat{\beta}_{t_0,t}}{\widehat{\sigma}_{\widehat{\beta}_{t_0,t}}}$, $SADF_t=\sup_{t_0\in[\max\{1,t-\tau_{\max}\},\,t-\tau]}\left\{ADF_{t_0,t}\right\}$,
where the window from $t_0$ to $t$ contains $t-t_0$ log returns, $\tau$ and $\tau_{\max}$ denote the minimum and maximum numbers of returns in the window, respectively, and $t_0$ is the left bound of the backward search. The derivation of the underlying ADF statistic and the capped backward-search implementation used here are presented in Appendix~\ref{appendix:Derivation of the Supremum Augmented Dickey-Fuller Test}.
Define the qualifying state as $B_t^{\mathrm{SADF}}=\mathbb{I}\left\{SADF_t\geq c_{\alpha,t}^{\mathrm{SADF}}\right\}$.
\textbf{\textit{The SADF-based confirmation event}} associated with
bar $t$ is constructed as
\begin{equation}
e_t^{\mathrm{SADF(confirm)}}=\mathcal{O}_t^{(m_{\mathrm{conf}},q_{\mathrm{ref}})}\left(B^{\mathrm{SADF}}\right),
\end{equation}
where $\alpha$ is the significance level and
$c_{\alpha,t}^{\mathrm{SADF}}$ is the corresponding right-tailed
critical value. 
% calibrated under the unit-root null by Monte Carlo simulation using the same backward-search restrictions. Critical values are simulated over a grid of available horizons and log-interpolated for intermediate horizons.
% Intuitively, the SADF statistic spikes when prices exhibit bubble-like behavior and returns to lower levels when the explosive episode subsides.

\textit{The plug-in (or maximum likelihood) entropy estimator}~\cite{gao2008estimating,de2018advances} is a natural estimator for the entropy rate, i.e., the average information per symbol. Given a discrete sequence $z_1^n$, form a dictionary $A^w$ of all words of length $w<n$ in that sequence. For an arbitrary word $y_1^w\in A^w$, let $\hat p_w[y_1^w]$ denote its empirical probability, i.e., the relative frequency with which $y_1^w$ appears in $z_1^n$. The entropy rate is estimated as $\hat H_{n,w}=-\frac{1}{w}\sum_{y_1^w\in A^w} \hat p_w[y_1^w]\log_2\hat p_w[y_1^w]$. 
To construct the discrete sequence, define $R_t=\log C_t-\log C_{t-1}$ and standardize it using the causal rolling volatility $\widetilde R_t=\frac{R_t}{\hat v_t^{\mathrm{ENT}}}$, where $\hat v_t^{\mathrm{ENT}}=\sqrt{\frac{1}{N-1}\sum_{i=t-N}^{t-1}(R_i-\bar R_{t-1})^2}$, $\bar R_{t-1}=\frac{1}{N}\sum_{i=t-N}^{t-1}R_i$. 
A fixed-$K$ equal-width encoding scheme, inspired by \textit{sigma encoding}~\cite{de2018advances}, is then applied. The two quantile boundaries are estimated from the training sample only. Let $\widetilde R_{\mathrm{low}}=Q_{q_\sigma}(\widetilde R)$, $\widetilde R_{\mathrm{high}}=Q_{1-q_\sigma}(\widetilde R)$, $\sigma=\frac{\widetilde R_{\mathrm{high}}-\widetilde R_{\mathrm{low}}}{K}$.
The standardized return is encoded as $z_t=\min\!\left\{K-1,\max\!\left\{0, \left\lfloor\frac{\widetilde R_t-\widetilde R_{\mathrm{low}}}{\sigma} \right\rfloor\right\}\right\}$. 
Thus, $[\widetilde R_{\mathrm{low}},\widetilde R_{\mathrm{high}}]$ is divided into $K$ equal-width codes.
% , while observations outside this interval are assigned to the nearest boundary code. 
For a rolling window of $N$ codes, let $\hat H_{t,w}\equiv\hat H_{N,w}(z_{t-N+1}^{t})$, with $K^w<N$, and define $\Delta\hat H_{t,J,w}=\hat H_{t,w}-\hat H_{t-J,w}$, $R_{t,J}=\log C_t-\log C_{t-J}$. Define $B_t^{\mathrm{ENT(entry)}}=\mathbb{I}\!\big\{\Delta\hat H_{t,J,w}\leq c_{\eta}^{\Delta\mathrm{ENT}},\Delta\hat H_{t,J,w}<0,\ R_{t,J}\neq0\big\}$, and $O_t^{\mathrm{ENT(entry)}}=\mathcal{O}_t^{(1,q_{\mathrm{ref}})}
\!\left(B^{\mathrm{ENT(entry)}}\right)$.
\textbf{\textit{The entropy-based entry event}} associated with bar $t$ is constructed as
\begin{equation}
e_t^{\mathrm{ENT(entry)}}=
\begin{cases}
\text{Buy long}, &
\substack{O_t^{\mathrm{ENT(entry)}}=1, \ R_{t,J}<0},\\
\text{Sell short}, &
\substack{O_t^{\mathrm{ENT(entry)}}=1, \ R_{t,J}>0},\\
\text{No event}, & \text{otherwise},
\end{cases}
\end{equation}
where $c_{\eta}^{\Delta\mathrm{ENT}}$ is the empirical lower-tail $\eta$-quantile of $\Delta\hat H_{t,J,w}$ estimated from the training sample.
Define $B_t^{\mathrm{ENT(confirm)}}=\mathbb{I}\!\left\{\hat H_{t,w}\leq c_{\eta}^{\mathrm{ENT}}\right\}$.
\textbf{\textit{The entropy-based confirmation event}} associated with bar $t$ is constructed as
\begin{equation}
    e_t^{\mathrm{ENT(confirm)}}
    =\mathcal{O}_t^{(m_{\mathrm{conf}},q_{\mathrm{ref}})}
    \!\left(B^{\mathrm{ENT(confirm)}}\right),
\end{equation}
where $c_{\eta}^{\mathrm{ENT}}$ is the empirical lower-tail $\eta$-quantile of $\hat H_{t,w}$ estimated from the training sample.

\subsubsection{Market-Microstructure Measure-Based Events}
\label{sec:Market Microstructure Events}

\textit{The Corwin--Schultz bid--ask spread estimator}~\cite{corwin2012simple,de2018advances} estimates the proportional bid--ask spread using high and low prices. Define $\beta_t=\sum_{j=0}^{1}\left(\log\frac{H_{t-j}}{L_{t-j}}\right)^2$, $\gamma_t=\left(\log\frac{H_{t-1,t}}{L_{t-1,t}}
\right)^2$, $H_{t-1,t}=\max\{H_{t-1},H_t\}$, $L_{t-1,t}=\min\{L_{t-1},L_t\}$. The auxiliary quantity and proportional spread are $\hat\alpha_t=\frac{\sqrt{2\beta_t}-\sqrt{\beta_t}}{3-2\sqrt{2}}-\sqrt{\frac{\gamma_t}{3-2\sqrt{2}}}$, $\hat S_t=\frac{2(e^{\hat\alpha_t^{+}}-1)}{1+e^{\hat\alpha_t^{+}}}$, where $\hat\alpha_t^{+}
=\max\{0,\hat\alpha_t\}$\footnote{Here, $\alpha_t$ denotes the Corwin--Schultz spread parameter and is distinct from the significance level $\alpha$ used in the statistical tests above.}. The derivation is presented in Appendix~\ref{appendix:Derivation of the Corwin--Schultz bid--ask spread estimator}. 
% Two-bar spread estimates whose two bars fall on different trading dates are excluded. 
Let $\bar S_t^{\mathrm{CS}}$ denote the rolling mean of the most recent $M_{\mathrm{CS}}$ valid same-date spread estimates.
% ; when no new valid estimate is available, the most recent rolling mean is carried forward. 
Define $\Delta\bar S_{t,J}^{\mathrm{CS}}=\bar S_t^{\mathrm{CS}}-\bar S_{t-J}^{\mathrm{CS}}$, $R_{t,J}=\log C_t-\log C_{t-J}$, and $B_t^{\mathrm{CS(entry)}}=\mathbb{I}\!\left\{\substack{\Delta\bar S_{t,J}^{\mathrm{CS}}\geq c_{1-\eta}^{\Delta\mathrm{CS}},\ \Delta\bar S_{t,J}^{\mathrm{CS}}>0,\\
R_{t,J}\neq0}\right\}.$
Let $O_t^{\mathrm{CS(entry)}}=\mathcal{O}_t^{(1,q_{\mathrm{ref}})}
(B^{\mathrm{CS(entry)}})$.
\textbf{\textit{The CS-based entry event}} associated with bar $t$ is constructed as
\begin{equation}
e_t^{\mathrm{CS(entry)}}=
\begin{cases}
    \text{Buy long}, &
    \substack{O_t^{\mathrm{CS(entry)}}=1, \ R_{t,J}<0},\\
    \text{Sell short}, &
    \substack{O_t^{\mathrm{CS(entry)}}=1, \ R_{t,J}>0},\\
    \text{No event}, & \text{otherwise},
\end{cases}
\end{equation}
where $c_{1-\eta}^{\Delta\mathrm{CS}}$ is the empirical $(1-\eta)$-quantile of $\Delta\bar S_{t,J}^{\mathrm{CS}}$ estimated from the training sample.
Define $B_t^{\mathrm{CS(confirm)}}=\mathbb{I}\!\left\{\Delta\bar S_{t,J}^{\mathrm{CS}}\leq c_{\eta}^{\Delta\mathrm{CS}},\ \Delta\bar S_{t,J}^{\mathrm{CS}}<0 \right\}$.
\textbf{\textit{The CS-based confirmation event}} associated with bar $t$ is constructed as
\begin{equation}
    e_t^{\mathrm{CS(confirm)}}=
    \mathcal{O}_t^{(m_{\mathrm{conf}},q_{\mathrm{ref}})}
    \left(B^{\mathrm{CS(confirm)}}\right),
\end{equation}
where $c_{\eta}^{\Delta\mathrm{CS}}$ is the empirical lower-tail
$\eta$-quantile of $\Delta\bar S_{t,J}^{\mathrm{CS}}$ estimated from the training sample.

\begin{figure*}[tb]
    \centering
    \includegraphics[width=\linewidth]{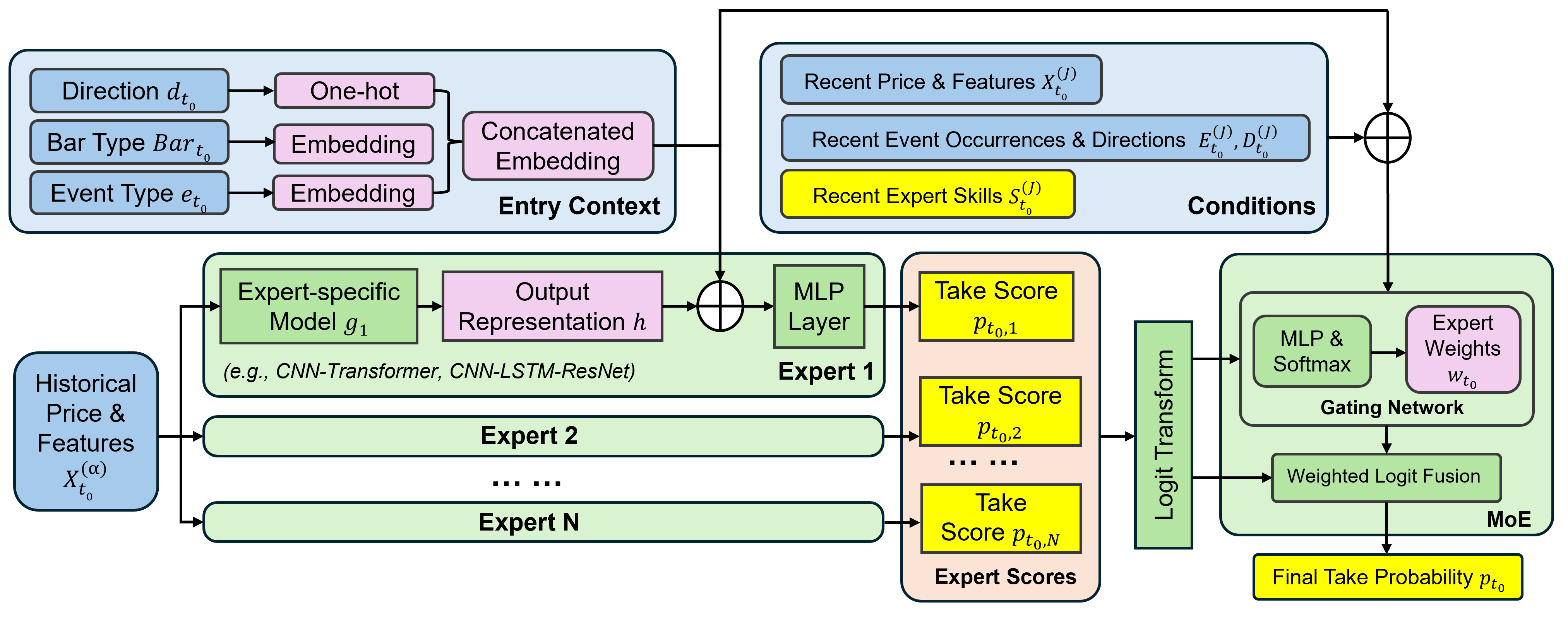}
    \caption{Overview of the proposed framework as the secondary meta-labeling stage. In the first part, individual experts estimate TAKE probabilities from historical prices and features, and entry context. In the second part, a Mixture-of-Experts (MoE) gating network integrates recent market conditions, expert skills, entry context, and expert predictions to dynamically assign expert weights and produce the final TAKE probability.}
    \label{fig:MoE}
\end{figure*}

\textit{Amihud's illiquidity measure}~\cite{amihud2002illiquidity} relates absolute returns to dollar trading volume and is intended to proxy price impact. Let $D_t=\chi W_tV_t$, and $R_t=\log C_t-\log C_{t-1}$, where $W_t$ and $V_t$ denote the volume-weighted average price and total trading volume of bar $t$, respectively, and $\chi>0$ denotes the fixed contract multiplier, with $\chi=1$ when no multiplier is required. Thus, $D_t$ denotes the dollar volume associated with bar $t$. Because the first bar of each trading date contains the return across the preceding date boundary, which cannot be attributed to that bar's dollar volume, define $I_t^{\mathrm{date}}=\mathbb{I}\!\left\{\operatorname{date}(t)=\operatorname{date}(t-1)\right\}$. 
Following the regression formulation in~\cite{de2018advances}, rather than the average-of-ratios measure originally proposed in~\cite{amihud2002illiquidity}, the price-impact coefficient is estimated over a rolling window under a no-intercept specification as $\hat\lambda_t^{\mathrm{AMI}}=\frac{\sum_{j=t-M_{\mathrm{AMI}}+1}^{t}I_j^{\mathrm{date}}D_j|R_j|}{\sum_{j=t-M_{\mathrm{AMI}}+1}^{t}I_j^{\mathrm{date}}D_j^2}$. 
% Thus, the first bar of each trading date contributes zero to both the numerator and denominator. 
A larger positive $\hat\lambda_t^{\mathrm{AMI}}$ indicates greater price impact and therefore lower liquidity. For $\hat\lambda_t^{\mathrm{AMI}}>0$, define $\Delta\log\hat\lambda_{t,J}^{\mathrm{AMI}}=\log\hat\lambda_t^{\mathrm{AMI}}-\log\hat\lambda_{t-J}^{\mathrm{AMI}}$, and $R_{t,J}=\log C_t-\log C_{t-J}$.
Define $
B_t^{\mathrm{AMI(entry)}}=\mathbb{I}\!\left\{
    \substack{
    \Delta\log\hat\lambda_{t,J}^{\mathrm{AMI}}
    \geq c_{1-\eta}^{\Delta\log\mathrm{AMI}},\\
    \Delta\log\hat\lambda_{t,J}^{\mathrm{AMI}}>0,\
    R_{t,J}\neq0
    }\right\}$.
Let
$O_t^{\mathrm{AMI(entry)}}=
\mathcal{O}_t^{(1,q_{\mathrm{ref}})}
(B^{\mathrm{AMI(entry)}})$.
\textbf{\textit{The AMI-based entry event}} associated with bar $t$ is constructed as
\begin{equation}
e_t^{\mathrm{AMI(entry)}}=
\begin{cases}
    \text{Buy long}, &
    \substack{O_t^{\mathrm{AMI(entry)}}=1, \ R_{t,J}<0},\\
    \text{Sell short}, &
    \substack{O_t^{\mathrm{AMI(entry)}}=1, \ R_{t,J}>0},\\
    \text{No event}, & \text{otherwise},
\end{cases}
\end{equation}
where $c_{1-\eta}^{\Delta\log\mathrm{AMI}}$ is the empirical
$(1-\eta)$-quantile of $\Delta\log\hat\lambda_{t,J}^{\mathrm{AMI}}$
estimated from the training sample.
Define $B_t^{\mathrm{AMI(confirm)}}=$ \\ $\mathbb{I}\!\left\{\Delta\log\hat\lambda_{t,J}^{\mathrm{AMI}}\leq c_{\eta}^{\Delta\log\mathrm{AMI}},\Delta\log\hat\lambda_{t,J}^{\mathrm{AMI}}<0\right\}$. 
\textbf{\textit{The AMI-based confirmation event}} associated with bar $t$ is constructed as
\begin{equation}
    e_t^{\mathrm{AMI(confirm)}}=
    \mathcal{O}_t^{(m_{\mathrm{conf}},q_{\mathrm{ref}})}
    \left(B^{\mathrm{AMI(confirm)}}\right),
\end{equation}
where $c_{\eta}^{\Delta\log\mathrm{AMI}}$ is the empirical lower-tail
$\eta$-quantile of $\Delta\log\hat\lambda_{t,J}^{\mathrm{AMI}}$
estimated from the training sample.

\subsection{Framework}

Figure~\ref{fig:MoE} illustrates the proposed framework for the second stage of meta-labeling, which determines whether a candidate entry event should be taken or passed. Specifically, the framework estimates the probability that a trade either reaches the target return rate specified by $k$ or generates a positive return within the maximum holding period constraint $\beta$.

As illustrated in Figure~\ref{fig:MoE}, the framework consists of two parts: expert prediction and condition-aware expert aggregation. In the first part, for an entry event at time $t_0$, each expert model $g_i$ processes historical prices and features $\mathbf{X}_{t_0}^{(\alpha)}=[\mathbf{x}_{t_0-\alpha+1},\ldots,\mathbf{x}_{t_0}]\in\mathbb{R}^{\alpha\times (M+1)}$, where $\alpha$ denotes the length of the predictor horizon and $M$ is the feature dimension. As discussed in~\cite{de2018advances}, trading decisions may exhibit asymmetric characteristics across different tasks, particularly between buy long and sell short decisions. To account for such differences, entry context is incorporated into the applicable expert-specific prediction heads, identifying the event direction $d_{t_0}$, bar type $b_{t_0}$, and event type $e_{t_0}$. These variables are represented by a direction one-hot vector, a bar embedding, and an event embedding, respectively, concatenated as an entry-context vector. Each expert produces a TAKE probability $p_{t_0,i}\in[0,1]$ for the specified triple-barrier configuration $(\beta,k)$, yielding an expert-score vector $\mathbf{p}_{t_0}\in[0,1]^N$, where $N$ denotes the number of experts.

In the second part, a Mixture-of-Experts (MoE) gating network dynamically weights expert predictions based on their relative reliability under different market conditions. A look-back horizon of length $J$ ending at $t_0$ is used to characterize market conditions using recent prices and features, and event occurrences. Specifically, recent prices and features are summarized from observations, while event occurrences and directions capture the frequencies of different event types and their associated buy long or sell short decisions. Together, this information provides context to help distinguish potential market turning points from sustained upward or downward trends. Additionally, historical expert skills quantify the relative predictive competence of individual experts.
% across five conditional scopes: direction, direction--instrument, direction--bar type, direction--event type, and direction--instrument--bar type.
Within each skill scope, the most recent events settled before $t_0$ are used to evaluate expert performance based on the Brier loss between predicted TAKE probabilities and realized TAKE labels. The resulting market conditions and expert skills are concatenated with the entry context and transformed expert scores to form the gating input. The gating network then produces dynamic expert weights, which are used to aggregate calibrated expert logits into the final TAKE probability.

\textbf{\textit{This framework design is principled on hands-on experience, aiming to automate trading strategies}} while learning and leveraging nonlinear, higher-order market patterns for decision-making beyond subjective judgment. The key philosophy is that frequent event triggers during strong market trends do not necessarily signal reversals. For example, \textit{Oracle} stock price continued to decline during June--July 2026 despite continuous oversold RSI signals being triggered, while \textit{Broadcom} stock price maintained its upward momentum despite continuous overbought RSI signals in April 2026. These observations motivate the incorporation of recent market conditions, such as price momentum, liquidity-related features, and the occurrences of other event types, to assess market dynamics from complementary perspectives. For instance, MACD events provide information about trend momentum, while entropy-based events may reflect changes in market uncertainty and irregularity. Integrating this information helps distinguish trend continuation from potential reversals, supporting more context-aware take or pass decisions.

\section{Experimental Setup}
\label{sec:Experimental Setup}

\subsection{Datasets}
\label{sec:Datasets}

The market datasets used in this work include tick data for $34$ U.S. exchange-listed instruments, as presented in Table~\ref{tab:instruments}. The fields of tick data are described in Table~\ref{tab:tick_fields}. The data are downloaded from Alpaca's consolidated SIP feed\footnote{The tick data are downloaded from Alpaca with the provided Python API at \url{https://alpaca.markets/data}, accessed September 2026.}, which covers all U.S. national securities exchanges and FINRA-reported off-exchange trades, spanning from January 1, 2016 to August 31, 2026.

\begin{table}[tb]
  \centering
  \caption{Market datasets. The table below lists the \textit{symbol}, \textit{instrument name}, and \textit{trades} (i.e., the number of trade records after preprocessing) for each of the $34$ instruments, including $4$ broad-market index ETFs, $11$ GICS Level-1 sector ETFs, $11$ industry group ETFs, $1$ commodity ETP, and $7$ mega-cap common stocks. Tick data are downloaded from Alpaca's consolidated SIP feed, which covers all U.S. national securities exchanges and FINRA-reported off-exchange trades, and span the period from January 1, 2016 to August 31, 2026.}
  \label{tab:instruments}
  \small
    \begin{tabularx}{\linewidth}{@{}p{1.0cm}Xl@{}}
    \toprule
    \textbf{Symbol} & \textbf{Instrument Name} & \textbf{Trades} \\
    \midrule
    \multicolumn{3}{@{}l}{\textit{Broad-market index ETFs (4)}} \\
    IWM  & iShares Russell 2000 ETF & 80,355,450 \\
    QQQ  & Invesco QQQ Trust, Series 1 & 348,449,324\\
    SPY  & State Street SPDR S\&P 500 ETF Trust & 125,799,310 \\
    VTI  & Vanguard Morningstar Total Stock Mkt Ix Fd ETF & 36,139,358 \\
    \midrule
    \multicolumn{3}{@{}l}{\textit{GICS Level-1 sector ETFs (11)}} \\
    XLB  & State Street Materials Select Sector SPDR ETF & 34,610,169 \\
    XLC  & State Street Com Svc Sel Sec SPDR ETF & 28,986,153 \\
    XLE  & State Street Energy Select Sector SPDR ETF & 63,602,109 \\
    XLF  & State Street Financial Sel Sec SPDR ETF & 50,136,754 \\
    XLI  & State Street Industrial Select Sector SPDR ETF & 52,523,356 \\
    XLK  & State Street Technology Select Sector SPDR ETF & 56,658,131 \\
    XLP  & State Street Consumer Staples Sel Sect SPDR ETF & 40,998,664 \\
    XLRE & State Street Real Estate Select Sector SPDR ETF & 20,693,774 \\
    XLU  & State Street Utilities Select Sector SPDR ETF & 47,733,786 \\
    XLV  & State Street Health Care Select Sector SPDR ETF & 51,093,915 \\
    XLY  & State Street Consumer Disc Sel Sect SPDR ETF & 43,033,272 \\
    \midrule
    \multicolumn{3}{@{}l}{\textit{Industry group ETFs (11)}} \\
    IAI  & iShares US Broker-Dealers \& Securities Exch ETF & 1,461,585 \\
    IBB  & iShares Biotechnology ETF & 36,325,557 \\
    IGV  & iShares Expanded Tech-Software Sector ETF & 27,111,008 \\
    IHI  & iShares US Medical Devices ETF & 8,986,564 \\
    IYT  & iShares US Transportation ETF & 3,838,981 \\
    IYZ  & iShares US Telecommunications ETF & 3,530,426 \\
    KBE  & State Street SPDR S\&P Bank ETF & 16,840,185 \\
    KIE  & State Street SPDR S\&P Insurance ETF & 7,111,291 \\
    PBJ  & Invesco Food \& Beverage ETF & 381,620 \\
    PEJ  & Invesco Leisure and Entertainment ETF & 1,400,354 \\
    XRT  & State Street SPDR S\&P Retail ETF & 27,110,613 \\
    \midrule
    \multicolumn{3}{@{}l}{\textit{Mega-cap common stocks (7)}} \\
    AAPL  & Apple Inc & 586,315,533 \\
    AMZN  & Amazon.com Inc & 327,583,299 \\
    GOOGL & Alphabet Inc Class A & 226,546,045\\
    META  & Meta Platforms Inc & 313,272,370\\
    MSFT  & Microsoft Corp & 407,622,743 \\
    NVDA  & NVIDIA Corp & 791,023,299 \\
    TSLA  & Tesla Inc & 753,600,731\\
    \midrule
    \multicolumn{3}{@{}l}{\textit{Commodity ETP (1)}} \\
    GLD  & SPDR Gold Trust & 47,657,900 \\
    \bottomrule
\end{tabularx}
\end{table}

% Requires in preamble: \usepackage{booktabs}

\begin{table}[tb]
  \centering
  \caption{The fields of tick data.}
  \label{tab:tick_fields}
  \small
  \begin{tabularx}{\linewidth}{@{}llX@{}}
    \toprule
    \textbf{Field} & \textbf{Type} & \textbf{Description} \\
    \midrule
    Symbol     & String    & The ticker identifier for the security whose data forms the trade \\
    Timestamp  & Datetime  & The UTC time of submission of the trade. \\
    Exchange   & String    & The exchange the trade occurred \\
    Price      & Float     & The price that the transaction occurred at \\
    Size       & Float     & The quantity traded. \\
    ID         & Integer   & The trade ID \\
    Conditions & List      & The trade conditions. Defaults to None \\
    Tape       & String    & The trade tape. Defaults to None \\
    \bottomrule
  \end{tabularx}
\end{table}

\subsection{Preprocessing}
\label{sec:Preprocessing}

The preprocessing of tick data involves addressing common data quality issues, including missing values, duplicate data, noise, and anomalies or outliers.

First, data objects with missing values in the \textit{timestamp}, \textit{price}, or \textit{size} fields are discarded; given the large volume of available data, removing these incomplete objects has a negligible impact on the overall dataset. Second, duplicate data objects are removed based on the trade ID within each trading day. Third, potential noise in the continuous price formation process is addressed based on trade condition codes. Such noise may arise from natural corruption, i.e., unintended or accidental effects arising from errors in data recording and reporting or from external factors that affect the measurement process, as opposed to artificial corruption introduced intentionally for privacy preservation, which is not present in this dataset. Among the trade condition codes represented in the dataset, 16 are excluded and grouped into five categories: averaged or batched trades, trades whose prices do not reflect the prevailing market, out-of-sequence reports, trades with non-standard settlement terms, and auction prints or post-hoc price corrections. Fourth, invalid data objects are filtered by removing trades with non-positive prices or sizes.

Finally, the data objects are restricted to trades executed during regular trading hours, from 9:30 a.m. to 4:00 p.m. Eastern Time (ET) on U.S. trading days, excluding pre-market and after-hours trading.

\subsection{Bar Construction}
\label{sec:Bar Construction}

In order to apply machine learning algorithms on tick data, we need to parse it, extract valuable information from it, and store those extractions in a regularized format. Following~\cite{de2018advances}, four standard types of bars are constructed and used in this work: \textit{time bars}, \textit{tick bars}, \textit{volume bars}, and \textit{dollar bars}.

Time bars sample at fixed intervals, set to once every $30$ minutes in this work, resulting in $13$ bars per day during regular trading hours. Tick bars sample each time a pre-defined number of transactions (i.e., ticks) take place, which synchronizes sampling with a proxy of information arrival. Volume bars sample every time a pre-defined amount of the security's units (shares, future contracts, etc.) have been exchanged. Dollar bars sample an observation every time a pre-defined market value is exchanged. Technically, according to the problem formulation in Section~\ref{sec:Problem Formulation}, the sampling quantity associated with tick $i$ is defined as
\begin{equation}
s_i=
\begin{cases}
1, & \text{for tick bars},\\
\text{vol}_i, & \text{for volume bars},\\
\text{pri}_i \text{vol}_i, & \text{for dollar bars}.
\end{cases}
\end{equation}

To align their target sampling frequency with time bars, the other three bar types each target $13$ bars per trading day. For each bar type, all bars constructed within a given trading day share a common threshold $\theta_t$, computed by taking the exponentially weighted moving average (EWMA), with a span of $90$ trading days, of the corresponding daily sampling quantity (i.e., the daily sum of $s_i$) using only information from trading days strictly preceding the current trading day, and dividing it by $13$. If the accumulated quantity has not reached $\theta_t$ by the session
close, the remaining ticks are flushed into a partial bar for that day.

To ensure consistency across time, both stock splits and reverse stock splits are adjusted for in the constructed bar series.

\subsection{Training, Validation, and Test Set }
\label{sec:Training, Validation, and Test Set Construction}

\subsubsection{Labeling} 

For each effective market-entry event $e_{t_0}$ with $d_{t_0}^{\text{(entry)}}\neq 0$, a triple-barrier meta-label~\cite{de2018advances} is constructed over the forecast window $[t_0+1,t_0+\beta]$, following the notation in Equation~(\ref{eq:labeling}). 
% Three forecast horizons are considered in this work by setting $\beta$ to $260$ and $780$ bars, corresponding to $20$ and $60$ trading days, respectively, for 30-minute time bars.

The \textit{triple-barrier} method estimates volatility at the event time to be the target return. For each intraday price observation, look back roughly one trading day and find the closest available earlier price; the one-trading-day return is defined as $r_t=C_t/C_{t-13}-1$, $t\in [t_0-\alpha+1,t_0]$ by comparing the current price with that matched previous-day price, where $13$ bars correspond to one trading day. By repeating this process over time, historical 13-bar returns are constructed within the predictor window of length $\alpha=780$ bars, corresponding to approximately $60$ trading days, or three months. Applying an exponentially weighted moving standard deviation to these returns results in the estimated daily volatility $\sigma_{t_0}$, which is used as the target return. 
% For each event start time, keep only events whose target return is large enough: $\mathrm{trgt}_t>\mathrm{minRet}$. In this work, $\mathrm{minRet}$ is set to XXX.

Two horizontal barriers are set by the profit-taking and stop-loss limits as functions of the risk involved in a bet. The upper and lower barrier widths are set to $k_{\mathrm{pt}}\sigma_{t_0}$ and $k_{\mathrm{sl}}\sigma_{t_0}$, respectively, where $k_{\mathrm{pt}}$ and $k_{\mathrm{sl}}$ are non-negative scaling factors. 
% Therefore, the corresponding barrier levels are $\mathrm{PT}_t=\lambda_{\mathrm{pt}}\mathrm{trgt}_t$ and $\mathrm{SL}_t=-\lambda_{\mathrm{sl}}\mathrm{trgt}_t$. 
A vertical barrier is additionally imposed as the maximum holding horizon. In this work, symmetric horizontal barriers are considered by setting $k_{\mathrm{pt}}=k_{\mathrm{sl}}=k$, and the vertical barrier is placed at $t_0+\beta$. Finally, if the upper (or lower) barrier is touched first, label the observation as $\ell_{t_0, k}^{(\beta, \text{TB})}=1$ (or $\ell_{t_0, k}^{(\beta, \text{TB})}=-1$); if the vertical barrier is touched first, use the sign of the return (preferred), or assign the label $\ell_{t_0, k}^{(\beta, \text{TB})}=0$.

Since the market-entry events constructed in this work already determine the trade direction through $d_{t_0}^{\text{(entry)}}\in\{-1,1\}$, \textit{meta-labeling}~\cite{de2018advances} is constructed from the triplet-barrier labels as $\ell_{t_0,k}^{(\beta,\text{meta})}=\mathbb{I}\!\left(d_{t_0}^{\text{(entry)}}\ell_{t_0, k}^{(\beta, \text{TB})}>0\right)\in\{0,1\}$, where $\ell_{t_0,k}^{(\beta, \text{meta})}=1$ means that the primary market-entry bet made money and the bet should be taken, while $\ell_{t_0, k}^{(\beta, \text{meta})}=0$ means that the primary market-entry bet did not make money and should be passed. Thus, the model $g_{\theta}$ will be trained to decide whether to take the bet or pass, a purely binary prediction. 
% When the predicted label is $1$, the probability of this secondary prediction can be used to derive the size of the bet. 

In this work, three paired $(\beta,k)$ settings of the maximum holding period $\beta$ and the scaling factor $k$ are considered: $(260,3)$, $(520,5)$, and $(780,7)$.

\subsubsection{Sampling and Weighting}

% The labeled observations obtained above are generally not independent because different labels may be functions of overlapping return paths. Following \citet{de2018advances}, two labels are concurrent when they depend on at least one common return. In the multi-asset setting considered in this work, concurrency and uniqueness are computed separately for each asset, with the asset index suppressed for notational simplicity.
 
For any sample $i$ associated with an effective event $e_{t_0^{(i)}}$ with forecast window period $[t_0^{(i)}+1,t_0^{(i)}+\beta]$, let $\mathbb{I}_{i,t}=1$ if and only if $t_0^{(i)}<t\leq t_0^{(i)}+\beta$, and $\mathbb{I}_{i,t}=0$ otherwise. The number of labels concurrent at bar $t$ is $\sum_{i=1}^{I} \mathbb{I}_{i,t}$,  where $I$ denotes the total number of samples, the uniqueness of sample $i$ at bar $t$ is $u_{i,t}=\mathbb{I}_{i,t}/\sum_{j=1}^I \mathbb{I}_{j,t}$, and the average uniqueness of sample $i$ over its lifespan is $\bar u_i=(\sum_{t=t_0^{(i)}+1}^{t_0^{(i)}+\beta}u_{i,t})/\left(\sum_{t=t_0^{(i)}+1}^{t_0^{(i)}+\beta}\mathbb{I}_{i,t}\right)$. Hence, a smaller $\bar u_i$ indicates a larger degree of overlap with other labels.

Then, the \textit{sequential bootstrap sampling} approach~\cite{de2018advances} is applied. The first draw is uniform. Let $\phi^{(b)}$ denote the sequence of $b$ sampling draws so far, e.g., $\phi^{(1)}=\{i\}$. The uniqueness associated with bar $t$ that results from adding alternative sample $j$ to the existing sequence of draws $\phi^{(b)}$ is $u_{j,t}^{(b+1)}=\mathbb{I}_{j,t}/(1+\sum_{k\in\phi^{(b)}}\mathbb{I}_{k,t})$, and the average uniqueness of $j$ is $\bar u_j^{(b+1)}=(\sum_{t=t_0^{(j)}+1}^{t_0^{(j)}+\beta}u_{j,t}^{(b+1)})/(\sum_{t=t_0^{(j)}+1}^{t_0^{(j)}+\beta}\mathbb{I}_{j,t})$. The updated probability of drawing sample $j$ is $\bar u_j^{(b+1)}/(\sum_{k=1}^{I}\bar u_k^{(b+1)})$. The process is repeated until $I$ draws have taken place. The sample weights can be defined in terms of the sum of the attributed returns over the event's lifespan. For sample $i$, the unnormalized return-attribution weight is $\widetilde w_i=\left|\sum_{t=t_0^{(i)}+1}^{t_0^{(i)}+\beta}\frac{R_t}{\sum_{j=1}^I\mathbb{I}_{j,t}}\right|$, where $R_t=\log C_t-\log C_{t-1}$. The normalized weight is $w_i=\widetilde w_i I/\sum_{j=1}^{I}\widetilde w_j$.

Finally, \textit{time decay}~\cite{de2018advances} is applied. Define $k(x)\geq 0$, $\forall x\in\left[0,\sum_{i=1}^{I}\bar u_i\right]$, as the time-decay factor that will multiply the sample weight, where $k\left(\sum_{i=1}^{I}\bar u_i\right)=1$. Cumulative uniqueness, which is computed along that temporal ordering, does not replace the ordering of samples by $t_0^{(i)}$. Define $c_{\mathrm{decay}}\in(-1,1]$ as a user-defined parameter that determines the decay function and controls how aggressive the time decay is.

\subsubsection{Data Splitting}

The data are split chronologically into training (January 1, 2016 – June 30, 2024), validation (July 1, 2024 – July 14, 2025), and test (July 15, 2025 – August 31, 2026) periods. Especially, the test period begins on the first day of live trading recorded in this work and ends on the last date covered by the Alpaca data downloaded for this work. 
Data from tick, dollar, time, and volume bars are pooled for model training, leveraging sampling-induced variations as a natural form of data augmentation to potentially enhance model robustness and generalizability.

% For the event construction approaches proposed in Section~\ref{sec:Event Construction}, all data-dependent parameters and empirical thresholds that require calibration from the observed sample are estimated using the training set only. Time-varying quantities are computed causally using information available up to each bar, while simulation-based critical values are calibrated separately under their corresponding null hypotheses.

\subsubsection{Feature Selection}

Intermediate quantities computed during event construction illustrated in Section~\ref{sec:Event Construction} are used as candidate features. These features are first categorized according to their economic interpretations and preliminarily screened through correlation analysis to reduce redundancy, followed by further selection based on their predictive strength for meta-label outcomes to determine the final feature set for model training. Finally, five features are selected: $MACD_t$, $\Delta \log \hat{\lambda}_{t,L}^{AMI}$, $\overline{S}_t^{CS}$, $\sigma_t^{BB}$, and $\hat{H}_{t,w}$. More details are presented in Section~\ref{sec:Feature Analysis}.

\subsubsection{Input Transformation and Preprocessing}

Price series exhibit low signal-to-noise ratios and face the stationarity versus memory dilemma.
% The fractional differentiation method~\cite{de2018advances} can ensure the stationarity of the data while preserving as much memory as possible. 
For each instrument and bar type, the closing price $C_t$ is transformed using fixed-width fractional differentiation~\cite{de2018advances}, defined as $\widetilde{C}_t^{\mathrm{FD}}=\sum_{j=0}^{h_{\mathrm{FD}}}\omega_j\log C_{t-j}$, where $\omega_0=1$ and $\omega_j=-\omega_{j-1}(\delta_{\mathrm{FD}}-j+1)/j$ for $j\geq1$. The truncation length $h_{\mathrm{FD}}$ is determined by the weight threshold $10^{-4}$. The differentiation order $\delta_{\mathrm{FD}}\in[0,1]$ is searched in increments of $0.05$ using training data, selecting the smallest value satisfying the Augmented Dickey--Fuller (ADF) criterion ($p\leq0.05$), if one exists. The transformation is applied causally to the complete price series before extracting predictor samples, with parameters fixed during validation and testing.

The remaining five features are processed according to their economic interpretations. The MACD and Bollinger Band volatility are normalized by the contemporaneous closing price, yielding $MACD_t/C_t$ and $\sigma_t^{BB}/C_t$, respectively. The others are retained without further transformation. 

Finally, the $z$-score standardization is applied to all features to adjust the data to have a mean of $0$ and a standard deviation of $1$, so that the data follows a standard normal distribution.

\subsection{Baseline}
\label{sec:baseline}

\subsubsection{CNN–Transformer~\cite{isufaj2026two, zeng2023financial}}
The original CNN–Transformer architecture combines 1D convolutions for local pattern extraction with a Transformer encoder to capture long-range temporal dependencies. RevIN and learnable positional embeddings are employed to address non-stationarity and preserve temporal information, with separate models trained for upward and downward predictions. In this work, raw price sequences are replaced with selected financial features over historical bars. 
% Two configurations are considered: direction-specific models trained separately for buy-long and sell-short signals, and a shared model trained on both directions. 
% One-hot encoded bar-type, trade direction, and event-type information is concatenated with the learned representations and fed into an MLP classifier. 
% The shared model further incorporates trade direction through one-hot encoding and direction-aware input transformation.

\subsubsection{CNN–LSTM–ResNet~\cite{khodaee2022forecasting}} 
The original CNN–LSTM–ResNet architecture combines 2D convolutions and residual connections for feature extraction from segmented technical-indicator images, followed by three parallel LSTM branches to capture sequential dependencies and predict stock price turning points. In this work, the image-based input and Fuzzy C-Means segmentation are replaced with selected financial features over historical bars. A 1D convolutional stem and a residual block extract local temporal patterns, followed by an additional convolutional layer and max pooling. The resulting features are processed by three parallel LSTM branches, whose outputs are aggregated for classification. 
% As with the CNN–Transformer baseline, both direction-specific and shared models are trained, incorporating bar-type, event-type, and trade-direction information as appropriate for meta-labeling.

\subsubsection{TiRex~\cite{isufaj2026two, auer2026tirex}}
It is a pretrained time-series foundation model that adopts a decoder-only architecture with an xLSTM backbone. It applies instance normalization and non-overlapping patching, followed by stacked xLSTM blocks with sLSTM modules, and produces probabilistic forecasts at nine quantile levels from 0.1 to 0.9. In this work, TiRex is used for zero-shot close-price forecasting without fine-tuning. The predicted quantiles are evaluated under the triple-barrier rules to derive a TAKE score based on the fraction of quantile paths indicating TAKE.

\subsubsection{Chronos-2~\cite{isufaj2026two, ansari2024chronos, ansari2025chronos}}
It is a pretrained time-series foundation model built on a 120M-parameter encoder-only Transformer derived from T5~\cite{raffel2020exploring}. It uses non-overlapping patch embeddings and alternating time and group attention layers, with a quantile head for direct multi-step probabilistic forecasting. In this work, Chronos-2 is fine-tuned for close-price series forecasting. Nine quantile levels from 0.1 to 0.9 are evaluated using the same triple-barrier voting procedure to obtain TAKE scores.

\section{Experimental Results}
\label{sec:Experimental Results}

\subsection{Event Evaluation}
\label{sec:Event Evaluation}

This section evaluates the event construction methods proposed in Section~\ref{sec:Event Construction} for suggesting potential market entry opportunities, considering both their alignment with reference (i.e., idealized) price turning points and their predictability to achieve target returns within different holding periods. The results show that different methods capture complementary entry opportunities, with varying signal frequencies and accuracy, while a substantial proportion of constructed events achieve their target returns. 

\begin{figure*}[tb]
    \centering
    \includegraphics[width=\linewidth]{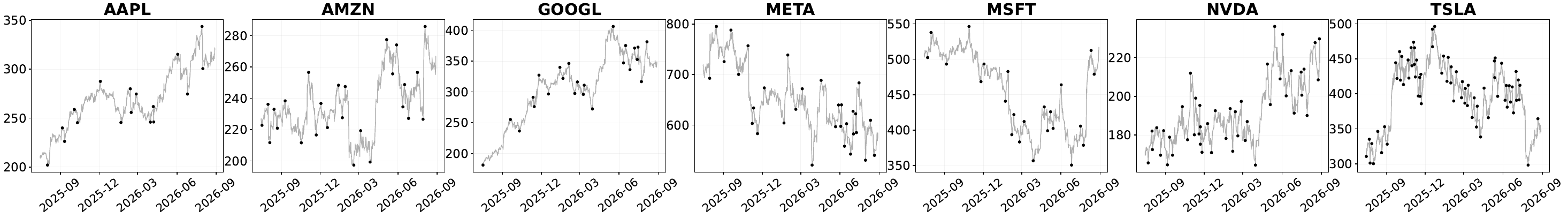}
    \caption{Reference peaks and dips of the Magnificent Seven stocks searched on time bars over the test period using the Directional Change method~\cite{glattfelder2011patterns,adegboye2023algorithmic}, with a fixed reversal threshold of $\theta=0.05$. Gray lines show closing prices, while black dots mark the identified peaks and dips, representing idealized selling and buying points, respectively.}
    \label{fig:mag7_gt}
\end{figure*}

\begin{figure*}[tb]
    \centering
    \includegraphics[width=\linewidth]{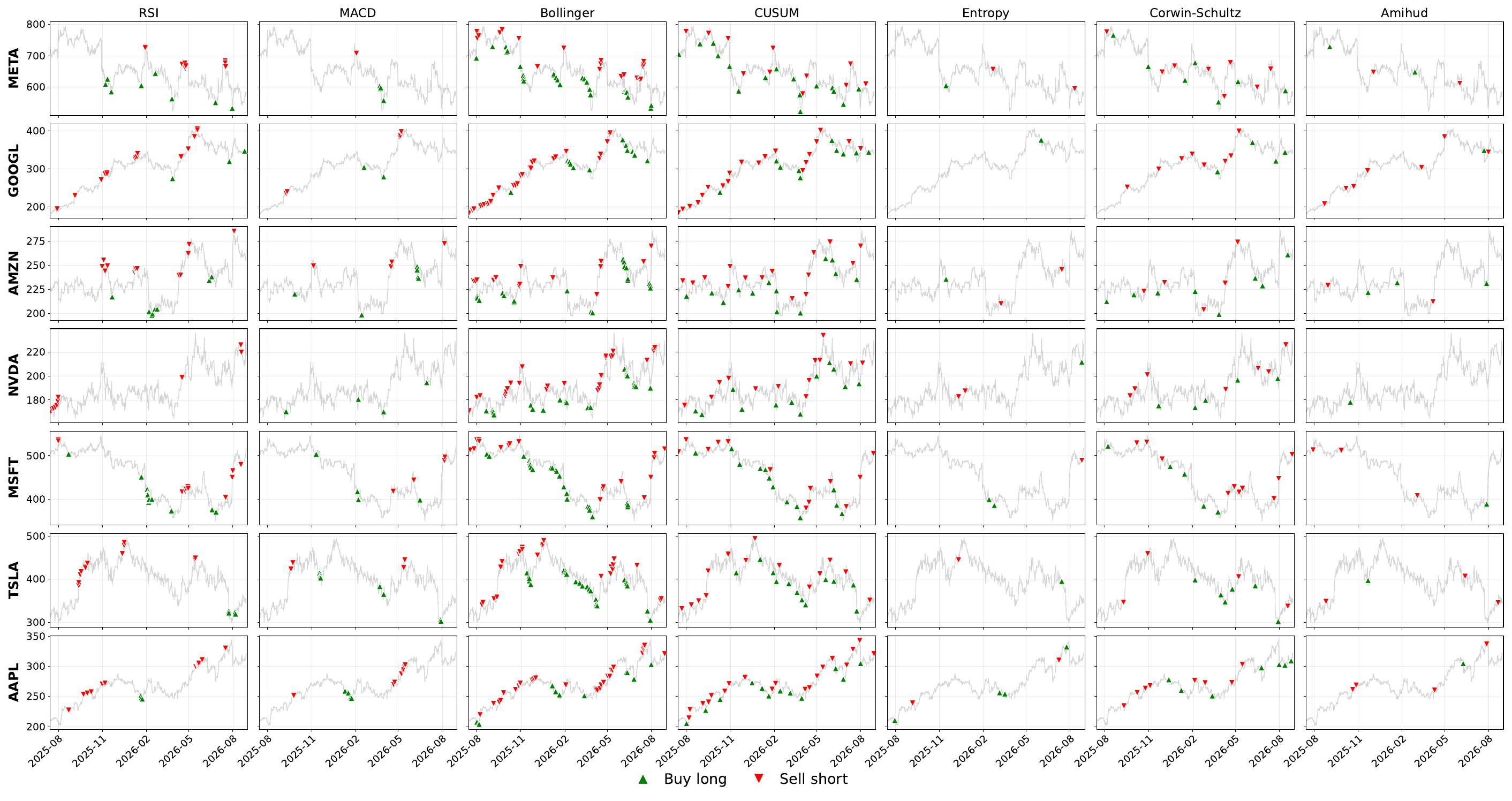}
    \caption{Market entry events identified on time bars over the test period by seven event-construction methods for the Magnificent Seven stocks. Gray lines show closing prices. Green and red upward triangles indicate suggested long and short entries, respectively. Ideally, these signals should occur near the reference dips and peaks shown in Figure~\ref{fig:mag7_gt}, respectively.}
    \label{fig:MAGA7_market_entry_time_bars}
\end{figure*}

\begin{figure*}[tb]
    \centering
    \includegraphics[width=\linewidth]{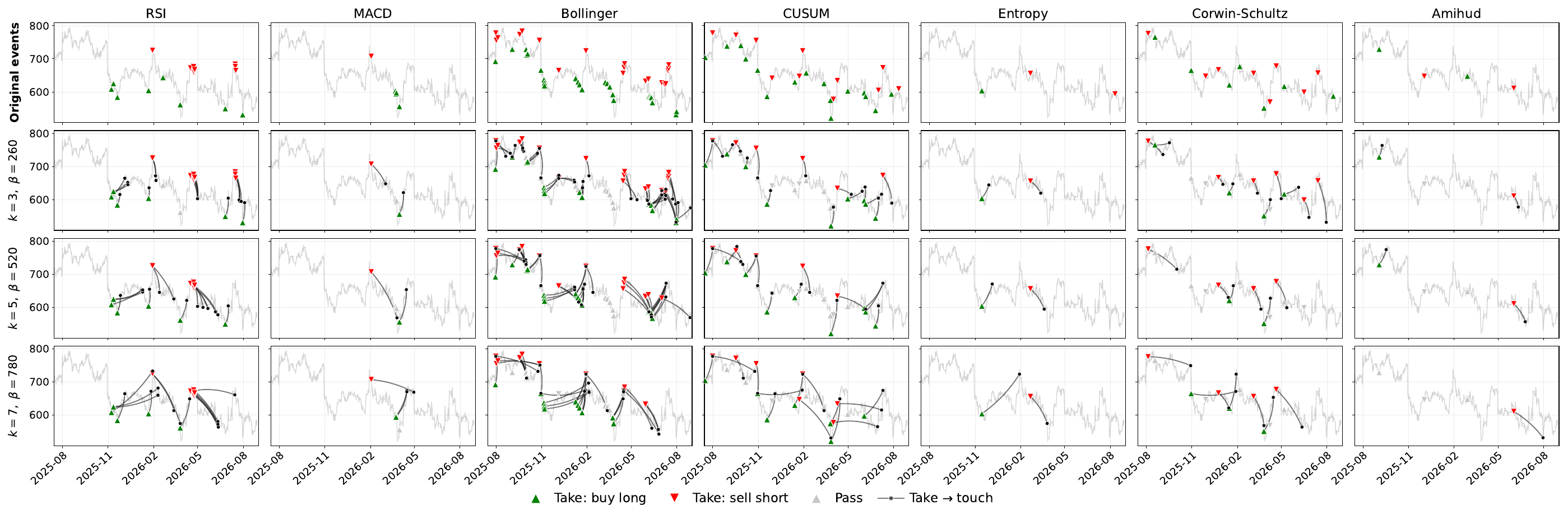}
    \caption{Meta-labeling of market entry events on time bars over the test period for META under different target-return scaling factor $k$ and maximum holding periods $\beta$. Events are labeled `Take' if the target return is reached within the holding period, and `Pass' otherwise. Black lines connect the price paths from `Take' events to their target-barrier touch points.}
    \label{fig:META_meta_labeling_time_bars}
\end{figure*}

Specifically, Figure~\ref{fig:mag7_gt} shows the reference peaks and dips searched out for the Magnificent Seven stocks using the Directional Change method \cite{glattfelder2011patterns,adegboye2023algorithmic}. These turning points represent idealized buying and selling opportunities ex post and serve as ground truth for evaluating the constructed events. Figure~\ref{fig:MAGA7_market_entry_time_bars} shows the long and short market entry events generated by different methods. As shown, Bollinger- and CUSUM-based events can generate relatively frequent signals, including some away from reference turning points, whereas Entropy- and Amihud-based events produce fewer signals but can suggest market entry opportunities near turning points missed by other events. Additional results for all instruments are provided in Appendix~\ref{appendix:Supplementary Experimental Results}. 
Figure~\ref{fig:META_meta_labeling_time_bars} illustrates the meta-labeling outcomes using META as an example, distinguishing events that achieve their target returns (Take) from those that do not (Pass) under different return targets and holding periods. 

\begin{figure}[tb]
    \centering
    \includegraphics[width=0.92\columnwidth]{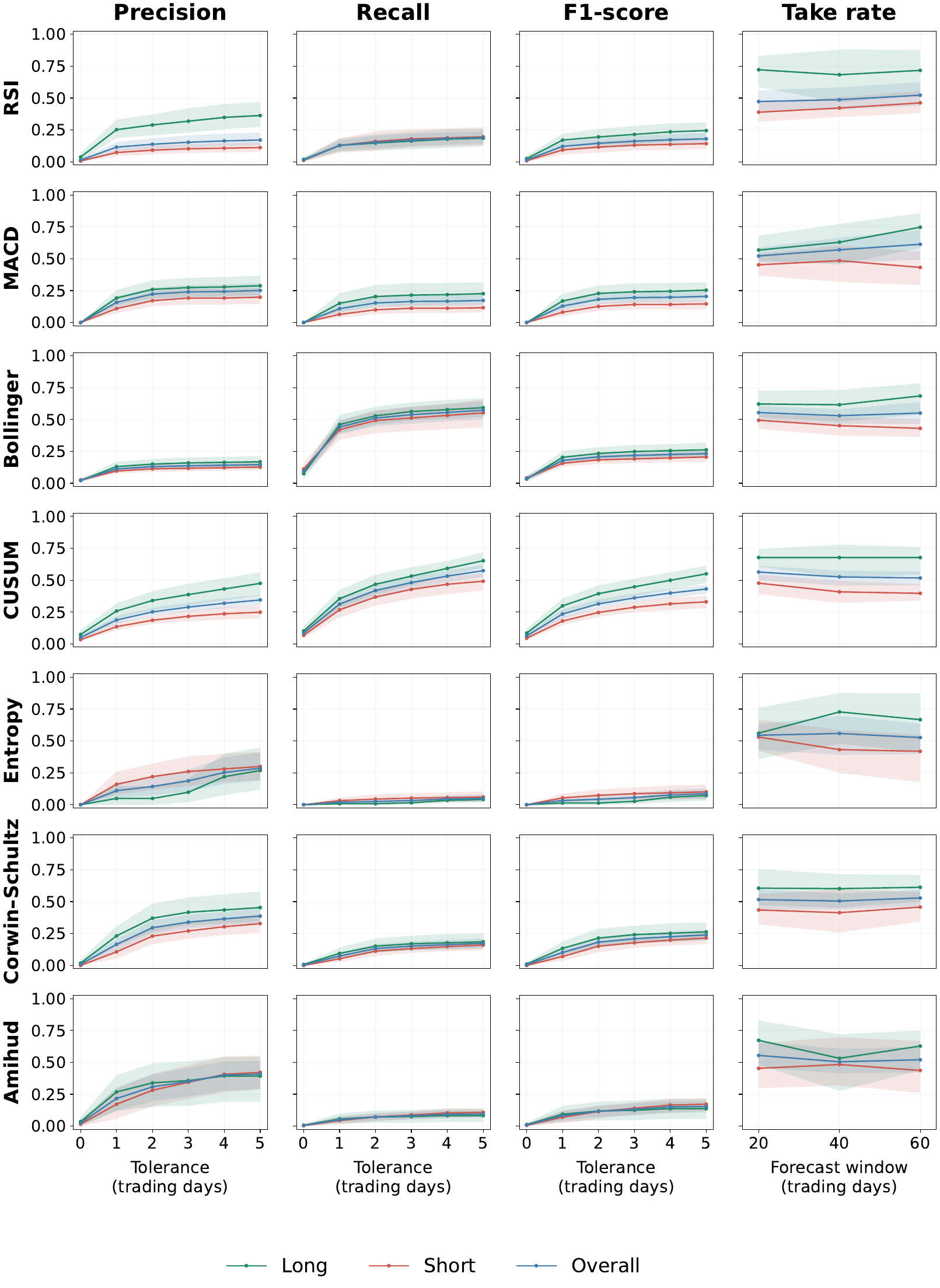}
    \caption{Event construction performance and meta-label take rates across all instruments on time bars over the test period. Precision, recall, and F1-score are evaluated against reference turning points using matching tolerances. 
    % of 0--5 trading days. 
    Take rates are reported for different holding periods. 
    % Long, short, and overall results are shown with pointwise 95\% confidence bands from 1,000 moving-block bootstrap replications using 20-trading-day blocks.
    } 
    \label{fig:event_evaluation}
\end{figure}

Figure~\ref{fig:event_evaluation} summarizes the quantitative results across all instruments in terms of precision, recall, F1-score, and Take rate. Together, these results highlight the complementary strengths of different event construction methods in suggesting potential market entry opportunities more sufficiently.

% \begin{figure*}[tb]
%     \centering
%     \includegraphics[width=\linewidth]{Fig/MAGA7_market_entry_dollar_bars.pdf}
%     \caption{Dollar bars}
%     \label{fig:XXX}
% \end{figure*}

\subsection{Feature Analysis and Selection}
\label{sec:Feature Analysis}

\begin{figure}[tb]
    \centering
    \includegraphics[width=\columnwidth]{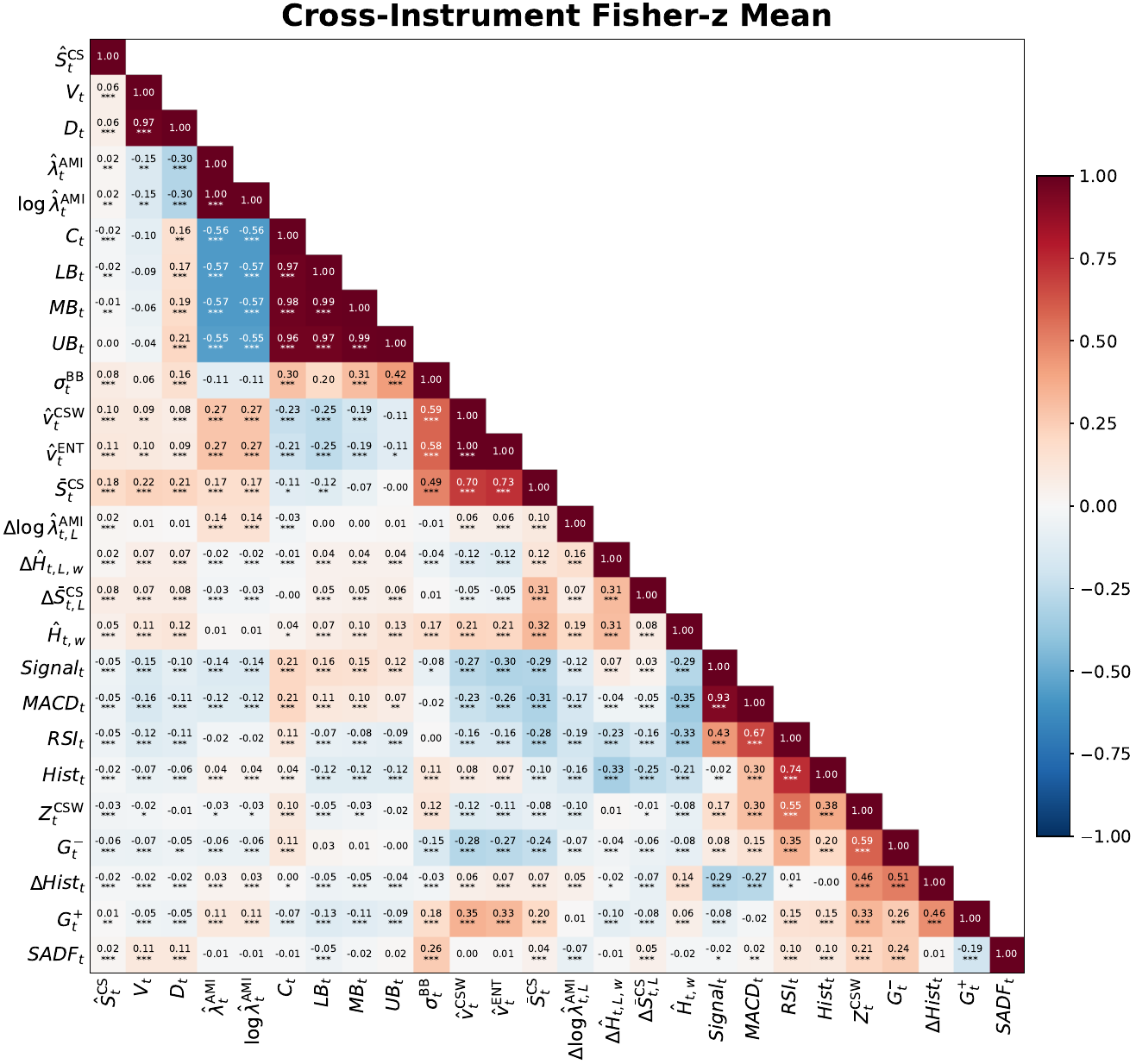}
    \caption{Cross-instrument Fisher-$z$ mean of Spearman correlations across all instruments on time bars over the training period, defined as $\tanh\left(\frac{1}{|\mathcal{S}_{ij}|}\sum_{s\in\mathcal{S}_{ij}}\operatorname{arctanh}(\rho_{s,ij}^{\mathrm{S}})\right)$. Significance is denoted by $^{*}p<0.05$, $^{**}p<0.01$, and $^{***}p<0.001$.}   \label{fig:indicator_correlation_spearman_fisher_z_mean}
\end{figure}

A correlation analysis is conducted on the intermediate quantities generated during event construction in Section~\ref{sec:Event Construction} using the training set only, with each quantity treated as a feature $F_{s,t}^{(m)}$, where $s$ indexes the instrument, and $t$ indexes the bar. 
Based on time bars, pairwise feature correlations are measured using Pearson and Spearman correlation coefficients, with statistical significance assessed across instruments using a two-sided Wilcoxon signed-rank test. 
% The results are shown in Figure~\ref{fig:indicator_correlation_spearman_fisher_z_mean} and Figures~\ref{fig:indicator_correlation_spearman_instrument_median}, \ref{fig:indicator_correlation_spearman_instrument_iqr}, \ref{fig:indicator_correlation_spearman_annual_iqr}, \ref{fig:indicator_correlation_pearson_fisher_z_mean}, \ref{fig:indicator_correlation_pearson_instrument_median}, \ref{fig:indicator_correlation_pearson_instrument_iqr}, and \ref{fig:indicator_correlation_pearson_annual_iqr} in the appendices.
Figures~\ref{fig:indicator_correlation_spearman_fisher_z_mean} and~\ref{fig:indicator_correlation_pearson_fisher_z_mean} show the cross-instrument Fisher-$z$ correlation means; Figures~\ref{fig:indicator_correlation_spearman_instrument_median} and \ref{fig:indicator_correlation_pearson_instrument_median} show the cross-instrument correlation medians; Figures~\ref{fig:indicator_correlation_spearman_instrument_iqr} and~\ref{fig:indicator_correlation_pearson_instrument_iqr} show the cross-instrument correlation interquartile ranges (IQRs); and Figures~\ref{fig:indicator_correlation_spearman_annual_iqr} and~\ref{fig:indicator_correlation_pearson_annual_iqr} show the annual correlation IQRs, respectively. The results show that strong feature correlations remain largely consistent across instruments and years, whereas moderate correlations exhibit greater variability.

Prior empirical studies suggest three important categories of stock return predictors, including price trends~\cite{jegadeesh1990evidence,moskowitz2012time,gu2020empirical}, liquidity~\cite{chordia2000commonality,amihud2002illiquidity,gu2020empirical}, and risk measures~\cite{daniel2016momentum,gu2020empirical}. Accordingly, the intermediate features are classified and preliminarily selected based on the correlation analysis results, as listed in Table~\ref{tab:feature_groups}. The Bollinger-band levels $LB_t$, $MB_t$, and $UB_t$ are excluded as separate predictors due to their high correlations with $C_t$ (Pearson $\approx 0.97$--$0.98$; Spearman $\approx 0.96$--$0.98$). Within the principal categories, $Signal_t$ is excluded due to its algebraic dependence on $MACD_t$ and $Hist_t$, while $\hat{\lambda}_t^{\mathrm{AMI}}$ is omitted in favor of its logarithmic representation (Spearman $\approx 1.00$). Although $V_t$ and $D_t$ are strongly correlated (Pearson $= 0.96$; Spearman $= 0.97$), both are provisionally retained as alternative candidates for subsequent predictive evaluation, whereas $\hat v_t^{\mathrm{CSW}}$ is excluded due to its near-perfect correlation with $\hat v_t^{\mathrm{ENT}}$ (Pearson and Spearman $\approx 1.00$). The six additional candidates are retained to assess their potential incremental predictive information despite some moderate dependencies with existing features. For the 13 principal candidates excluding the baseline price $C_t$, mean absolute Pearson and Spearman correlations are higher within categories ($0.220$ and $0.208$) than between categories ($0.140$ and $0.119$), respectively, supporting the proposed economic grouping while indicating that the categories are not statistically independent.

\begin{figure}[tb]
    \centering
    \includegraphics[width=\columnwidth]{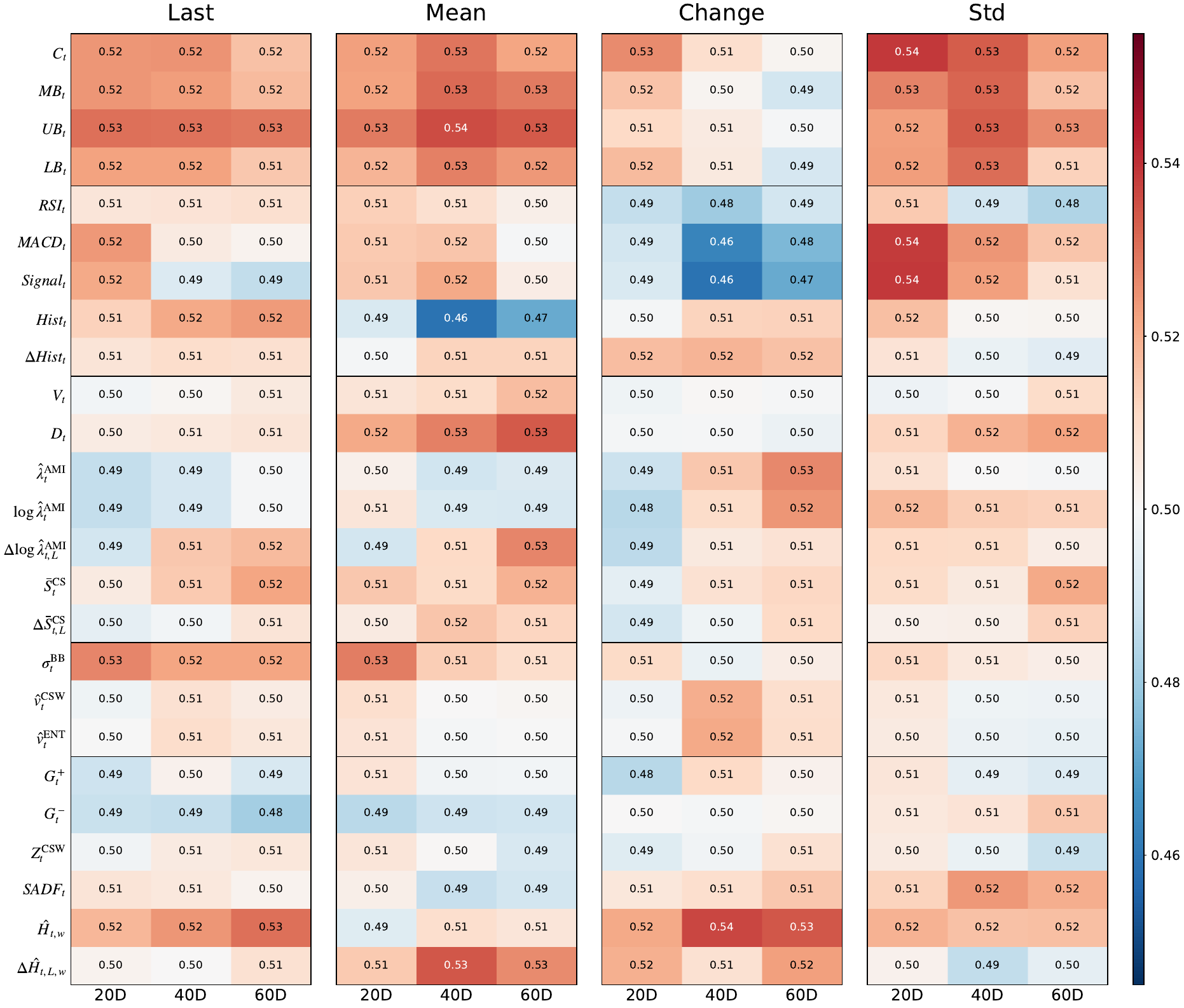}
    \caption{Predictive strength of features for label classification across all instruments on time bars over the training period. Each cell reports the ROC-AUC for distinguishing `Take' from `Pass'. The four panels summarize different statistics of each feature over a historical window of 780 bars, under the various trading-day labeling configurations.}   
    \label{fig:training_feature_auc}
\end{figure}

Following the correlation analysis, the predictive strength of the intermediate features are further evaluated for meta-label outcomes using ROC-AUC, considering their last values, means, changes, and standard deviations over a historical window of $780$ bars, as shown in Figure~\ref{fig:training_feature_auc}. 
% Most AUC values range from approximately 0.46 to 0.54, indicating relatively weak individual predictive power, although values below 0.50 may suggest inverse relationships. 
% Notably, historical changes in entropy, the standard deviation of MACD, and average dollar volume exhibit relatively stronger predictive signals, with AUC values reaching approximately 0.53–0.54. While price and Bollinger Band levels also show moderate predictive strength, their high correlations suggest substantial information redundancy. 
Combining these findings with the correlation analysis and return predictability analyses, five features are selected: $MACD_t$, $\Delta \log \hat{\lambda}_{t,L}^{AMI}$, $\overline{S}_t^{CS}$, $\sigma_t^{BB}$, and $\hat{H}_{t,w}$.

% \begin{figure*}[tb]
%     \centering
%     \includegraphics[width=\linewidth]{Fig/indicator_correlation_spearman.pdf}
%     \caption{Cross-Instrument and Temporal Dependence of Financial Indicators: Spearman Correlation}
%     \label{fig:XXX}
% \end{figure*}

\begin{table}[tb]
\centering
\small
\caption{Selection of intermediate features based on correlation analysis across all instruments on time bars over the training period. Underlined features denote the final subset selected, whereas non-underlined features represent preliminary candidates.}
\label{tab:feature_groups}
\begin{tabular}{@{}p{0.30\linewidth}p{0.67\linewidth}@{}}
\hline
\textbf{Category} & \textbf{Selected Features} \\
\hline
Price trends
& \underline{$MACD_t$}, $Hist_t$, $\Delta Hist_t$, $RSI_t$ \\
Liquidity
& $V_t$, {$D_t$}, $\log\hat{\lambda}_t^{\mathrm{AMI}}$, \underline{$\Delta\log\hat{\lambda}_{t,L}^{\mathrm{AMI}}$}, \underline{$\bar S_t^{\mathrm{CS}}$}, $\Delta\bar S_{t,L}^{\mathrm{CS}}$ \\
Risk measures
& $\hat v_t^{\mathrm{ENT}}$, \underline{$\sigma_t^{\mathrm{BB}}$} \\
Additional candidates
& \underline{$\hat H_{t,w}$}, $\Delta\hat H_{t,L,w}$, $G_t^+$, $G_t^-$, $Z_t^{\mathrm{CSW}}$, $SADF_t$ \\
\hline
\end{tabular}
\end{table}

\subsection{Performance Comparison}
\label{sec:Performance Comparison}

Table~\ref{tab:long_short_moe} compares the overall test-set performance of the Mixture-of-Experts (MoE) model and its four constituent experts: CNN-LSTM-ResNet, CNN-Transformer, TiRex, and Chronos-2, across different triple-barrier configurations. \textit{Average Precision (AP)} summarizes precision across recall levels, while $\Delta AP=AP-\pi$ measures its improvement over the random-ranking baseline, where $\pi$ denotes the observed TAKE rate. \textit{PR-AUC} measures the area under the precision–recall curve, whereas \textit{PC-AUC} measures the average precision when progressively selecting more events, starting with those having the highest predicted TAKE probabilities. Similarly, \textit{Return–Coverage AUC} measures the average realized return as an increasing proportion of top-ranked events is selected, while \textit{Return IC} measures the Spearman rank correlation between predicted TAKE probabilities and realized returns. Higher values indicate better performance for all metrics. Trainable models were optimized through automated hyperparameter search using \textit{Optuna}~\cite{akiba2019optuna}, selected based on validation performance, and frozen for test-set evaluation.

The results in Table~\ref{tab:long_short_moe} reveal distinct performance patterns between Buy Long and Sell Short decisions. For Buy Long decisions, MoE performs better under shorter-term configurations, while individual experts become more competitive as the prediction horizon increases. Conversely, for Sell Short decisions, individual experts exhibit stronger performance under shorter-term configurations, whereas MoE becomes more competitive over longer horizons. These findings highlight the dependence of model performance on trading direction and prediction horizon. It is worth noting that this comparison assumes that TiRex, a zero-shot pretrained foundation model, was not exposed to the stock-price data from the test period during pretraining. 

For more detailed performance evaluation results, in Appendix~\ref{appendix:Supplementary Experimental Results}, Tables~\ref{tab:bar_type_buy_long_test} and~\ref{tab:bar_type_sell_short_test} compare model performance across different bar types, while Tables~\ref{tab:event_type_buy_long_b260_k3}--\ref{tab:event_type_buy_long_b780_k7} and Tables~\ref{tab:event_type_sell_short_b260_k3}--\ref{tab:event_type_sell_short_b780_k7} report the corresponding results across different event types and triple-barrier configurations. The results reveal substantial heterogeneity in model performance across trading directions, bar types, and event types, with no single model consistently outperforming the others across all settings.

\begin{table*}[t]
\centering
\fontsize{8.5pt}{10pt}\selectfont
\setlength{\tabcolsep}{2.7pt}
\caption{Test-set performance of the models on long- and short-side events under different triple-barrier configurations. $\pi$ denotes the observed TAKE rate, an approximate random-ranking AP baseline. $\Delta\mathrm{AP}=\mathrm{AP}-\pi$ measures the improvement over this baseline. The best and second-best results within each configuration are highlighted in bold and underline, respectively.}
\label{tab:long_short_moe}
{%
\begin{tabular}{cclcccccc}
\toprule
$(\beta,k)$ & Baseline $\pi$ & Model & AP $\uparrow$ & $\Delta\mathrm{AP}\;\uparrow$ & PR-AUC $\uparrow$ & PC-AUC $\uparrow$ & Return--Coverage AUC $\uparrow$ & Return IC $\uparrow$ \\
\midrule
\multicolumn{9}{l}{\textbf{Buy long}} \\
\midrule
\multirow{5}{*}{$(260,3)$} & \multirow{5}{*}{0.61775}
& CNN-LSTM-ResNet & 0.62327 & +0.00552 & 0.62305 & 0.62229 & 0.01118 & 0.01856 \\
& & CNN-Transformer & \underline{0.63285} & \underline{+0.01510} & 0.63260 & \underline{0.63235} & 0.01039 & 0.02238 \\
& & TiRex & 0.62843 & +0.01068 & \underline{0.64330} & 0.62783 & \underline{0.01160} & \underline{0.04642} \\
& & Chronos-2 & 0.62330 & +0.00555 & 0.61366 & 0.62449 & 0.01080 & 0.03286 \\
& & MoE & \textbf{0.65946} & \textbf{+0.04171} & \textbf{0.65935} & \textbf{0.65643} & \textbf{0.01455} & \textbf{0.10036} \\
\midrule
\multirow{5}{*}{$(520,5)$} & \multirow{5}{*}{0.62922}
& CNN-LSTM-ResNet & 0.62774 & -0.00148 & 0.62763 & 0.62678 & 0.01907 & -0.01123 \\
& & CNN-Transformer & 0.62098 & -0.00824 & 0.62073 & 0.62041 & 0.01745 & 0.00322 \\
& & TiRex & \textbf{0.64886} & \textbf{+0.01964} & \textbf{0.66807} & \textbf{0.64998} & \underline{0.02178} & \textbf{0.08749} \\
& & Chronos-2 & 0.62995 & +0.00073 & 0.60511 & 0.62579 & 0.01802 & 0.01638 \\
& & MoE & \underline{0.63364} & \underline{+0.00442} & \underline{0.63338} & \underline{0.63328} & \textbf{0.02186} & \underline{0.08628} \\
\midrule
\multirow{5}{*}{$(780,7)$} & \multirow{5}{*}{0.67068}
& CNN-LSTM-ResNet & 0.65102 & -0.01966 & 0.65081 & 0.64927 & 0.02283 & -0.02885 \\
& & CNN-Transformer & \textbf{0.70957} & \textbf{+0.03889} & \underline{0.70965} & \underline{0.70675} & \underline{0.03196} & 0.05539 \\
& & TiRex & \underline{0.70578} & \underline{+0.03510} & \textbf{0.73315} & \textbf{0.71079} & \textbf{0.03417} & \textbf{0.11537} \\
& & Chronos-2 & 0.66718 & -0.00350 & 0.65122 & 0.66264 & 0.02764 & 0.02269 \\
& & MoE & 0.65942 & -0.01126 & 0.65925 & 0.65346 & 0.02663 & \underline{0.06937} \\
\midrule
\multicolumn{9}{l}{\textbf{Sell short}} \\
\midrule
\multirow{5}{*}{$(260,3)$} & \multirow{5}{*}{0.48020}
& CNN-LSTM-ResNet & 0.44837 & -0.03183 & \underline{0.45636} & 0.44363 & -0.00409 & \underline{-0.01438} \\
& & CNN-Transformer & 0.44837 & -0.03183 & 0.44822 & 0.44644 & -0.00478 & -0.07071 \\
& & TiRex & \textbf{0.49398} & \textbf{+0.01378} & \textbf{0.50723} & \textbf{0.49701} & \textbf{-0.00139} & \textbf{-0.00125} \\
& & Chronos-2 & \underline{0.46456} & \underline{-0.01564} & 0.42826 & 0.45109 & -0.00437 & -0.05144 \\
& & MoE & 0.45445 & -0.02575 & 0.45419 & \underline{0.45272} & \underline{-0.00375} & -0.05183 \\
\midrule
\multirow{5}{*}{$(520,5)$} & \multirow{5}{*}{0.43938}
& CNN-LSTM-ResNet & \underline{0.45914} & \underline{+0.01976} & 0.45893 & \underline{0.45702} & \underline{-0.00565} & \textbf{0.05149} \\
& & CNN-Transformer & 0.43808 & -0.00130 & 0.43784 & 0.43749 & -0.00649 & 0.02096 \\
& & TiRex & 0.44924 & +0.00986 & 0.45988 & 0.45128 & -0.00823 & -0.03421 \\
& & Chronos-2 & 0.44319 & +0.00381 & \textbf{0.48000} & 0.44649 & -0.00699 & -0.01467 \\
& & MoE & \textbf{0.47187} & \textbf{+0.03249} & \underline{0.47166} & \textbf{0.46933} & \textbf{-0.00400} & \underline{0.02166} \\
\midrule
\multirow{5}{*}{$(780,7)$} & \multirow{5}{*}{0.43286}
& CNN-LSTM-ResNet & 0.44880 & +0.01594 & 0.44862 & 0.44567 & -0.00775 & \textbf{0.07912} \\
& & CNN-Transformer & 0.44104 & +0.00818 & 0.44081 & 0.44014 & -0.01000 & -0.02791 \\
& & TiRex & \underline{0.46534} & \underline{+0.03248} & 0.48222 & \underline{0.47044} & \underline{-0.00736} & 0.05091 \\
& & Chronos-2 & 0.44564 & +0.01278 & \textbf{0.50050} & 0.45280 & -0.00835 & 0.02957 \\
& & MoE & \textbf{0.48522} & \textbf{+0.05236} & \underline{0.48496} & \textbf{0.48001} & \textbf{-0.00576} & \underline{0.06784} \\
\bottomrule
\end{tabular}%
}
\end{table*}

\section{Conclusion and Future Work}
\label{sec:Conclusion and Future Work}

This work studies anticipatory medium-term quantitative trading through a two-stage meta-labeling framework that consists of interpretable market entry events with learning-based methods to identify lower-risk trading opportunities. Specifically, candidate entry events are constructed using technical indicators, statistical signals, and market microstructure measures to identify potential stock price turning points, aiming to maximize future returns or minimize losses. However, anticipatory trading usually has greater risk, as stock prices may continue moving against expectations rather than reversing. Instead of relying solely on traders' individual experience and subjective judgment, this work employs deep learning models to capture hidden, complex market patterns and classify whether each candidate entry should be taken or passed. Furthermore, a Mixture-of-Experts (MoE) framework is developed to incorporate market conditions by dynamically assigning greater weights to models that have demonstrated stronger predictive performance under recent market conditions.

Future work will explore the development of different live trading strategies based on the proposed framework, including the integration of confirmation events constructed but not utilized in the current work. Further research will also investigate market trend continuation and reversal from a game-theoretic perspective and explore hedging strategies to further manage trading risks.

\section{Clarifications and Acknowledgments} 
\label{sec:Clarifications and Acknowledgments}

This work is for research purposes only and does not constitute investment advice. The market data were obtained through the Alpaca API and are not redistributed due to applicable data licensing restrictions. To reduce the risk of misuse in live trading, the code and key parameters are not publicly released at this stage. For reproducibility and verification, the code, key parameters, and non-restricted intermediate results are available from the author upon reasonable request, subject to applicable licensing requirements.

LLMs were used solely as supporting tools, while the original research contributions were developed by the author. Specifically, they were used to: (1) check grammar and improve clarity; (2) conduct comprehensive searches for relevant literature and verify related work summaries to ensure fair and objective descriptions and comparisons; (3) review code for correctness and consistency with the proposed methods; and (4) identify common flaws in mathematical derivations and experimental designs and suggest improvements based on established practices. All LLM-assisted outputs were ultimately reviewed and verified by the author, who retains full responsibility for the research and its conclusions.

This work received no specific funding. All computing expenses were personally covered by the author.
% , using privately owned computing resources and self-funded cloud services. 
The research ideas were developed independently, informed by the author's occasional, non-professional personal investment experience, which did not involve high-frequency trading, pattern day trading, or trading on behalf of others. 
% The author is open to internship and employment opportunities in quantitative research, quantitative trading, and data analysis, as well as research collaborations or funding for future work on hedging, portfolio construction, and risk management.

% \bibliographystyle{ACM-Reference-Format}
\bibliographystyle{unsrtnat}
\bibliography{yue}

% \clearpage
\appendix

\section{Related Works}
\label{appendix：Related Works}

\subsection{Meta-labeling}

In Joubert's work~\cite{joubert2022meta}, daily returns are synthetically generated from a single or dual autoregressive process \textit{AR(3)}. A long-only primary strategy goes long when the return change is positive and exits otherwise, while a logistic regression secondary model uses the three most recent returns and, in the dual-regime setting, a lagged regime indicator to predict whether each primary signal is correct. The resulting probability is used for position sizing, either with a binary threshold of $0.5$ or an ECDF-based continuous rule. 
Meyer et al.~\cite{meyer2022meta} conceptually extend Joubert~\cite{joubert2022meta} with feature- and strategy-driven meta-labeling architectures. Feature-driven architectures emphasize how information is extracted and exploited from the data: sequential models take raw input features and feed outputs and evaluation statistics from one secondary model into the next, while conditional models fit separate secondary models to specific market states or regimes. Strategy-driven architectures instead take into consideration the properties of the underlying trading strategy, such as using separate secondary models for long and short positions. They also introduce inverse meta-labeling, which uses feature importance from the secondary model to identify informative features and improve the primary model.
Meyer et al.~\cite{meyer2023meta} use isotonic regression to calibrate secondary model outputs, finding that calibration significantly improves fixed position-sizing methods, whereas ECDF and SOPS gain no significant advantage.

% The results show that ensembles outperform single-base learners when the data contain multiple regimes and improve model efficiency by reducing false positives; LightGBM and dynamically selected RF deliver the most robust performance.

Sang et al.~\cite{sang2019improving} use daily closing prices from $45$ U.S. stocks and nine S\&P 500 sector ETFs to generate buy or sell signals based on the 20-day Simple Moving Average (SMA), with price above or below SMA; the $14$-day RSI, with a threshold of $50$; and MACD(12,26,9), with a threshold of zero. For each of the three trading strategies, a separate single-hidden-layer LSTM is trained on the previous seven days of closing prices to predict daily price changes, using realized price differences as training targets. 
% The network's predictions are then used to determine when the corresponding trading strategy is more likely to succeed and whether its signals should be followed.
% Using 2014 data for training and 2015 data for testing, the LSTM-enhanced strategies improve annual cumulative profits over their standalone counterparts in six of nine sectors for SMA and RSI, and five of nine sectors for MACD, assuming end-of-day execution without transaction costs.

Isufaj et al.~\cite{isufaj2026two} use four time-series foundation models, including Chronos~\cite{ansari2024chronos}, Chronos-Bolt~\cite{ansari2024chronos}, TimeGPT-1~\cite{garza2023timegpt}, and TiRex~\cite{auer2026tirex}, as alternative primary models to generate daily forecasts over a 7-day horizon from rolling 90-day windows of daily closing prices. Chronos and Chronos-Bolt are fine-tuned using AutoGluon~\cite{shchur2023autogluon}, while TimeGPT-1 and TiRex are used in a zero-shot setting. Their forecasts are converted into ``up'', ``down'', or ``same'' signals using a 0.2\% threshold on the fixed-horizon return between the current closing price and the predicted closing price seven days ahead. Chronos and Chronos-Bolt generate 30 forecast paths to estimate directional probabilities, with thresholds selected using validation-set ROC curves, while TimeGPT-1 and TiRex use point forecasts. Separate up- and down-side CNN--Transformer secondary models are then trained on historical closing-price sequences to predict meta-label probabilities. The resulting probabilities determine selective execution through risk--coverage optimization.

\subsection{Ensemble Learning for Quantitative Trading}

Cagliero et al.~\cite{cagliero2023shortlisting} use historical directions of daily OHLCV from 500 S\&P 500 and 40 FTSE MIB40 constituent stocks to predict next-day closing-price directions (uptrend, downtrend, or flat) with a 1\% threshold. For each stock, separate prediction models are trained and updated daily using at least six months of historical data. Eight methods are evaluated independently, including MLP, SVC, Gaussian Naive Bayes, decision trees, Random Forest (RF) as an ensemble classifier, LSTM, ARIMA, and exponential smoothing. Machine learning recommendations are then shortlisted using Japanese candlestick patterns recognized through TA-Lib, subject to expert-defined reliability and freshness constraints. Three agreement strategies are applied: conservative (requiring pattern-based recommendations to exist and all agree), speculative (following recommendations unless all are opposed), and mixed (following recommendations unless at least one is opposed).

Thumm et al.~\cite{thumm2023ensemble} empirically extend the two prior works~\cite{joubert2022meta, meyer2022meta} by applying ensemble learning to the secondary model. Following Joubert~\cite{joubert2022meta}, they retain the same long-only primary model while replacing the single secondary classifier with ensemble-based alternatives. They generate synthetic AR(3) returns under four regimes combining positive/negative algebraic signs with low/high volatility. The binary meta-label indicates whether the primary model's long signal results in a gain or loss, and the secondary models use recent returns and a lagged regime indicator as inputs. A logistic-regression secondary model serves as the baseline, against which three ensemble secondary models are compared: LightGBM~\cite{ke2017lightgbm} as a sequential gradient-boosting ensemble, DES RF as a homogeneous dynamic ensemble with random forest, and DES Pool as a heterogeneous dynamic ensemble combining LR, decision tree, SVC, Naive Bayes, and MLP classifiers. The two dynamic ensembles use KNORA-U~\cite{ko2008dynamic} for local classifier selection and weighted voting.

Han et al.~\cite{han2024selective} use daily OHLCV data from 38 NASDAQ and 33 KOSPI stocks. Unlike conventional up-down labeling, which treats all observed stock price fluctuations equally and introduces substantial noise into the training data, their Selective Genetic Algorithm (SGA) labeling method optimizes up-down training labels based on historical trading performance. For each stock, SGA randomly generates 300 candidate label sets, evolves them through selection, crossover, and mutation, and applies instance selection to retain only the first instance among consecutive identical labels. After 1,000 generations, the label set with the highest fitness value is selected to train LR, NN, and XGB models using 47 technical indicators extracted with TA-Lib as inputs. The predicted labels are aggregated through an ensemble method, where a final prediction is made only if the models' predicted labels are identical; otherwise, the prediction is excluded.

\subsection{Mixture-of-Experts for Quantitative Trading}

Zheng et al.~\cite{zheng2026factormoe} use daily data covering the constituent stocks of the CSI 300, CSI 500, and CSI 800 indices to predict returns over the next 20 trading days using 40-day rolling windows. Candidate formulaic alpha factors are mined from OHLCV and VWAP using AlphaGen~\cite{yu2023generating} (RL), AlphaForge~\cite{shi2025alphaforge} (GANs), and AlphaAgent~\cite{tang2025alphaagent} (LLMs). Their FactorMoE framework employs two parallel modules: MACoE, which uses 54 technical indicators and 18 market breadth and sentiment features, and PACoE, which evaluates recent factor performance using IC, RankIC, and cross-sectional regression slopes. Both modules combine routing-based expert networks~\cite{shazeer2017outrageously}, chained expert refinement~\cite{wang2025chain}, and multi-head attention~\cite{vaswani2017attention} to score candidate factors. The scores are fused through a learnable parameter, followed by Gumbel-perturbed Top-k selection to dynamically activate and weight factors. The combined factor values are passed to a linear predictor to forecast stock returns.

Liu and Lo~\cite{liu2025llm} use daily stock prices and news headlines from MSFT and AAPL over 2006--2016 to predict next-day stock price movements using five-day rolling windows. Their LLMoE framework employs Llama 3.2 as an LLM-based router to integrate numerical stock features and textual news data, classify market conditions as optimistic or pessimistic, and dynamically select one of two specialized Feedforward Neural Network (FNN) experts. Each expert is trained on instances associated with the corresponding market condition (i.e., optimistic or pessimistic) and uses 55 numerical inputs, comprising 11 daily features over five trading days, including price ratios, daily price changes, and rolling deviations from 5- to 30-day moving averages, to predict next-day price direction. The selected expert's predictions are used to generate an All-in All-out trading strategy, investing all available cash for positive price movements and liquidating all holdings for negative price movements.

\subsection{Anticipatory (Left-side) Quantitative Trading}

Hadad et al.~\cite{hadad2024machine} investigate pairs trading, which involves simultaneously buying and selling two closely related securities to profit from changes in their relative prices. They use one-minute price data from 2022 for pairs of ordinary and preferred shares of three Brazilian companies. BiLSTM with attention, Transformers, N-BEATS, N-HiTS, and TCNs are employed to predict next-minute price ratios using 50-time-step rolling windows. Their reversion strategy assumes that an increase (decrease) in the current price ratio will be followed by a decrease (increase), whereas the pure forecasting strategy trades based on the predicted ratio change. The proposed hybrid strategy trades only when both strategies agree, selling stock A and buying stock B when the ratio increases but is predicted to decrease, and vice versa. Static and dynamic thresholds are further introduced to execute trades only when both the reversion and forecasting differences exceed their respective thresholds.

\section{Derivation of the Chu–Stinchcombe–White CUSUM Test on Levels}
\label{appendix:Derivation of the Chu–Stinchcombe–White CUSUM Test on Levels}

Let $y_t=\log C_t$, and $\Delta y_i=y_i-y_{i-1}$. Under the null hypothesis,
\begin{equation*}
H_0:\Delta y_i=\epsilon_i,
\end{equation*}
where $\mathbb{E}[\epsilon_i]=0$, $0<\operatorname{Var}(\epsilon_i)=\sigma^2<\infty$, and $\{\epsilon_i\}$ are independent and identically distributed (i.i.d.). For a reference bar $n<t$,
\begin{equation*}
y_t-y_n=\sum_{i=n+1}^{t}\Delta y_i=\sum_{i=n+1}^{t}\epsilon_i,
\end{equation*}
hence $\mathbb{E}[y_t-y_n]=0$, and $\operatorname{Var}(y_t-y_n)=(t-n)\sigma^2$. By the central limit theorem,
\begin{equation*}
\frac{y_t-y_n}{\sigma\sqrt{t-n}}\xrightarrow{d}\mathcal{N}(0,1),\qquad t-n\rightarrow\infty.
\end{equation*}
For the original expanding-window formulation, $\sigma^2$ is estimated as
\begin{equation*}
\widehat{\sigma}_t^{\,2}=(t-1)^{-1}\sum_{i=2}^{t}(\Delta y_i)^2\xrightarrow{p}\sigma^2.
\end{equation*}
By the continuous mapping theorem, $\widehat{\sigma}_t\xrightarrow{p}\sigma$, so $\sigma/\widehat{\sigma}_t\xrightarrow{p}1$, and Slutsky's theorem~\cite{casella2024statistical} gives
\begin{equation}
S_{n,t}
=\frac{y_t-y_n}{\widehat{\sigma}_t\sqrt{t-n}}
=\frac{y_t-y_n}{\sigma\sqrt{t-n}}\frac{\sigma}{\widehat{\sigma}_t}
\xrightarrow{d}\mathcal{N}(0,1).
\end{equation}

Because the CUSUM monitoring procedure is applied sequentially, a time-dependent boundary is required. Following Chu--Stinchcombe--White~\citep{chu1996monitoring} and Homm--Breitung~\citep{homm2012testing}, define
\begin{equation*}
\mathcal{C}_{n,t}=\frac{y_t-y_n}{\widehat{\sigma}_t},\qquad t>n.
\end{equation*}
Let $t=\lfloor nr\rfloor$ for $r>1$. Under $H_0$,
\begin{align*}
n^{-1/2}\mathcal{C}_{n,\lfloor nr\rfloor}
&=\frac{1}{\widehat{\sigma}_{\lfloor nr\rfloor}\sqrt{n}}\sum_{i=n+1}^{\lfloor nr\rfloor}\epsilon_i\\
&=\frac{\sigma}{\widehat{\sigma}_{\lfloor nr\rfloor}}
\left(
\frac{1}{\sigma\sqrt{n}}\sum_{i=1}^{\lfloor nr\rfloor}\epsilon_i
-\frac{1}{\sigma\sqrt{n}}\sum_{i=1}^{n}\epsilon_i
\right).
\end{align*}
For any finite $R>1$, the functional central limit theorem gives
\begin{equation*}
\left\{
\frac{1}{\sigma\sqrt{n}}\sum_{i=1}^{\lfloor nr\rfloor}\epsilon_i
\right\}_{r\in[1,R]}
\xrightarrow{d}
\{W(r)\}_{r\in[1,R]}
\qquad\text{in }D[1,R],
\end{equation*}
where $W(r)$ is a standard Wiener process satisfying $W(0)=0$ and $W(r)-W(s)\sim\mathcal{N}(0,r-s)$ for $0\leq s<r$. Under the stated i.i.d. assumptions, $\widehat{\sigma}_{\lfloor nr\rfloor}$ is uniformly consistent on compact monitoring intervals, and hence
\begin{equation}
\left\{
n^{-1/2}\mathcal{C}_{n,\lfloor nr\rfloor}
\right\}_{r\in[1,R]}
\xrightarrow{d}
\{W(r)-W(1)\}_{r\in[1,R]}
\qquad\text{in }D[1,R].
\end{equation}

Chu--Stinchcombe--White establish an open-ended time-dependent boundary of the form
\begin{equation}
g_{\alpha}(r)=\sqrt{r}\sqrt{b_{\alpha}+\log r},
\end{equation}
calibrated so that the asymptotic one-sided boundary-crossing probability satisfies
\begin{equation*}
\mathbb{P}\left(
\sup_{r>1}\frac{W(r)-W(1)}{g_{\alpha}(r)}>1
\right)\leq\alpha.
\end{equation*}
Since $r=t/n$, the corresponding fixed-reference rejection rule for $\mathcal{C}_{n,t}$ is
\begin{equation*}
\mathcal{C}_{n,t}>
\sqrt{t}\sqrt{b_{\alpha}+\log\left(\frac{t}{n}\right)}.
\end{equation*}
Since $S_{n,t}=\mathcal{C}_{n,t}/\sqrt{t-n}$, the algebraically corresponding fixed-reference boundary for $S_{n,t}$ is
\begin{equation}
c_{\alpha}^{\mathrm{CSW}}(n,t)
=\sqrt{\frac{t}{t-n}}
\sqrt{b_{\alpha}+\log\left(\frac{t}{n}\right)}.
\end{equation}

\citet{de2018advances} instead specifies the one-sided critical value directly as
\begin{equation}
c_{\alpha}(n,t)=\sqrt{b_{\alpha}+\log(t-n)},
\end{equation}
which is not an algebraic rescaling of $c_{\alpha}^{\mathrm{CSW}}(n,t)$ above. 
The null hypothesis is rejected when $S_{n,t}>c_{\alpha}(n,t)$.
% For the one-sided $5\%$ test, \citet{de2018advances} uses $b_{0.05}=4.6$, giving
% \begin{equation*}
% c_{0.05}(n,t)=\sqrt{4.6+\log(t-n)}.
% \end{equation*}
De Prado further notes that the reference level $y_n$ is set somewhat arbitrarily and suggests evaluating $S_{n,t}$ over backward-shifting reference points and taking
\begin{equation}
S_t=\sup_{n\in[1,t]}S_{n,t}.
\end{equation}
Then, the one-sided critical value becomes
\begin{equation}
c_{\alpha}(n^*,t)=\sqrt{b_{\alpha}+\log(t-n^*)},
\end{equation}
where $\displaystyle n^*=\arg\sup_{n\in[1,t)}S_{n,t}$.

The asymptotic derivation above uses an expanding estimator of
$\sigma^2$ whose estimation window grows with the sample size. The
implementation used in this work instead restricts both the volatility
estimate and the set of candidate reference points to a finite
look-back horizon $J_{\mathrm{CSW}}$. Specifically, define
\begin{equation}
    \widehat{\sigma}_{t,\mathrm{loc}}^{\,2}
    =
    \frac{1}{J_{\mathrm{CSW}}}
    \sum_{i=t-J_{\mathrm{CSW}}+1}^{t}
    (\Delta y_i)^2.
    \nonumber
\end{equation}
The corresponding localized statistic is
\begin{equation}
    S_{n,t}^{\mathrm{loc}}
    =
    \frac{y_t-y_n}
    {\widehat{\sigma}_{t,\mathrm{loc}}\sqrt{t-n}},
    \qquad
    n\in\{t-J_{\mathrm{CSW}},\ldots,t-1\},
    \nonumber
\end{equation}
with
\begin{equation}
    S_t^{\mathrm{loc}}
    =
    \sup_{n\in\{t-J_{\mathrm{CSW}},\ldots,t-1\}}
    S_{n,t}^{\mathrm{loc}}.
    \nonumber
\end{equation}
Because $J_{\mathrm{CSW}}$ is fixed, the consistency argument
$\widehat{\sigma}_t\xrightarrow{p}\sigma$ used in the expanding-window
derivation does not directly apply to
$\widehat{\sigma}_{t,\mathrm{loc}}$. Consequently, the asymptotic
boundary derived above is not used for the implemented statistic.

Instead, its finite-window null distribution is calibrated by Monte
Carlo simulation. For a window of length $m$, generate
$\epsilon_1,\ldots,\epsilon_m\overset{\mathrm{i.i.d.}}{\sim}
\mathcal{N}(0,1)$ and define
\begin{equation}
    \widehat{\sigma}_{m,0}
    =
    \sqrt{
    \frac{1}{m}
    \sum_{j=1}^{m}\epsilon_j^2
    },
    \qquad
    M_m
    =
    \max_{1\leq k\leq m}
    \frac{
    \sum_{j=m-k+1}^{m}\epsilon_j
    }{
    \widehat{\sigma}_{m,0}\sqrt{k}
    }.
    \nonumber
\end{equation}
The one-sided critical value is defined as
\begin{equation}
    c_{\alpha,m}^{\mathrm{CSW}}
    =
    Q_{1-\alpha}(M_m),
    \nonumber
\end{equation}
where $Q_{1-\alpha}$ denotes the $(1-\alpha)$ quantile of the simulated
null distribution. Since both numerator and denominator scale
linearly with the standard deviation of the increments, the statistic
is scale invariant, so unit-variance Gaussian increments entail no
loss of generality. In implementation, the critical values are
simulated on a grid of window lengths and interpolated on the
log-window-length scale for intermediate values of $m$.

For notational simplicity, the main text suppresses the superscript
``$\mathrm{loc}$'' and writes
$S_{n,t}$, $S_t$, and $\widehat{\sigma}_t$ for the localized
quantities.

\section{Derivation of the Supremum Augmented Dickey-Fuller Test}
\label{appendix:Derivation of the Supremum Augmented Dickey-Fuller Test}

Let $y_t=\log C_t$ and $\Delta y_t=y_t-y_{t-1}$. An ARIMA$(p,d,q)$ model consists of three components: autoregressive (AR), integrated (I), and moving average (MA). The \textit{autoregressive (AR)} component captures the relationship between a data point and its past values. An AR$(p)$ model depends on its $p$ past observations,
\begin{equation*}
y_t=c_{AR}+\sum_{i=1}^{p}\phi_i y_{t-i}+\epsilon_t,
\end{equation*}
where $c_{AR}$ is a constant, $\phi_i$ are the autoregressive coefficients with $\phi_p\neq0$, and $\epsilon_t$ denotes white noise. In the \textit{integrated (I)} component, differencing is applied $d$ times until the time series achieves stationarity. For example, $\Delta y_t=y_t-y_{t-1}$ for $d=1$ and $\Delta^2y_t=(y_t-y_{t-1})-(y_{t-1}-y_{t-2})$ for $d=2$. The \textit{moving average (MA)} component captures dependence on current and past innovations. An MA$(q)$ model is
\begin{equation*}
y_t=c_{MA}+\epsilon_t+\sum_{j=1}^{q}\theta_j\epsilon_{t-j},
\end{equation*}
where $\theta_j$ are the moving-average coefficients with $\theta_q\neq0$. Applying an ARMA$(p,q)$ model to the $d$-times differenced series gives the ARIMA$(p,d,q)$ representation,
\begin{equation}
\label{eq:ARIMA}
\Delta^d y_t=c+\sum_{i=1}^{p}\phi_i\Delta^d y_{t-i}+\epsilon_t+\sum_{j=1}^{q}\theta_j\epsilon_{t-j}.
\end{equation}

The integrated (I) component of ARIMA raises the question of whether differencing is required for stationarity. Starting from the autoregressive representation
\begin{equation*}
y_t=c_{AR}+\sum_{i=1}^{p}\phi_i y_{t-i}+\epsilon_t,
\end{equation*}
subtracting $y_{t-1}$ from both sides gives
\begin{equation}
\label{eq:SADF-1}
\Delta y_t=c_{AR}+(\phi_1-1)y_{t-1}+\sum_{i=2}^{p}\phi_i y_{t-i}+\epsilon_t.
\end{equation}
For $i\geq2$, each lagged level can be written as
\begin{equation}
\label{eq:SADF-2}
y_{t-i}=y_{t-1}-\sum_{l=1}^{i-1}\Delta y_{t-l}.
\end{equation}
Substituting Equation~(\ref{eq:SADF-2}) into Equation~(\ref{eq:SADF-1}) gives
\begin{align*}
\Delta y_t
&=c_{AR}+(\phi_1-1)y_{t-1}
+\sum_{i=2}^{p}\phi_i\left(y_{t-1}-\sum_{l=1}^{i-1}\Delta y_{t-l}\right)+\epsilon_t\\
&=c_{AR}+(\phi_1-1)y_{t-1}
+\sum_{i=2}^{p}\phi_i y_{t-1}
-\sum_{i=2}^{p}\sum_{l=1}^{i-1}\phi_i\Delta y_{t-l}+\epsilon_t\\
&=c_{AR}
+\left[(\phi_1-1)+\sum_{i=2}^{p}\phi_i\right]y_{t-1}
-\sum_{i=2}^{p}\sum_{l=1}^{i-1}\phi_i\Delta y_{t-l}+\epsilon_t\\
&=c_{AR}
+\left(\sum_{i=1}^{p}\phi_i-1\right)y_{t-1}
-\sum_{l=1}^{p-1}\sum_{i=l+1}^{p}\phi_i\Delta y_{t-l}+\epsilon_t\\
&=c_{AR}
+\left(\sum_{i=1}^{p}\phi_i-1\right)y_{t-1}
-\sum_{l=1}^{p-1}\left(\sum_{i=l+1}^{p}\phi_i\right)\Delta y_{t-l}
+\epsilon_t.
\end{align*}
Defining $\mu=c_{AR}$, $\beta=\sum_{i=1}^{p}\phi_i-1$, and
$\gamma_l=-\sum_{i=l+1}^{p}\phi_i$ gives
\begin{equation*}
\Delta y_t=\mu+\beta y_{t-1}+\sum_{l=1}^{p-1}\gamma_l\Delta y_{t-l}+\epsilon_t.
\end{equation*}
In practical implementations, the number of lagged differences is typically denoted by $L$, giving the Augmented Dickey-Fuller (ADF) regression 
\begin{equation}
\Delta y_t=\mu+\beta y_{t-1}+\sum_{l=1}^{L}\gamma_l\Delta y_{t-l}+\epsilon_t.
\end{equation}

To characterize the role of $\beta$, first consider the AR$(p)$ representation
\begin{equation*}
y_t=c_{AR}+\sum_{i=1}^{p}\phi_i y_{t-i}+\epsilon_t.
\end{equation*}
Let $B$ denote the lag operator, such that $B^i y_t=y_{t-i}$. The AR$(p)$ model can then be written as
\begin{equation*}
\left(1-\sum_{i=1}^{p}\phi_i B^i\right)y_t=c_{AR}+\epsilon_t.
\end{equation*}
Defining the autoregressive lag polynomial as
\begin{equation*}
\Phi(B)=1-\sum_{i=1}^{p}\phi_i B^i,
\end{equation*}
and replacing $B$ by a scalar $z$ gives the characteristic polynomial
\begin{equation*}
\Phi(z)=1-\sum_{i=1}^{p}\phi_i z^i.
\end{equation*}
The roots of $\Phi(z)=0$ determine the stability of the autoregressive dynamics. Since $\beta=\sum_{i=1}^{p}\phi_i-1$,
\begin{equation*}
\Phi(1)=1-\sum_{i=1}^{p}\phi_i=-\beta.
\end{equation*}
Thus, $\beta=0$ implies $\Phi(1)=0$, so $z=1$ is a unit root. If $\beta>0$, then $\Phi(1)<0$ while $\Phi(0)=1>0$, so by continuity there exists a root $z^*\in(0,1)$. Since stationarity requires all autoregressive roots to lie outside the unit circle, $|z^*|<1$ implies an explosive component. If $\beta<0$, the unit root at one is absent; provided that all roots lie outside the unit circle, the process is stationary and mean-reverting.

The same interpretation can be seen directly from the zero-lag ADF specification,
\begin{equation*}
\Delta y_t=\mu+\beta y_{t-1}+\epsilon_t,
\end{equation*}
which can be rewritten as
\begin{equation*}
y_t=\mu+(1+\beta)y_{t-1}+\epsilon_t.
\end{equation*}
For $\beta\neq0$, defining $\widetilde{y}_t=y_t+\mu/\beta$ gives
\begin{equation*}
\widetilde{y}_t=(1+\beta)\widetilde{y}_{t-1}+\epsilon_t.
\end{equation*}
Rolling back $t$ discrete steps, it obtains
\begin{equation*}
\widetilde{y}_t=(1+\beta)^t\widetilde{y}_0+\sum_{k=0}^{t-1}(1+\beta)^k\epsilon_{t-k}.
\end{equation*}
Assuming $E[\epsilon_s|y_0]=0$, the conditional expected path after $t$ steps is
\begin{equation*}
E[y_t|y_0]=-\frac{\mu}{\beta}+(1+\beta)^t\left(y_0+\frac{\mu}{\beta}\right).
\end{equation*}
Hence, for the zero-lag specification, $-2<\beta<0$ implies $|1+\beta|<1$ and mean-reverting dynamics, $\beta=0$ corresponds to a unit root, and $\beta>0$ implies $1+\beta>1$ and exponential growth away from equilibrium. The right-tailed ADF test therefore targets positive explosiveness through
\begin{equation}
H_0:\beta\leq 0,\qquad H_1:\beta > 0.
\end{equation}

% Standard unit-root and cointegration tests may fail to detect periodically collapsing bubbles, as such bubbles can resemble unit-root or stationary AR processes rather than persistent explosive behavior. The Supremum Augmented Dickey--Fuller (SADF) test addresses this problem by estimating ADF statistics at each endpoint $t$ with backwards-expanding start points:
% \begin{equation}
% \label{eq:SADF}
% SADF_t
% =\sup_{t_0\in[1,t-\tau]}\left\{ADF_{t_0,t}\right\}
% =\sup_{t_0\in[1,t-\tau]}\{\frac{\hat{\beta}_{t_0,t}}{\hat{\sigma}_{\hat{\beta}_{t_0,t}}}\},
% \qquad
% t=\tau,\ldots,T,
% \end{equation}
% where $\hat{\beta}_{t_0,t}$ is estimated on a sample starting at $t_0$ and ending at $t$, $\tau$ is the minimum sample length, and $t_0$ is the left bound of the backwards-expanding window.

Standard unit-root and cointegration tests may fail to detect
periodically collapsing bubbles, as such bubbles can resemble
unit-root or stationary autoregressive processes rather than
persistent explosive behavior. The Supremum Augmented Dickey--Fuller
(SADF) test addresses this problem by estimating ADF statistics at
each endpoint $t$ over alternative backward starting points. In its
standard form,
\begin{align*}
\label{eq:SADF-original}
    SADF_t^{\mathrm{orig}}
    &=
    \sup_{t_0\in[1,t-\tau]}
    \left\{
    ADF_{t_0,t}
    \right\} \\
    &=
    \sup_{t_0\in[1,t-\tau]}
    \left\{
    \frac{\widehat{\beta}_{t_0,t}}
    {\widehat{\sigma}_{\widehat{\beta}_{t_0,t}}}
    \right\},
\end{align*}
where $\tau$ controls the minimum admissible estimation window.

\paragraph{Capped backward-search implementation.}
For the implementation used in this work, the backward search is
restricted to windows containing between $\tau$ and $\tau_{\max}$
log returns. Under the one-based indexing used in the main text, the
admissible starting points are therefore
\begin{equation}
    t_0
    \in
    \left\{
    \max\{1,t-\tau_{\max}\},
    \ldots,
    t-\tau
    \right\},
    \nonumber
\end{equation}
and the implemented statistic is
\begin{align*}
\label{eq:SADF}
    SADF_t
    &=
    \sup_{
    t_0\in
    [\max\{1,t-\tau_{\max}\},\,t-\tau]
    }
    \left\{
    ADF_{t_0,t}
    \right\} \\
    &=
    \sup_{
    t_0\in
    [\max\{1,t-\tau_{\max}\},\,t-\tau]
    }
    \left\{
    \frac{\widehat{\beta}_{t_0,t}}
    {\widehat{\sigma}_{\widehat{\beta}_{t_0,t}}}
    \right\}.
\end{align*}
The window from $t_0$ to $t$ contains $t-t_0$ log returns, so
$\tau$ and $\tau_{\max}$ denote the minimum and maximum numbers of
returns admitted by the backward search, respectively.

Because the implemented statistic restricts the backward search and
uses a finite maximum window, its right-tailed critical values are
calibrated by Monte Carlo simulation under the unit-root null using
the same minimum-window restriction. The null critical-value curve is
simulated over a grid of admissible window lengths up to
$\tau_{\max}$ and interpolated on the log-window-length scale for
intermediate lengths.

\section{Derivation of the Corwin--Schultz Bid--Ask Spread Estimator}
\label{appendix:Derivation of the Corwin--Schultz bid--ask spread estimator}

Let $H_t^O$ and $L_t^O$ be the observed transaction-price high and low on bar $t$, and let $H_t^{A}$ and $L_t^{A}$ be the unobserved efficient-price high and low. Assume that the efficient log-price follows a driftless diffusion with approximately constant variance over the two-bar window $(t-1,t)$, that efficient returns are serially uncorrelated, that the proportional spread $S_t$ is approximately constant over this window, that the observed high is a buy at the ask, and that the observed low is a sell at the bid, so that
\begin{align*}
H_t^O&=H_t^{A}\left(1+\frac{S_t}{2}\right),\\
L_t^O&=L_t^{A}\left(1-\frac{S_t}{2}\right).
\end{align*}
Define the observed and efficient-price log high--low ranges as $q_t^{O}=\log\left(\frac{H_t^O}{L_t^O}\right)$ and $q_t^{A}=\log\left(\frac{H_t^{A}}{L_t^{A}}\right)$, respectively, and define $\alpha_t=\log\left[\frac{1+\frac{S_t}{2}}{1-\frac{S_t}{2}}\right]$, so that
\begin{equation}
q_t^{O}=q_t^{A}+\alpha_t.
\end{equation}

Let $\kappa=\frac{1}{4\log 2}$, i.e., the Parkinson constant, and let $\nu_t$ denote the standard deviation of the efficient log-price return over one bar. Parkinson's high--low result~\cite{parkinson1980extreme}, which relates the expected squared log high--low range to the variance of the underlying return process, gives
\begin{equation}
\mathbb{E}[(q_t^{A})^2]=4\log(2)\nu_t^2
\Rightarrow
\kappa\mathbb{E}[(q_t^{A})^2]=\nu_t^2. \nonumber
\end{equation}
Corwin--Schultz further use $\mathbb{E}[q_t^{A}]\approx\frac{\nu_t}{\sqrt{\kappa}}$, equivalent to $(\mathbb{E}[q_t^{A}])^2\approx\mathbb{E}[(q_t^{A})^2]$; hence
\begin{align}
\kappa\mathbb{E}[(q_t^{O})^2]
&=\kappa\mathbb{E}[(q_t^{A}+\alpha_t)^2]\nonumber\\
&\approx\nu_t^2+2\sqrt{\kappa}\alpha_t\nu_t+\kappa\alpha_t^2.
\end{align}
Define the sum of squared single-bar log ranges over bars $t-1$ and $t$ as
\begin{equation}
\beta_t\equiv\sum_{j=0}^{1}\left(\log\frac{H_{t-j}^O}{L_{t-j}^O}\right)^2.
\end{equation}
Summing the preceding relation across bars $t-1$ and $t$ gives
\begin{align*}
\kappa\mathbb{E}[\beta_t]
&\approx2\nu_t^2+4\sqrt{\kappa}\alpha_t\nu_t+2\kappa\alpha_t^2\\
&=2(\nu_t+\sqrt{\kappa}\alpha_t)^2,
\end{align*}
and therefore
\begin{equation}
\nu_t\approx\sqrt{\frac{\kappa\mathbb{E}[\beta_t]}{2}}-\sqrt{\kappa}\alpha_t.
\end{equation}

Let $H_{t-1,t}^O=\max\{H_{t-1}^O,H_t^O\}$ and $L_{t-1,t}^O=\min\{L_{t-1}^O,L_t^O\}$ be the highest and lowest observed prices over the two-bar window, and define
\begin{equation}
\gamma_t\equiv\left(\log\frac{H_{t-1,t}^O}{L_{t-1,t}^O}\right)^2.
\end{equation}
Over two bars, the efficient-price variance doubles to $2\nu_t^2$, so the efficient-price volatility becomes $\sqrt{2}\nu_t$, while the spread enters only once; hence
\begin{equation}
\kappa\mathbb{E}[\gamma_t]
\approx2\nu_t^2+2\sqrt{2\kappa}\alpha_t\nu_t+\kappa\alpha_t^2. \nonumber
\end{equation}
Substituting $\nu_t\approx\sqrt{\frac{\kappa\mathbb{E}[\beta_t]}{2}}-\sqrt{\kappa}\alpha_t$ and, following Corwin--Schultz, replacing the population moments $\mathbb{E}[\beta_t]$ and $\mathbb{E}[\gamma_t]$ by their realized counterparts $\beta_t$ and $\gamma_t$ gives the method-of-moments estimating equation
\begin{equation}
(3-2\sqrt{2})\hat{\alpha}_t^2-2(\sqrt{2}-1)\sqrt{\beta_t}\hat{\alpha}_t+\beta_t-\gamma_t=0. \nonumber
\end{equation}
Solving for $\hat{\alpha}_t$ yields
\begin{equation}
\hat{\alpha}_t=\frac{\sqrt{2\beta_t}-\sqrt{\beta_t}}{3-2\sqrt{2}}
\pm\sqrt{\frac{\gamma_t}{3-2\sqrt{2}}}. \nonumber
\end{equation}
The minus sign is selected because, holding $\beta_t$ fixed, a larger two-bar range $\gamma_t$ indicates more fundamental volatility and therefore a smaller inferred spread, giving
\begin{equation}
\hat{\alpha}_t=\frac{\sqrt{2\beta_t}-\sqrt{\beta_t}}{3-2\sqrt{2}}
-\sqrt{\frac{\gamma_t}{3-2\sqrt{2}}}.
\end{equation}
Finally, since $e^{\alpha_t}=\frac{1+\frac{S_t}{2}}{1-\frac{S_t}{2}}$, define $\hat{\alpha}_t^{+}=\max\{0,\hat{\alpha}_t\}$, and estimate the proportional bid--ask spread as
\begin{equation}
\hat{S}_t=\frac{2\left(e^{\hat{\alpha}_t^{+}}-1\right)}{1+e^{\hat{\alpha}_t^{+}}}.
\end{equation}

Note that $H_t^O=H_t$ and $L_t^O=L_t$, which are consistent with the notations defined in Section~\ref{sec:Problem Formulation}.

% \clearpage
\section{Supplementary Experimental Results}
\label{appendix:Supplementary Experimental Results}

\begin{figure}[!t]
    \centering
    \includegraphics[width=\columnwidth]{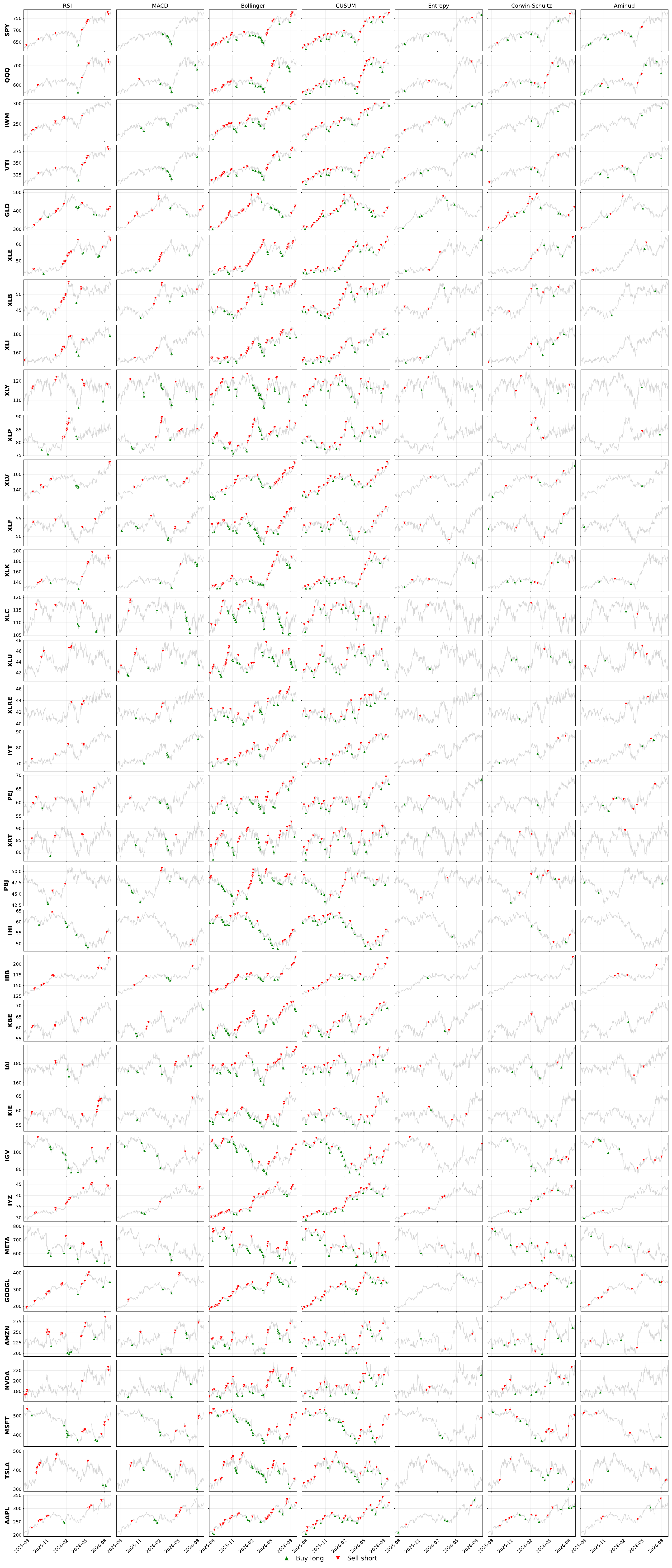}
    \caption{Market entry events identified on time bars over the test period by seven event-construction methods for the instruments used. Gray lines show closing prices over the test period. Green and red upward triangles indicate suggested long and short entries, respectively.}
    \label{fig:market_entry_time}
\end{figure}

\begin{figure}[!t]
    \centering
    \includegraphics[width=\columnwidth]{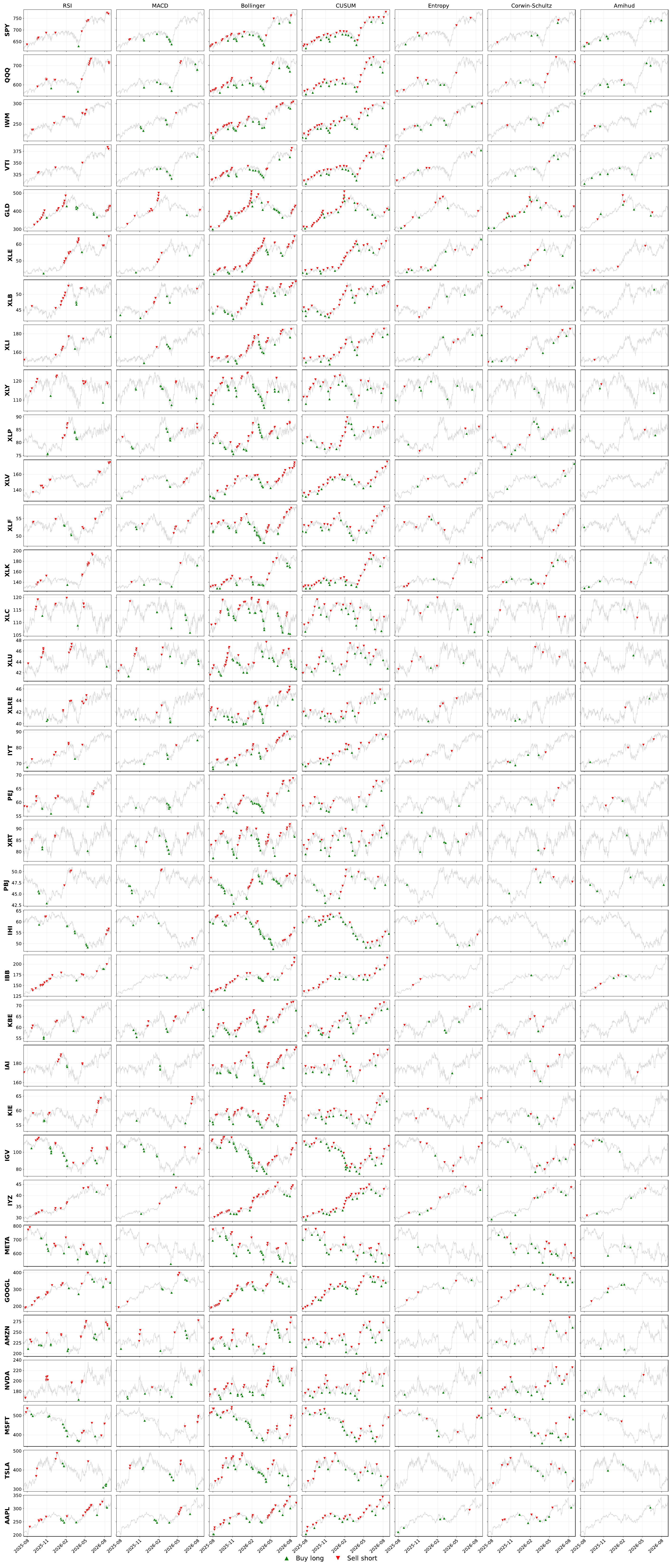}
    \caption{Market entry events identified on dollar bars over the test period by seven event-construction methods for the instruments used. Gray lines show closing prices over the test period. Green and red upward triangles indicate suggested long and short entries, respectively.}
    \label{fig:market_entry_dollar}
\end{figure}

\begin{figure}[!t]
    \centering
    \includegraphics[width=\columnwidth]{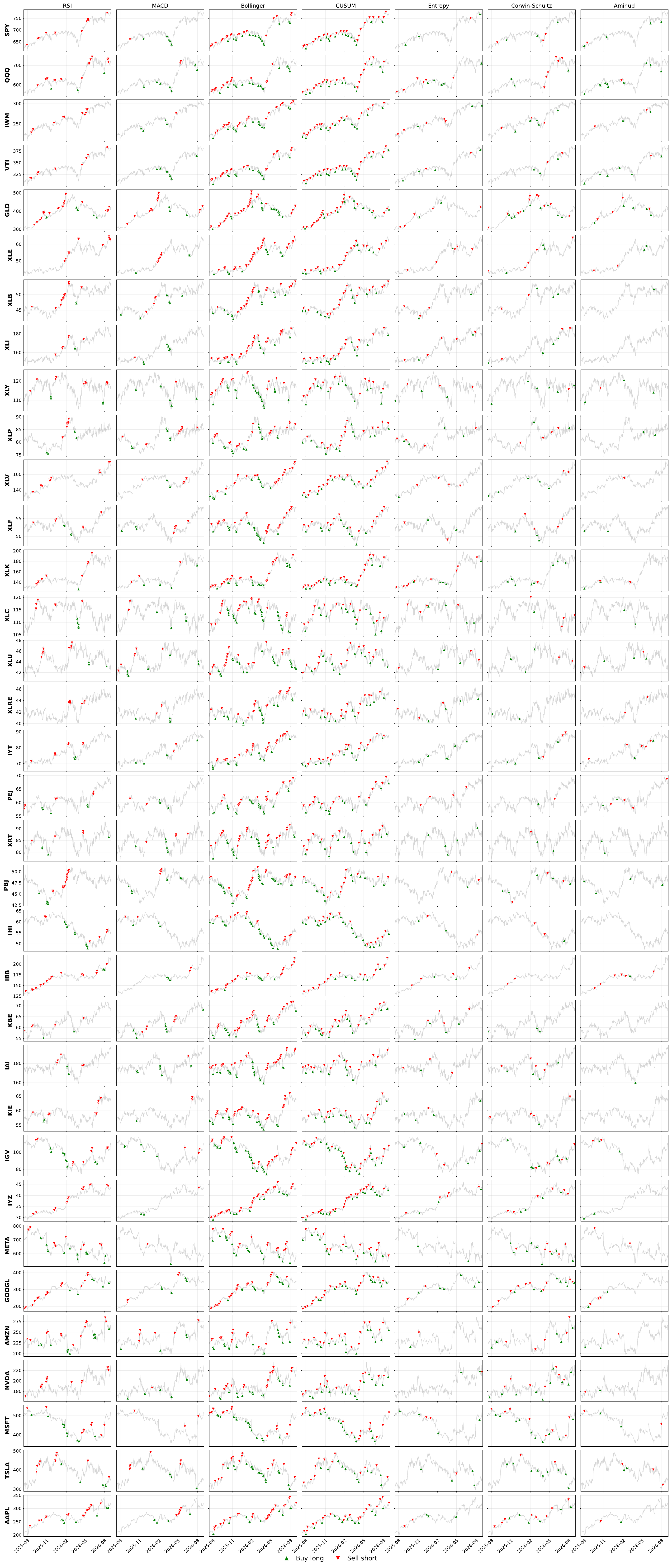}
    \caption{Market entry events identified on tick bars over the test period by seven event-construction methods for the instruments used. Gray lines show closing prices over the test period. Green and red upward triangles indicate suggested long and short entries, respectively.}
    \label{fig:market_entry_tick}
\end{figure}

\begin{figure}[!t]
    \centering
    \includegraphics[width=\columnwidth]{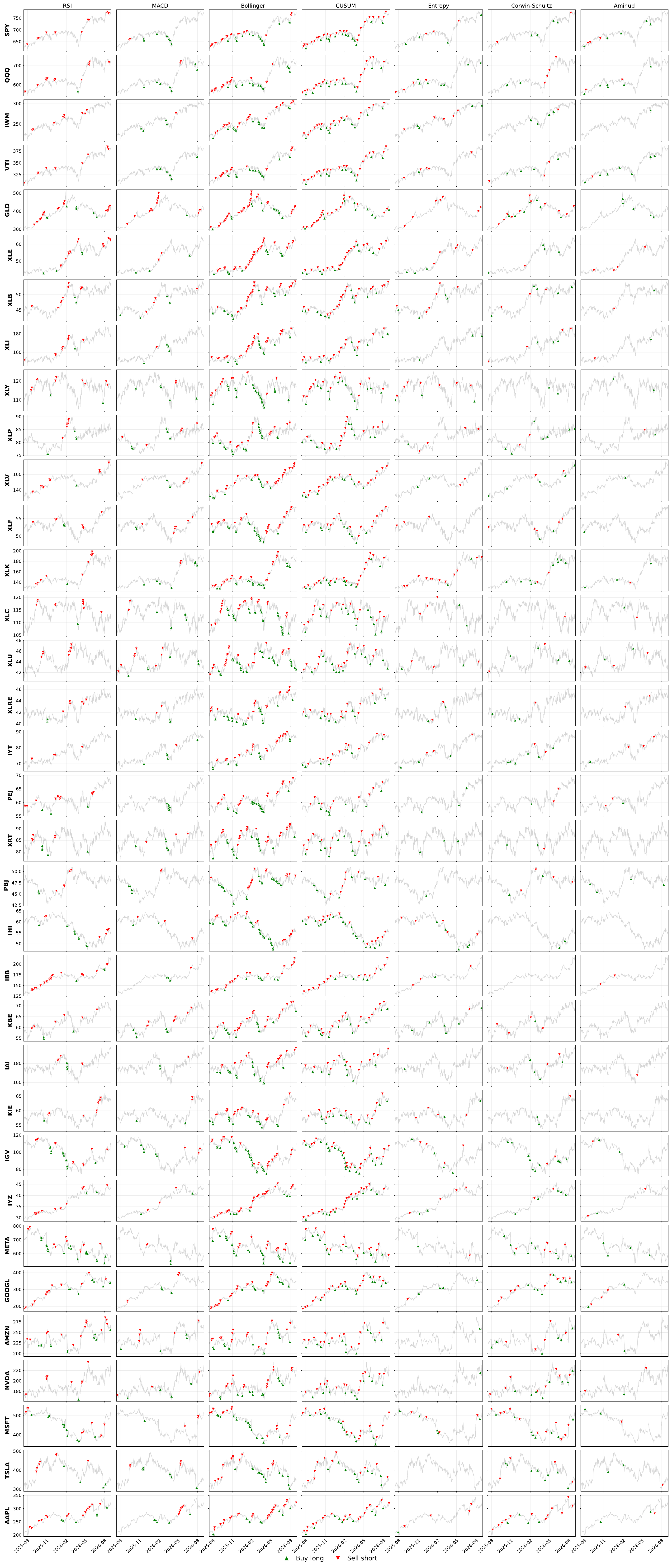}
    \caption{Market entry events identified on volume bars by seven event-construction methods for the instruments used. Gray lines show closing prices over the test period. Green and red upward triangles indicate suggested long and short entries, respectively.}
    \label{fig:market_entry_volume}
\end{figure}

\begin{figure}[!t]
    \centering
    \includegraphics[width=0.75\columnwidth]{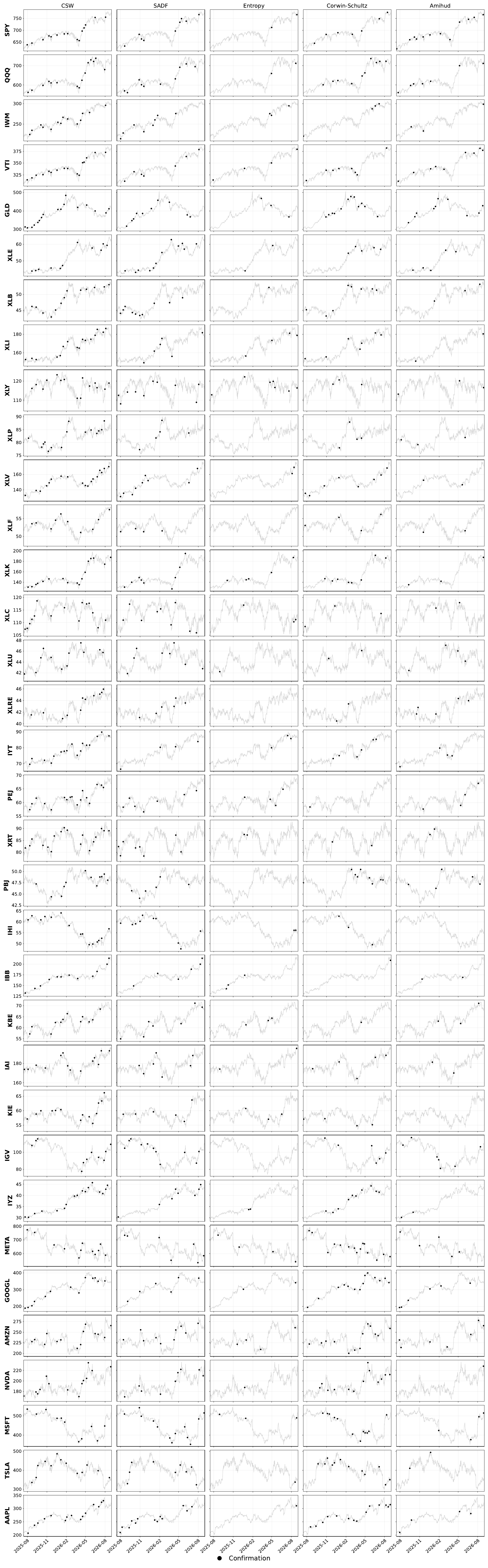}
    \caption{Market confirmation events identified on time bars over the test period by five event-construction methods for the instruments used. Gray lines show closing prices over the test period. Black dots indicate suggested market confirmations.}
    \label{fig:market_confirmation_time}
\end{figure}

\begin{figure}[!t]
    \centering
    \includegraphics[width=0.75\columnwidth]{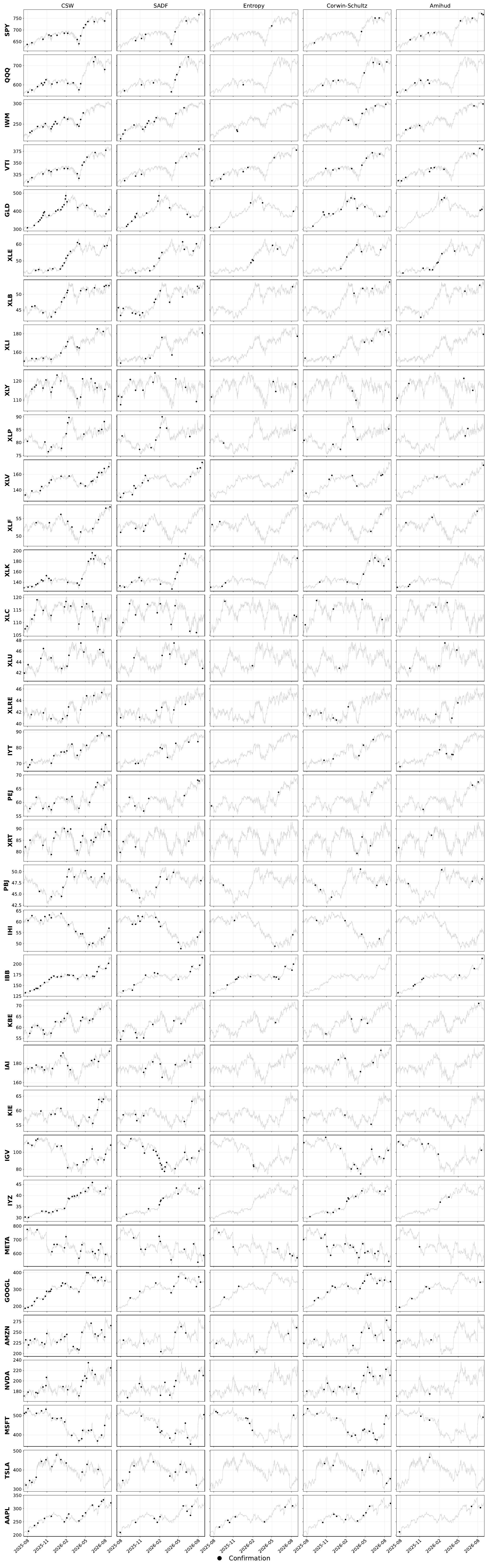}
    \caption{Market confirmation events identified on dollar bars over the test period by five event-construction methods for the instruments used. Gray lines show closing prices over the test period. Black dots indicate suggested market confirmations.}
    \label{fig:market_confirmation_dollar}
\end{figure}

\begin{figure}[!t]
    \centering
    \includegraphics[width=0.75\columnwidth]{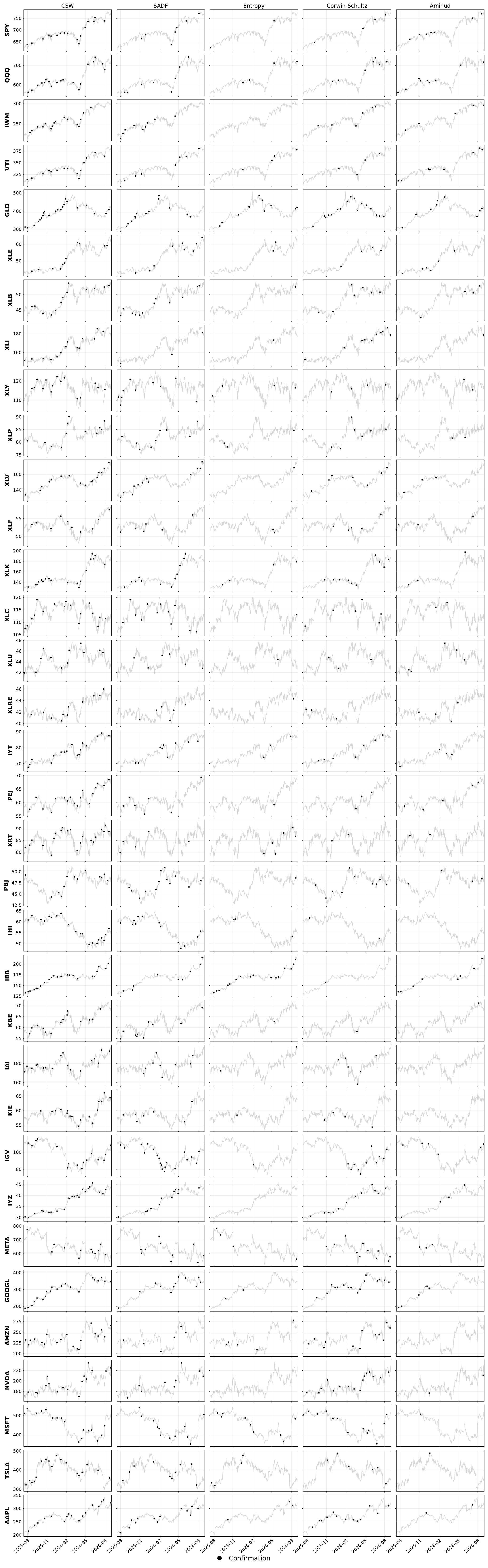}
    \caption{Market confirmation events identified on tick bars over the test period by five event-construction methods for the instruments used. Gray lines show closing prices over the test period. Black dots indicate suggested market confirmations.}
    \label{fig:market_confirmation_tick}
\end{figure}

\begin{figure}[!t]
    \centering
    \includegraphics[width=0.75\columnwidth]{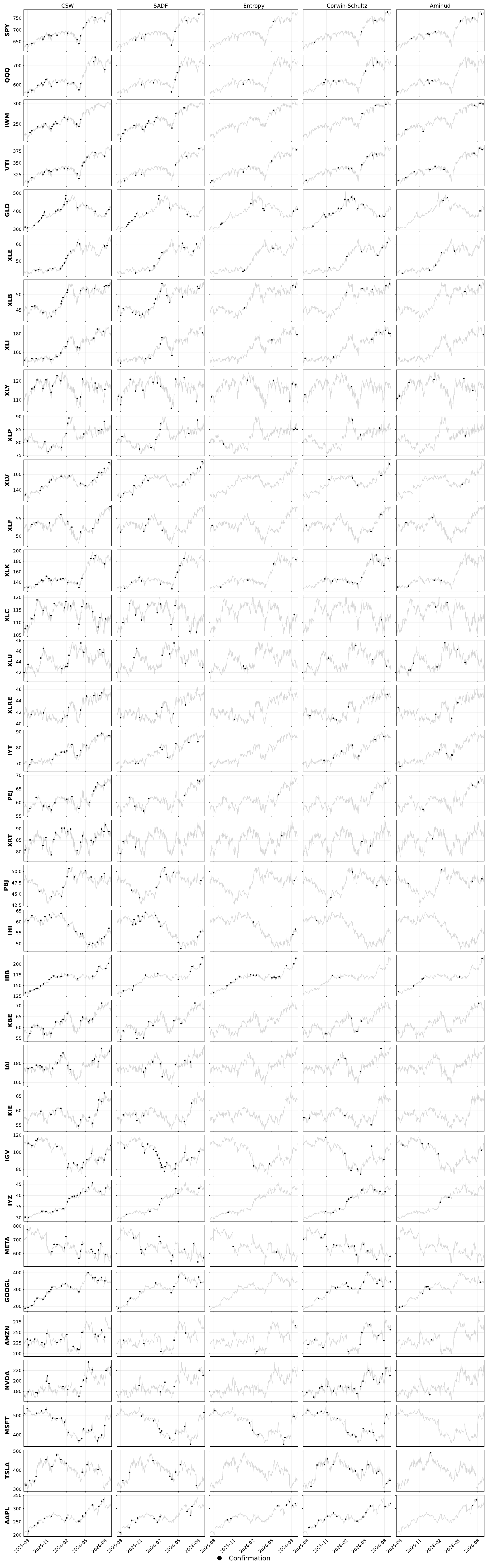}
    \caption{Market confirmation events identified on volume bars over the test period by five event-construction methods for the instruments used. Gray lines show closing prices over the test period. Black dots indicate suggested market confirmations.}
    \label{fig:market_confirmation_volume}
\end{figure}

Figures~\ref{fig:market_entry_time}, \ref{fig:market_entry_dollar}, \ref{fig:market_entry_tick}, and~\ref{fig:market_entry_volume} illustrate the performance of the market entry events constructed in Section~\ref{sec:Event Construction} in identifying potential stock price turning points across all instruments and different bar types during the test period. Figures~\ref{fig:market_confirmation_time}, \ref{fig:market_confirmation_dollar}, \ref{fig:market_confirmation_tick}, and~\ref{fig:market_confirmation_volume} present the corresponding market confirmation signals constructed in Section~\ref{sec:Event Construction}.

\begin{figure}[!t]
    \centering
    \includegraphics[width=\columnwidth]{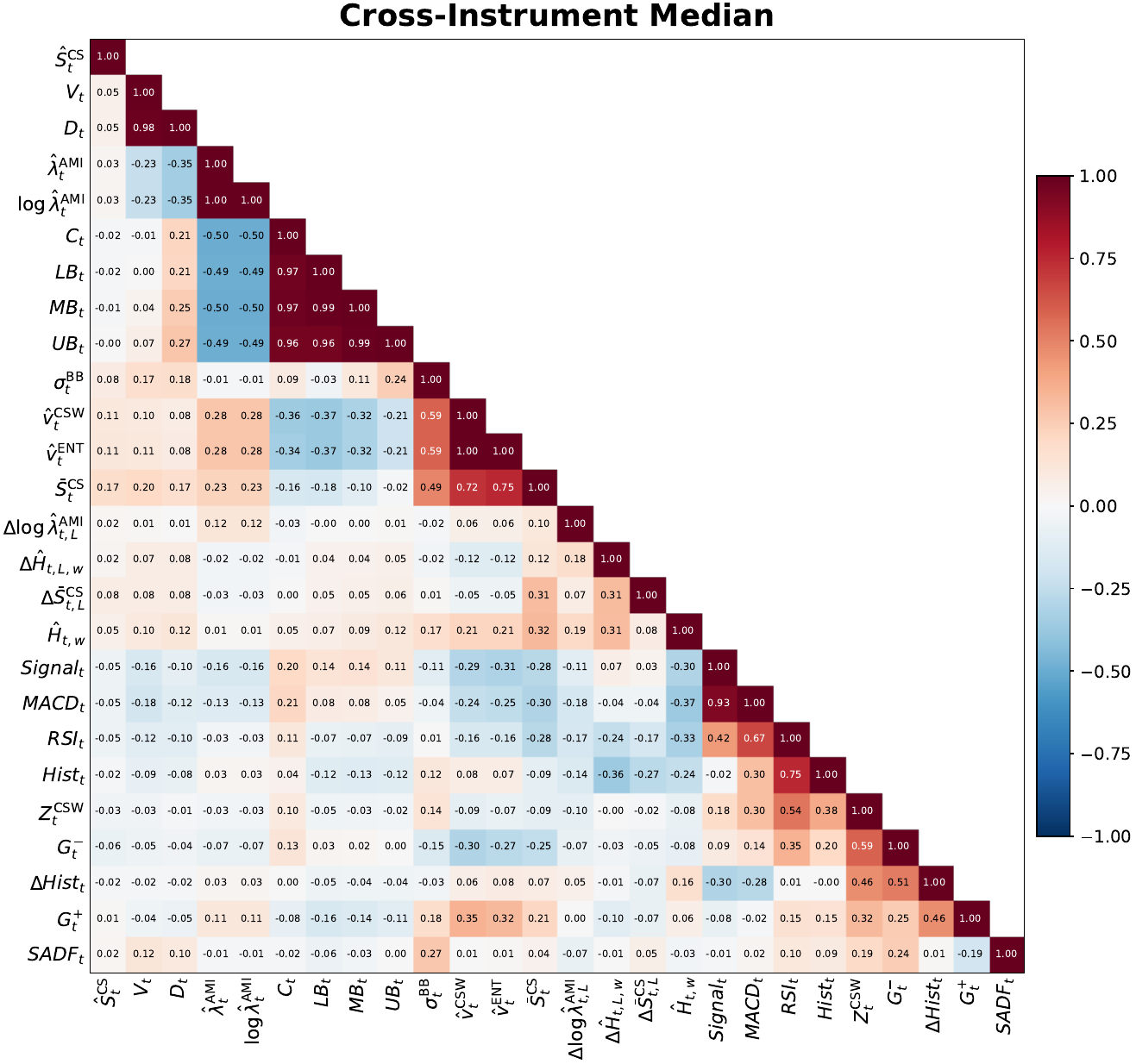}
    \caption{Cross-instrument median of Spearman correlations across all instruments over the training period.}
    \label{fig:indicator_correlation_spearman_instrument_median}
\end{figure}

\begin{figure}[tb]
    \centering
    \includegraphics[width=\columnwidth]{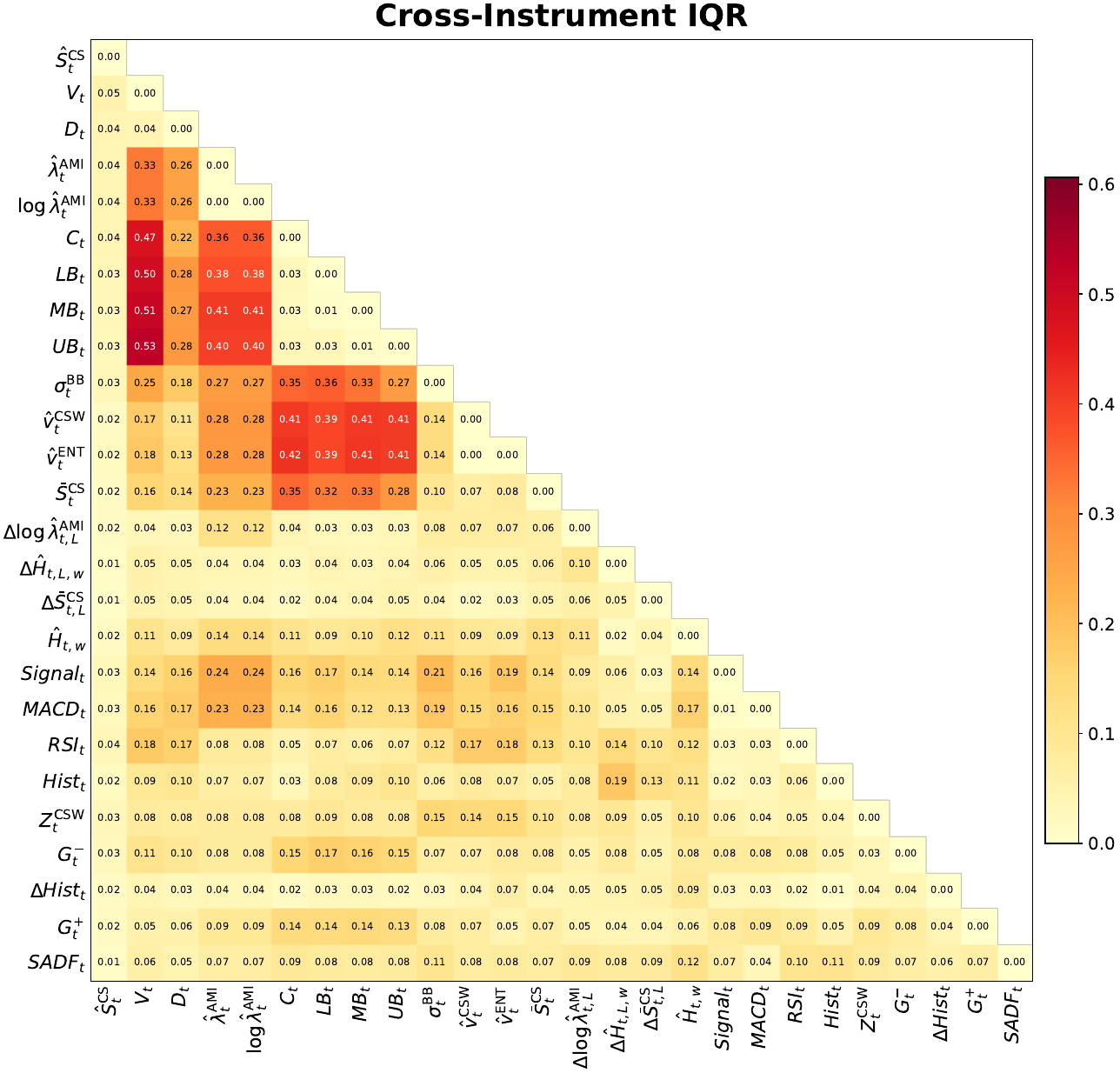}
    \caption{Cross-instrument interquartile range of Spearman correlations across all instruments over the training period.}    
    \label{fig:indicator_correlation_spearman_instrument_iqr}
\end{figure}

\begin{figure}[tb]
    \centering
    \includegraphics[width=\columnwidth]{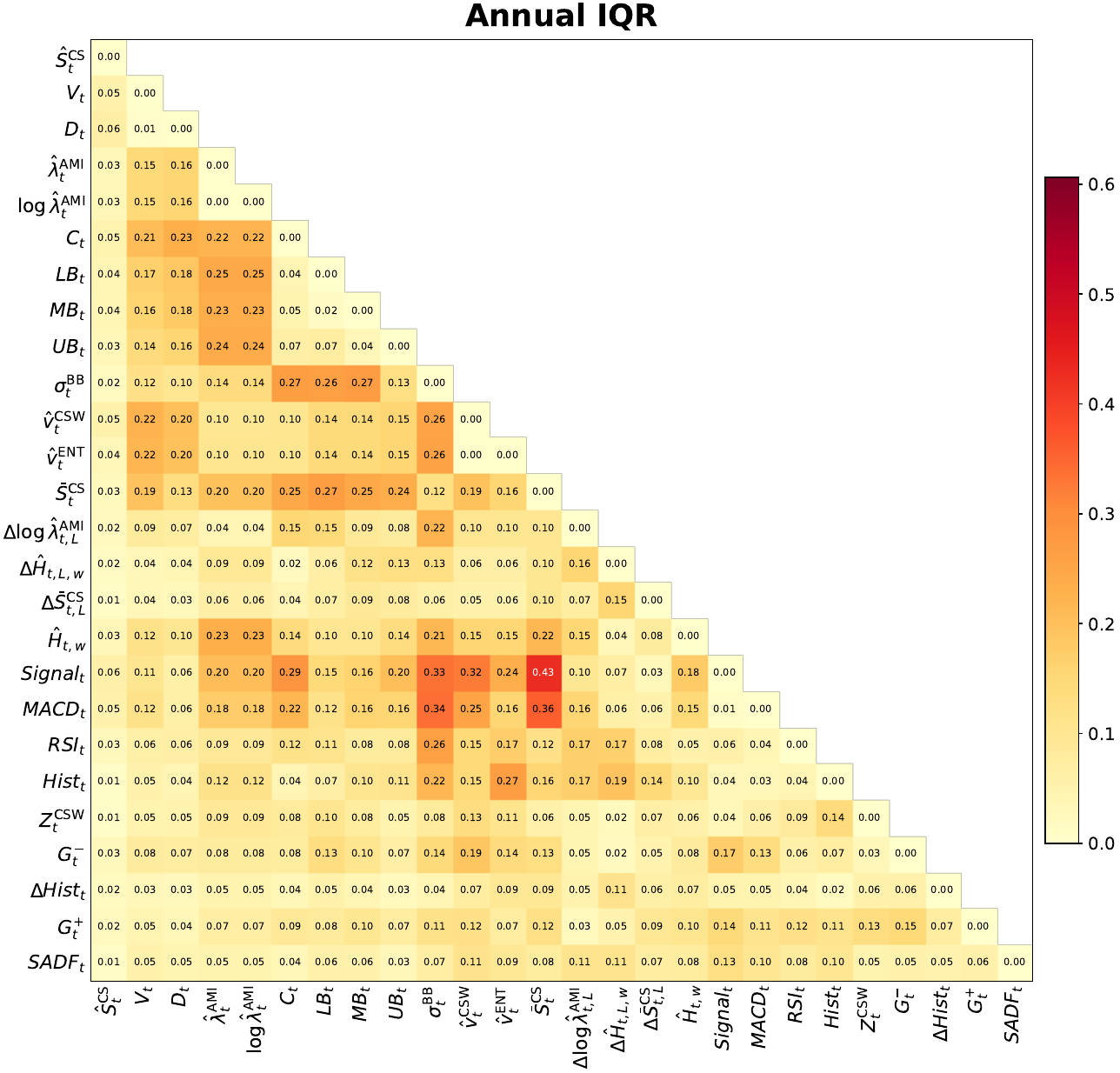}
    \caption{Interannual interquartile range of Fisher-$z$-averaged Spearman correlations (2016--2023) across all instruments over the training period, with annual estimates computed as $\tanh\left(\frac{1}{|\mathcal{S}_{ij,y}|}\sum_{s\in\mathcal{S}_{ij,y}}\operatorname{arctanh}(\rho_{s,ij,y}^{\mathrm{S}})\right)$.}    
    \label{fig:indicator_correlation_spearman_annual_iqr}
\end{figure}

\begin{figure}[tb]
    \centering
    \includegraphics[width=\columnwidth]{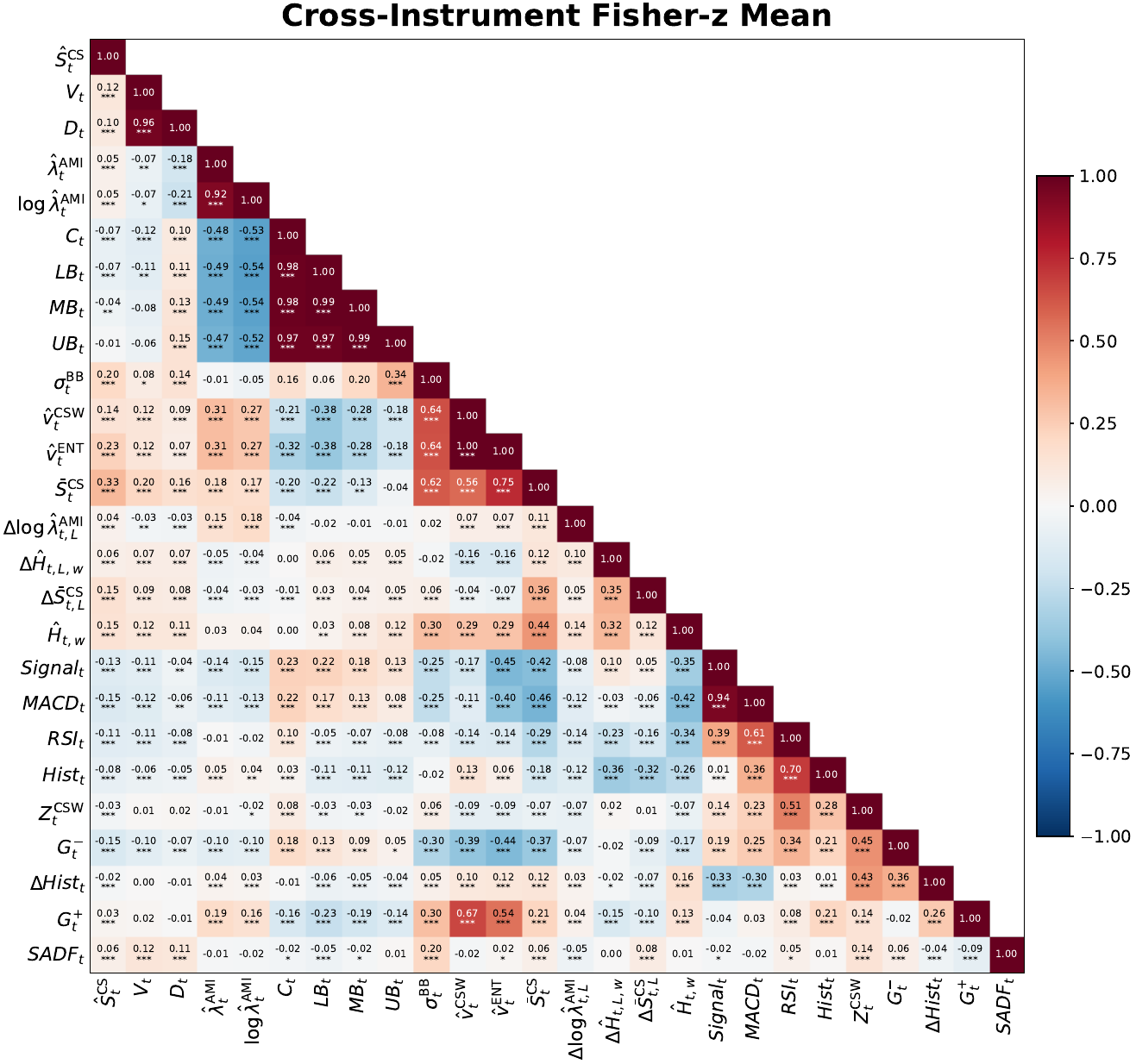}
    \caption{Cross-instrument Fisher-$z$ mean of Pearson correlations across all instruments over the training period, computed as $\tanh\left(\frac{1}{|\mathcal{S}_{ij}|}\sum_{s\in\mathcal{S}_{ij}}\operatorname{arctanh}(\rho_{s,ij}^{\mathrm{P}})\right)$. Significance is denoted by $^{*}p<0.05$, $^{**}p<0.01$, and $^{***}p<0.001$.}
    \label{fig:indicator_correlation_pearson_fisher_z_mean}
\end{figure}

\begin{figure}[tb]
    \centering
    \includegraphics[width=\columnwidth]{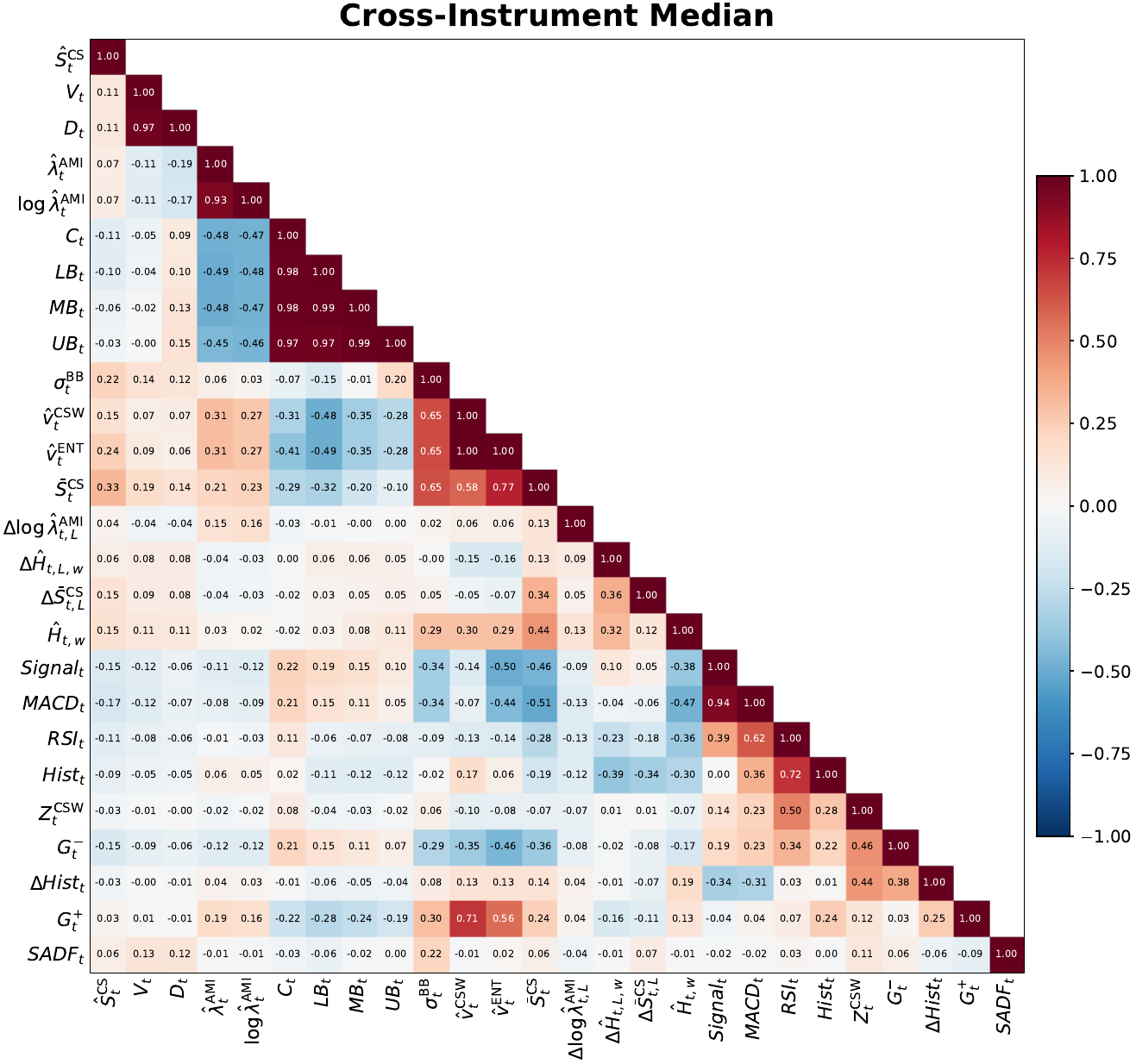}
    \caption{Cross-instrument median of Pearson correlations across all instruments over the training period.}    
    \label{fig:indicator_correlation_pearson_instrument_median}
\end{figure}

\begin{figure}[tb]
    \centering
    \includegraphics[width=\columnwidth]{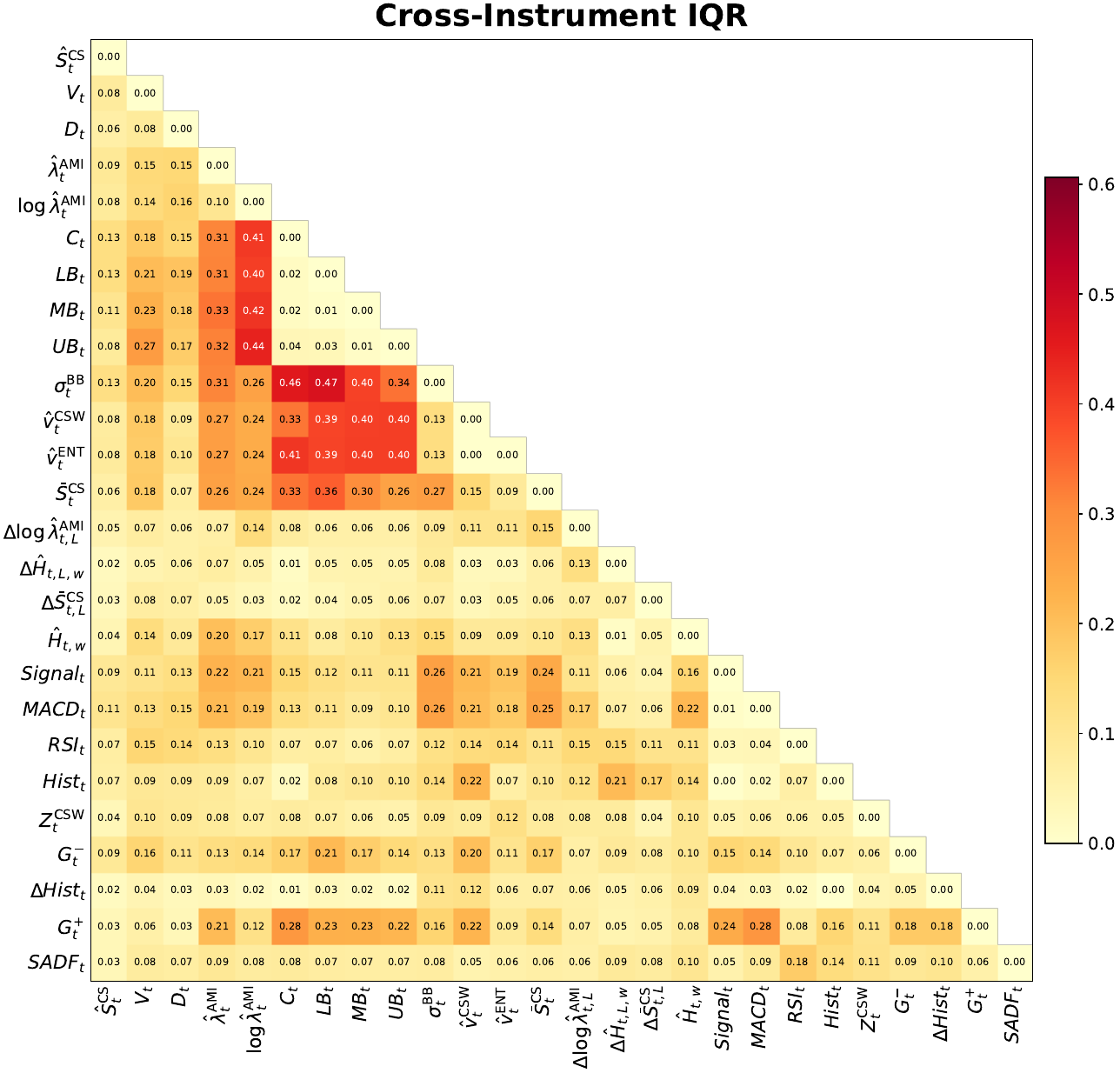}
    \caption{Cross-instrument interquartile range of Pearson correlations across all instruments over the training period.}
    \label{fig:indicator_correlation_pearson_instrument_iqr}
\end{figure}

\begin{figure}[tb]
    \centering
    \includegraphics[width=\columnwidth]{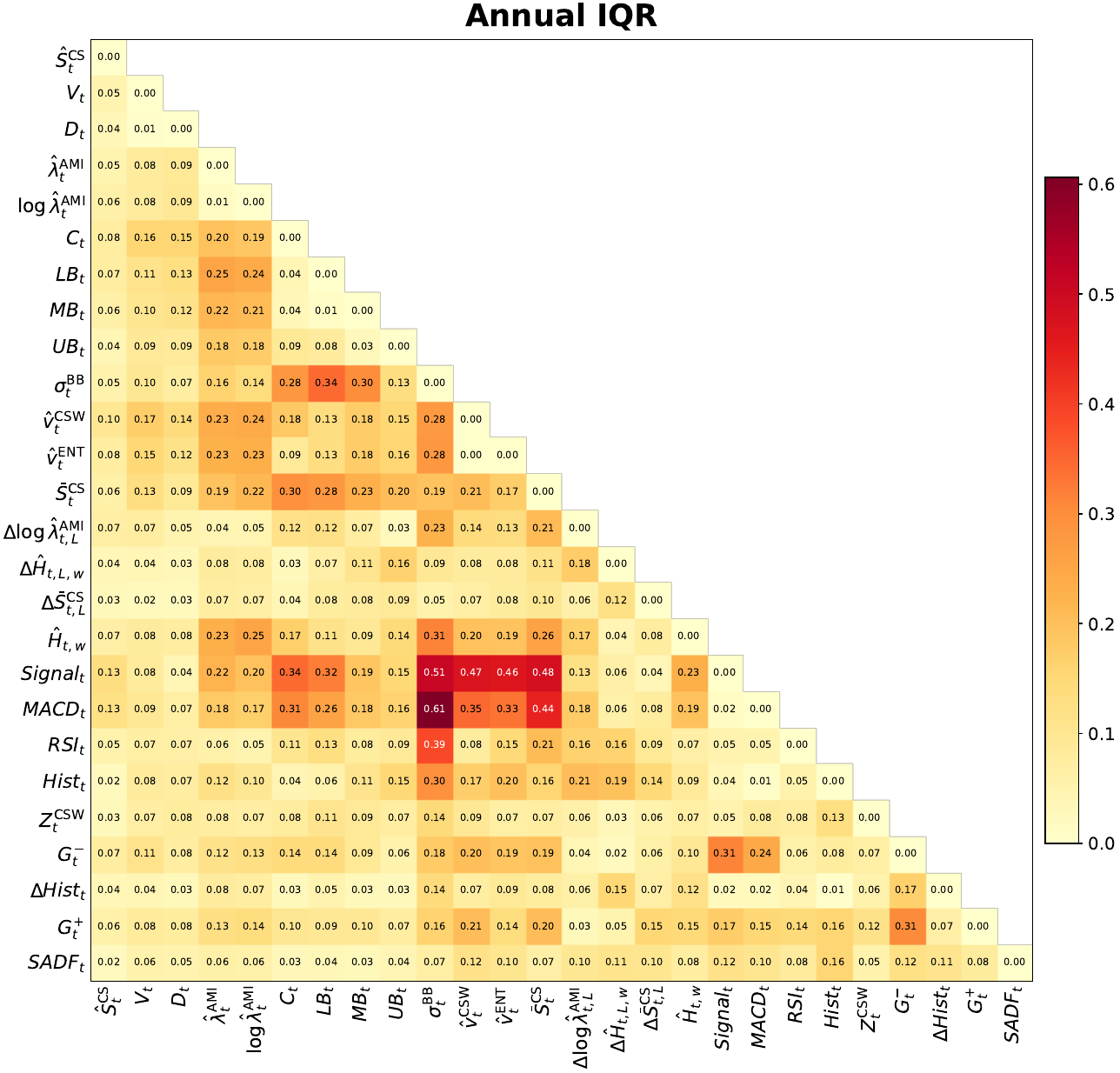}
    \caption{Interannual interquartile range of Fisher-$z$-averaged Pearson correlations (2016--2023) across all instruments over the training period, with annual estimates computed as $\tanh\left(\frac{1}{|\mathcal{S}_{ij,y}|}\sum_{s\in\mathcal{S}_{ij,y}}\operatorname{arctanh}(\rho_{s,ij,y}^{\mathrm{P}})\right)$.}    
    \label{fig:indicator_correlation_pearson_annual_iqr}
\end{figure}

Figures~\ref{fig:indicator_correlation_spearman_instrument_median}, \ref{fig:indicator_correlation_spearman_instrument_iqr}, and~\ref{fig:indicator_correlation_spearman_annual_iqr} provide additional results for the Spearman correlation analysis conducted in Section~\ref{sec:Feature Analysis}. Similarly, Figures~\ref{fig:indicator_correlation_pearson_fisher_z_mean}, \ref{fig:indicator_correlation_pearson_instrument_median}, \ref{fig:indicator_correlation_pearson_instrument_iqr}, and~\ref{fig:indicator_correlation_pearson_annual_iqr} present the results for the Pearson correlation analysis.

Finally, Tables~\ref{tab:bar_type_buy_long_test}, \ref{tab:bar_type_sell_short_test}, \ref{tab:event_type_buy_long_b260_k3}, \ref{tab:event_type_buy_long_b520_k5}, \ref{tab:event_type_buy_long_b780_k7}, \ref{tab:event_type_sell_short_b260_k3}, \ref{tab:event_type_sell_short_b520_k5}, and~\ref{tab:event_type_sell_short_b780_k7} provide more detailed model performance comparisons across different bar types, event types, and trading directions, complementing the overall results presented in Table~\ref{tab:long_short_moe}.

% \subsection{XXX}

\clearpage

\clearpage

\clearpage

\clearpage

% \subsection{XXX}

% \begin{figure*}[tb]
%     \centering
%     \includegraphics[width=\linewidth]{Fig/indicator_correlation_pearson.pdf}
%     \caption{Cross-Instrument and Temporal Dependence of Indicators: Pearson Correlation}
%     \label{fig:XXX}
% \end{figure*}

% \clearpage

\clearpage

\begin{table*}[t]
\centering
\caption{Test-set performance across bar types for Buy Long events.}
\label{tab:bar_type_buy_long_test}
\begingroup
% \footnotesize
\fontsize{8.5pt}{9.2pt}\selectfont
\setlength{\tabcolsep}{2.7pt}
\renewcommand{\arraystretch}{0.93}
{%
\begin{tabular}{llclcccccc}
\toprule
$(\beta,k)$ & Bar type & Baseline $\pi$ & Model & AP $\uparrow$ & $\Delta$AP $\uparrow$ & PR-AUC $\uparrow$ & PC-AUC $\uparrow$ & Return--Coverage AUC $\uparrow$ & Return IC $\uparrow$ \\
\midrule
\multirow{5}{*}{$(260,3)$} & \multirow{5}{*}{Time} & \multirow{5}{*}{0.63313} & CNN-LSTM-ResNet & \underline{0.65154} & \underline{+0.01841} & 0.65072 & \underline{0.64935} & \underline{0.01390} & \underline{0.06537} \\*
 &  &  & CNN-Transformer & 0.62598 & -0.00715 & 0.62507 & 0.62400 & 0.01009 & -0.02118 \\*
 &  &  & TiRex & 0.64486 & +0.01173 & \underline{0.65894} & 0.64516 & 0.01238 & 0.05543 \\*
 &  &  & Chronos-2 & 0.63385 & +0.00072 & 0.64007 & 0.63438 & 0.01259 & 0.03365 \\*
 &  &  & MoE & \textbf{0.66726} & \textbf{+0.03413} & \textbf{0.66677} & \textbf{0.66441} & \textbf{0.01656} & \textbf{0.10834} \\
\midrule
\multirow{5}{*}{$(260,3)$} & \multirow{5}{*}{Tick} & \multirow{5}{*}{0.62007} & CNN-LSTM-ResNet & 0.62422 & +0.00415 & 0.62335 & 0.62313 & 0.01027 & 0.02702 \\*
 &  &  & CNN-Transformer & 0.63791 & +0.01784 & 0.63701 & 0.63645 & 0.01114 & 0.07645 \\*
 &  &  & TiRex & \underline{0.64028} & \underline{+0.02021} & \underline{0.65523} & \underline{0.63980} & \underline{0.01219} & \underline{0.07677} \\*
 &  &  & Chronos-2 & 0.63254 & +0.01247 & 0.63123 & 0.63751 & 0.01146 & 0.07170 \\*
 &  &  & MoE & \textbf{0.67372} & \textbf{+0.05365} & \textbf{0.67336} & \textbf{0.66957} & \textbf{0.01516} & \textbf{0.14930} \\
\midrule
\multirow{5}{*}{$(260,3)$} & \multirow{5}{*}{Volume} & \multirow{5}{*}{0.60725} & CNN-LSTM-ResNet & 0.60992 & +0.00267 & 0.60944 & 0.60783 & 0.01042 & -0.00431 \\*
 &  &  & CNN-Transformer & \underline{0.62985} & \underline{+0.02260} & \underline{0.62934} & \underline{0.62841} & 0.01008 & 0.00644 \\*
 &  &  & TiRex & 0.60784 & +0.00059 & 0.62286 & 0.60643 & \underline{0.01058} & \underline{0.01841} \\*
 &  &  & Chronos-2 & 0.60829 & +0.00104 & 0.60640 & 0.60759 & 0.00988 & 0.01151 \\*
 &  &  & MoE & \textbf{0.63744} & \textbf{+0.03019} & \textbf{0.63708} & \textbf{0.63401} & \textbf{0.01260} & \textbf{0.04592} \\
\midrule
\multirow{5}{*}{$(260,3)$} & \multirow{5}{*}{Dollar} & \multirow{5}{*}{0.61187} & CNN-LSTM-ResNet & 0.61754 & +0.00567 & 0.61714 & 0.61531 & 0.01073 & -0.00233 \\*
 &  &  & CNN-Transformer & \underline{0.64138} & \underline{+0.02951} & \underline{0.64120} & \underline{0.63959} & 0.01018 & 0.01225 \\*
 &  &  & TiRex & 0.62245 & +0.01058 & 0.63663 & 0.62067 & \underline{0.01130} & \underline{0.03843} \\*
 &  &  & Chronos-2 & 0.61960 & +0.00773 & 0.59753 & 0.61905 & 0.00947 & 0.01344 \\*
 &  &  & MoE & \textbf{0.66591} & \textbf{+0.05404} & \textbf{0.66557} & \textbf{0.66018} & \textbf{0.01422} & \textbf{0.09494} \\
\midrule
\multirow{5}{*}{$(520,5)$} & \multirow{5}{*}{Time} & \multirow{5}{*}{0.63341} & CNN-LSTM-ResNet & 0.60348 & -0.02993 & 0.60289 & 0.59973 & 0.01665 & -0.01401 \\*
 &  &  & CNN-Transformer & \underline{0.62631} & \underline{-0.00710} & \underline{0.62518} & \underline{0.62411} & 0.01709 & 0.01164 \\*
 &  &  & TiRex & \textbf{0.64237} & \textbf{+0.00896} & \textbf{0.65396} & \textbf{0.63943} & \textbf{0.02003} & \textbf{0.05345} \\*
 &  &  & Chronos-2 & 0.62532 & -0.00809 & 0.60891 & 0.61749 & 0.01751 & -0.02518 \\*
 &  &  & MoE & 0.61132 & -0.02209 & 0.61070 & 0.60919 & \underline{0.01906} & \underline{0.03760} \\
\midrule
\multirow{5}{*}{$(520,5)$} & \multirow{5}{*}{Tick} & \multirow{5}{*}{0.63034} & CNN-LSTM-ResNet & \underline{0.63969} & \underline{+0.00935} & \underline{0.63926} & \underline{0.63769} & 0.01947 & 0.00169 \\*
 &  &  & CNN-Transformer & 0.63383 & +0.00349 & 0.63320 & 0.63297 & 0.01944 & 0.03644 \\*
 &  &  & TiRex & \textbf{0.66083} & \textbf{+0.03049} & \textbf{0.67816} & \textbf{0.66075} & \textbf{0.02236} & \textbf{0.13612} \\*
 &  &  & Chronos-2 & 0.63088 & +0.00054 & 0.60797 & 0.62783 & 0.01690 & 0.00574 \\*
 &  &  & MoE & 0.63498 & +0.00464 & 0.63461 & 0.63288 & \underline{0.02057} & \underline{0.08221} \\
\midrule
\multirow{5}{*}{$(520,5)$} & \multirow{5}{*}{Volume} & \multirow{5}{*}{0.61905} & CNN-LSTM-ResNet & 0.61262 & -0.00643 & 0.61222 & 0.60965 & 0.01668 & -0.03985 \\*
 &  &  & CNN-Transformer & 0.61261 & -0.00644 & 0.61191 & 0.61144 & 0.01602 & -0.00912 \\*
 &  &  & TiRex & \textbf{0.63694} & \textbf{+0.01789} & \textbf{0.65970} & \textbf{0.63975} & \underline{0.02125} & \underline{0.08089} \\*
 &  &  & Chronos-2 & 0.62900 & +0.00995 & 0.61968 & \underline{0.63096} & 0.01920 & 0.06044 \\*
 &  &  & MoE & \underline{0.62906} & \underline{+0.01001} & \underline{0.62814} & 0.62721 & \textbf{0.02227} & \textbf{0.10331} \\
\midrule
\multirow{5}{*}{$(520,5)$} & \multirow{5}{*}{Dollar} & \multirow{5}{*}{0.63434} & CNN-LSTM-ResNet & 0.64881 & +0.01447 & 0.64839 & 0.64644 & 0.02199 & -0.00487 \\*
 &  &  & CNN-Transformer & 0.61890 & -0.01544 & 0.61791 & 0.61643 & 0.01786 & -0.00650 \\*
 &  &  & TiRex & \underline{0.65403} & \underline{+0.01969} & \textbf{0.67633} & \underline{0.65669} & \underline{0.02308} & \underline{0.07393} \\*
 &  &  & Chronos-2 & 0.63514 & +0.00080 & 0.59980 & 0.62744 & 0.01862 & 0.02185 \\*
 &  &  & MoE & \textbf{0.66150} & \textbf{+0.02716} & \underline{0.66077} & \textbf{0.65898} & \textbf{0.02508} & \textbf{0.10713} \\
\midrule
\multirow{5}{*}{$(780,7)$} & \multirow{5}{*}{Time} & \multirow{5}{*}{0.68672} & CNN-LSTM-ResNet & 0.65774 & -0.02898 & 0.65674 & 0.65549 & 0.02521 & -0.07689 \\*
 &  &  & CNN-Transformer & \textbf{0.75620} & \textbf{+0.06948} & \textbf{0.75611} & \textbf{0.75019} & \underline{0.03721} & \underline{0.08868} \\*
 &  &  & TiRex & \underline{0.72889} & \underline{+0.04217} & \underline{0.75530} & \underline{0.73426} & \textbf{0.03769} & \textbf{0.15493} \\*
 &  &  & Chronos-2 & 0.70011 & +0.01339 & 0.72732 & 0.70966 & 0.03357 & 0.06916 \\*
 &  &  & MoE & 0.67063 & -0.01609 & 0.66994 & 0.66077 & 0.02699 & 0.06376 \\
\midrule
\multirow{5}{*}{$(780,7)$} & \multirow{5}{*}{Tick} & \multirow{5}{*}{0.66894} & CNN-LSTM-ResNet & 0.64164 & -0.02730 & 0.64076 & 0.63810 & 0.02295 & -0.03458 \\*
 &  &  & CNN-Transformer & \underline{0.69334} & \underline{+0.02440} & \underline{0.69310} & \underline{0.69146} & \underline{0.03089} & 0.07270 \\*
 &  &  & TiRex & \textbf{0.69794} & \textbf{+0.02900} & \textbf{0.72368} & \textbf{0.70089} & \textbf{0.03405} & \textbf{0.13384} \\*
 &  &  & Chronos-2 & 0.66628 & -0.00266 & 0.63600 & 0.65853 & 0.02919 & 0.05300 \\*
 &  &  & MoE & 0.64594 & -0.02300 & 0.64535 & 0.63811 & 0.02683 & \underline{0.08603} \\
\midrule
\multirow{5}{*}{$(780,7)$} & \multirow{5}{*}{Volume} & \multirow{5}{*}{0.65387} & CNN-LSTM-ResNet & 0.63713 & -0.01674 & 0.63633 & 0.63530 & 0.01915 & -0.04251 \\*
 &  &  & CNN-Transformer & \underline{0.66597} & \underline{+0.01210} & \underline{0.66583} & \underline{0.66288} & \underline{0.02624} & 0.00360 \\*
 &  &  & TiRex & \textbf{0.68262} & \textbf{+0.02875} & \textbf{0.71010} & \textbf{0.68752} & \textbf{0.03004} & \textbf{0.07943} \\*
 &  &  & Chronos-2 & 0.64004 & -0.01383 & 0.60326 & 0.62365 & 0.02140 & -0.02980 \\*
 &  &  & MoE & 0.63697 & -0.01690 & 0.63630 & 0.63151 & 0.02314 & \underline{0.03568} \\
\midrule
\multirow{5}{*}{$(780,7)$} & \multirow{5}{*}{Dollar} & \multirow{5}{*}{0.67521} & CNN-LSTM-ResNet & 0.64359 & -0.03162 & 0.64292 & 0.63794 & 0.02010 & -0.06951 \\*
 &  &  & CNN-Transformer & \textbf{0.72266} & \textbf{+0.04745} & \underline{0.72254} & \underline{0.71872} & \underline{0.03296} & 0.04345 \\*
 &  &  & TiRex & \underline{0.71762} & \underline{+0.04241} & \textbf{0.74641} & \textbf{0.72370} & \textbf{0.03526} & \textbf{0.09672} \\*
 &  &  & Chronos-2 & 0.66921 & -0.00600 & 0.65924 & 0.66491 & 0.02716 & -0.00366 \\*
 &  &  & MoE & 0.68339 & +0.00818 & 0.68278 & 0.67786 & 0.02847 & \underline{0.06433} \\
\bottomrule
\end{tabular}%%
}
\endgroup
\end{table*}

\clearpage
\begin{table*}[t]
\centering
\caption{Test-set performance across bar types for Sell Short events.}
\label{tab:bar_type_sell_short_test}
\begingroup
% \footnotesize
\fontsize{8.5pt}{9.2pt}\selectfont
\setlength{\tabcolsep}{2.7pt}
\renewcommand{\arraystretch}{0.93}
{%
\begin{tabular}{llclcccccc}
\toprule
$(\beta,k)$ & Bar type & Baseline $\pi$ & Model & AP $\uparrow$ & $\Delta$AP $\uparrow$ & PR-AUC $\uparrow$ & PC-AUC $\uparrow$ & Return--Coverage AUC $\uparrow$ & Return IC $\uparrow$ \\
\midrule
\multirow{5}{*}{$(260,3)$} & \multirow{5}{*}{Time} & \multirow{5}{*}{0.46599} & CNN-LSTM-ResNet & 0.43931 & -0.02668 & \underline{0.44469} & 0.43583 & -0.00417 & \underline{-0.00879} \\*
 &  &  & CNN-Transformer & \underline{0.44297} & \underline{-0.02302} & 0.44223 & \underline{0.44015} & \underline{-0.00415} & -0.04867 \\*
 &  &  & TiRex & \textbf{0.50106} & \textbf{+0.03507} & \textbf{0.51515} & \textbf{0.50161} & \textbf{-0.00081} & \textbf{0.01312} \\*
 &  &  & Chronos-2 & 0.43883 & -0.02716 & 0.42045 & 0.41866 & -0.00624 & -0.08503 \\*
 &  &  & MoE & 0.42632 & -0.03967 & 0.42548 & 0.42114 & -0.00481 & -0.05653 \\
\midrule
\multirow{5}{*}{$(260,3)$} & \multirow{5}{*}{Tick} & \multirow{5}{*}{0.48780} & CNN-LSTM-ResNet & 0.45825 & -0.02955 & 0.46557 & 0.45286 & -0.00269 & \underline{-0.01259} \\*
 &  &  & CNN-Transformer & 0.45670 & -0.03110 & 0.45591 & 0.45387 & -0.00438 & -0.10326 \\*
 &  &  & TiRex & \textbf{0.50064} & \textbf{+0.01284} & \textbf{0.51093} & \textbf{0.50229} & \textbf{0.00012} & \textbf{0.02336} \\*
 &  &  & Chronos-2 & \underline{0.47051} & \underline{-0.01729} & 0.42574 & 0.45215 & -0.00380 & -0.06390 \\*
 &  &  & MoE & 0.47032 & -0.01748 & \underline{0.46946} & \underline{0.46829} & \underline{-0.00191} & -0.05800 \\
\midrule
\multirow{5}{*}{$(260,3)$} & \multirow{5}{*}{Volume} & \multirow{5}{*}{0.48699} & CNN-LSTM-ResNet & 0.44965 & -0.03734 & 0.45858 & 0.44273 & -0.00412 & \underline{-0.00880} \\*
 &  &  & CNN-Transformer & 0.45395 & -0.03304 & 0.45314 & 0.45026 & -0.00474 & -0.07311 \\*
 &  &  & TiRex & \textbf{0.49802} & \textbf{+0.01103} & \textbf{0.51114} & \textbf{0.50072} & \textbf{-0.00119} & \textbf{-0.00576} \\*
 &  &  & Chronos-2 & \underline{0.47788} & \underline{-0.00911} & 0.45989 & 0.46970 & -0.00283 & -0.02259 \\*
 &  &  & MoE & 0.47668 & -0.01031 & \underline{0.47585} & \underline{0.47485} & \underline{-0.00216} & -0.01936 \\
\midrule
\multirow{5}{*}{$(260,3)$} & \multirow{5}{*}{Dollar} & \multirow{5}{*}{0.47809} & CNN-LSTM-ResNet & 0.44332 & -0.03477 & 0.45209 & 0.43808 & -0.00569 & \textbf{-0.03252} \\*
 &  &  & CNN-Transformer & 0.44330 & -0.03479 & 0.44241 & 0.43902 & -0.00632 & -0.05812 \\*
 &  &  & TiRex & \textbf{0.48082} & \textbf{+0.00273} & \textbf{0.49334} & \textbf{0.48292} & \textbf{-0.00375} & \underline{-0.03619} \\*
 &  &  & Chronos-2 & \underline{0.46930} & \underline{-0.00879} & \underline{0.46001} & \underline{0.46288} & \underline{-0.00465} & -0.03692 \\*
 &  &  & MoE & 0.44349 & -0.03460 & 0.44280 & 0.43841 & -0.00660 & -0.07685 \\
\midrule
\multirow{5}{*}{$(520,5)$} & \multirow{5}{*}{Time} & \multirow{5}{*}{0.43806} & CNN-LSTM-ResNet & \underline{0.47084} & \underline{+0.03278} & 0.46999 & 0.46649 & \underline{-0.00384} & \underline{0.06648} \\*
 &  &  & CNN-Transformer & \textbf{0.48793} & \textbf{+0.04987} & \underline{0.48718} & \textbf{0.48256} & \textbf{-0.00205} & \textbf{0.09082} \\*
 &  &  & TiRex & 0.46803 & +0.02997 & 0.48415 & \underline{0.47246} & -0.00684 & -0.02767 \\*
 &  &  & Chronos-2 & 0.44304 & +0.00498 & \textbf{0.48807} & 0.44705 & -0.00701 & -0.01272 \\*
 &  &  & MoE & 0.46503 & +0.02697 & 0.46421 & 0.46250 & -0.00410 & 0.03570 \\
\midrule
\multirow{5}{*}{$(520,5)$} & \multirow{5}{*}{Tick} & \multirow{5}{*}{0.43356} & CNN-LSTM-ResNet & \textbf{0.46642} & \textbf{+0.03286} & \underline{0.46559} & \textbf{0.46292} & \textbf{-0.00454} & \textbf{0.07836} \\*
 &  &  & CNN-Transformer & 0.41952 & -0.01404 & 0.41874 & 0.41754 & -0.00932 & -0.03284 \\*
 &  &  & TiRex & 0.44547 & +0.01191 & 0.45331 & 0.44509 & -0.00852 & -0.01390 \\*
 &  &  & Chronos-2 & 0.43944 & +0.00588 & \textbf{0.47444} & 0.44337 & -0.00709 & 0.00719 \\*
 &  &  & MoE & \underline{0.46144} & \underline{+0.02788} & 0.46069 & \underline{0.45820} & \underline{-0.00485} & \underline{0.02734} \\
\midrule
\multirow{5}{*}{$(520,5)$} & \multirow{5}{*}{Volume} & \multirow{5}{*}{0.45138} & CNN-LSTM-ResNet & \underline{0.46782} & \underline{+0.01644} & \underline{0.46708} & \underline{0.46543} & \underline{-0.00513} & \textbf{0.04495} \\*
 &  &  & CNN-Transformer & 0.43590 & -0.01548 & 0.43523 & 0.43383 & -0.00609 & -0.00350 \\*
 &  &  & TiRex & 0.45496 & +0.00358 & 0.46153 & 0.45459 & -0.00691 & -0.03123 \\*
 &  &  & Chronos-2 & 0.45885 & +0.00747 & 0.42561 & 0.45915 & -0.00519 & -0.00836 \\*
 &  &  & MoE & \textbf{0.48959} & \textbf{+0.03821} & \textbf{0.48890} & \textbf{0.48622} & \textbf{-0.00193} & \underline{0.03258} \\
\midrule
\multirow{5}{*}{$(520,5)$} & \multirow{5}{*}{Dollar} & \multirow{5}{*}{0.43506} & CNN-LSTM-ResNet & \underline{0.44092} & \underline{+0.00586} & 0.43983 & \underline{0.43742} & -0.00862 & \textbf{0.00903} \\*
 &  &  & CNN-Transformer & 0.42691 & -0.00815 & 0.42596 & 0.42535 & \underline{-0.00784} & \underline{-0.00447} \\*
 &  &  & TiRex & 0.43584 & +0.00078 & 0.44642 & 0.43682 & -0.01038 & -0.06505 \\*
 &  &  & Chronos-2 & 0.43328 & -0.00178 & \textbf{0.50464} & 0.43703 & -0.00858 & -0.04421 \\*
 &  &  & MoE & \textbf{0.47878} & \textbf{+0.04372} & \underline{0.47820} & \textbf{0.47188} & \textbf{-0.00501} & -0.00778 \\
\midrule
\multirow{5}{*}{$(780,7)$} & \multirow{5}{*}{Time} & \multirow{5}{*}{0.43060} & CNN-LSTM-ResNet & 0.45213 & +0.02153 & 0.45140 & 0.44708 & -0.00562 & \underline{0.08576} \\*
 &  &  & CNN-Transformer & 0.46002 & +0.02942 & 0.45919 & 0.45581 & \underline{-0.00371} & 0.04709 \\*
 &  &  & TiRex & \underline{0.47701} & \underline{+0.04641} & \underline{0.50534} & \underline{0.48546} & -0.00540 & 0.03690 \\*
 &  &  & Chronos-2 & 0.45774 & +0.02714 & 0.39505 & 0.46660 & -0.00458 & 0.05565 \\*
 &  &  & MoE & \textbf{0.50922} & \textbf{+0.07862} & \textbf{0.50844} & \textbf{0.49567} & \textbf{-0.00172} & \textbf{0.08599} \\
\midrule
\multirow{5}{*}{$(780,7)$} & \multirow{5}{*}{Tick} & \multirow{5}{*}{0.45031} & CNN-LSTM-ResNet & 0.47757 & +0.02726 & 0.47687 & 0.47275 & -0.00553 & \textbf{0.10489} \\*
 &  &  & CNN-Transformer & 0.48435 & +0.03404 & 0.48394 & 0.47752 & -0.00693 & -0.00733 \\*
 &  &  & TiRex & \underline{0.49114} & \underline{+0.04083} & 0.50741 & \underline{0.49484} & \underline{-0.00337} & \underline{0.08709} \\*
 &  &  & Chronos-2 & 0.46838 & +0.01807 & \underline{0.50757} & 0.47721 & -0.00617 & 0.04402 \\*
 &  &  & MoE & \textbf{0.53222} & \textbf{+0.08191} & \textbf{0.53182} & \textbf{0.51712} & \textbf{-0.00104} & 0.07551 \\
\midrule
\multirow{5}{*}{$(780,7)$} & \multirow{5}{*}{Volume} & \multirow{5}{*}{0.42499} & CNN-LSTM-ResNet & \textbf{0.45476} & \textbf{+0.02977} & \underline{0.45423} & \textbf{0.44792} & \textbf{-0.00637} & \textbf{0.10634} \\*
 &  &  & CNN-Transformer & 0.39830 & -0.02669 & 0.39753 & 0.39319 & -0.01722 & -0.08731 \\*
 &  &  & TiRex & 0.44449 & +0.01950 & 0.45324 & 0.44611 & -0.00913 & \underline{0.05176} \\*
 &  &  & Chronos-2 & 0.43491 & +0.00992 & \textbf{0.52885} & 0.44078 & -0.00940 & 0.03367 \\*
 &  &  & MoE & \underline{0.45037} & \underline{+0.02538} & 0.44937 & \underline{0.44706} & \underline{-0.00900} & 0.04988 \\
\midrule
\multirow{5}{*}{$(780,7)$} & \multirow{5}{*}{Dollar} & \multirow{5}{*}{0.42374} & CNN-LSTM-ResNet & \underline{0.46844} & \underline{+0.04470} & 0.46786 & \underline{0.46073} & \textbf{-0.00714} & \textbf{0.13558} \\*
 &  &  & CNN-Transformer & 0.43051 & +0.00677 & 0.42947 & 0.42744 & -0.01447 & -0.06741 \\*
 &  &  & TiRex & 0.45033 & +0.02659 & 0.46490 & 0.45420 & -0.01168 & 0.02194 \\*
 &  &  & Chronos-2 & 0.42410 & +0.00036 & \textbf{0.50165} & 0.42523 & -0.01307 & -0.01226 \\*
 &  &  & MoE & \textbf{0.47314} & \textbf{+0.04940} & \underline{0.47233} & \textbf{0.46816} & \underline{-0.00939} & \underline{0.07054} \\
\bottomrule
\end{tabular}%%
}
\endgroup
\end{table*}

\clearpage
\begin{table*}[t]
\centering
\caption{Test-set performance across event types for Buy Long events under $(\beta,k)=(260,3)$.}
\label{tab:event_type_buy_long_b260_k3}
\begingroup
% \footnotesize
\fontsize{8.5pt}{10pt}\selectfont
\setlength{\tabcolsep}{2.7pt}
\renewcommand{\arraystretch}{0.93}
{%
\begin{tabular}{llclcccccc}
\toprule
$(\beta,k)$ & Event type & Baseline $\pi$ & Model & AP $\uparrow$ & $\Delta$AP $\uparrow$ & PR-AUC $\uparrow$ & PC-AUC $\uparrow$ & Return--Coverage AUC $\uparrow$ & Return IC $\uparrow$ \\
\midrule
\multirow{5}{*}{$(260,3)$} & \multirow{5}{*}{AMI} & \multirow{5}{*}{0.69323} & CNN-LSTM-ResNet & 0.66483 & -0.02840 & 0.66199 & 0.65950 & 0.01224 & -0.05267 \\*
 &  &  & CNN-Transformer & 0.66114 & -0.03209 & 0.65764 & 0.65473 & 0.00818 & -0.20096 \\*
 &  &  & TiRex & \textbf{0.72276} & \textbf{+0.02953} & \textbf{0.72355} & \textbf{0.71891} & \textbf{0.01827} & \textbf{0.10998} \\*
 &  &  & Chronos-2 & 0.70157 & +0.00834 & 0.56290 & 0.68523 & 0.01262 & -0.02989 \\*
 &  &  & MoE & \underline{0.71029} & \underline{+0.01706} & \underline{0.70855} & \underline{0.70424} & \underline{0.01813} & \underline{0.06124} \\
\midrule
\multirow{5}{*}{$(260,3)$} & \multirow{5}{*}{Bollinger} & \multirow{5}{*}{0.60419} & CNN-LSTM-ResNet & 0.60465 & +0.00046 & 0.60441 & 0.60311 & 0.00950 & 0.00676 \\*
 &  &  & CNN-Transformer & \underline{0.62760} & \underline{+0.02341} & 0.62751 & \underline{0.62648} & 0.01028 & 0.03049 \\*
 &  &  & TiRex & 0.60609 & +0.00190 & 0.62226 & 0.60245 & 0.00931 & 0.03219 \\*
 &  &  & Chronos-2 & 0.61705 & +0.01286 & \textbf{0.65067} & 0.62632 & \underline{0.01171} & \underline{0.07308} \\*
 &  &  & MoE & \textbf{0.64745} & \textbf{+0.04326} & \underline{0.64725} & \textbf{0.64345} & \textbf{0.01400} & \textbf{0.11430} \\
\midrule
\multirow{5}{*}{$(260,3)$} & \multirow{5}{*}{CS} & \multirow{5}{*}{0.60762} & CNN-LSTM-ResNet & \textbf{0.64686} & \textbf{+0.03924} & \textbf{0.64518} & \textbf{0.63959} & \textbf{0.01570} & \underline{0.04803} \\*
 &  &  & CNN-Transformer & 0.60671 & -0.00091 & 0.60516 & 0.60323 & 0.00844 & -0.04129 \\*
 &  &  & TiRex & 0.59890 & -0.00872 & 0.60820 & 0.59941 & 0.00979 & -0.03638 \\*
 &  &  & Chronos-2 & 0.61427 & +0.00665 & 0.59839 & 0.61573 & 0.01060 & 0.01297 \\*
 &  &  & MoE & \underline{0.63769} & \underline{+0.03007} & \underline{0.63487} & \underline{0.63307} & \underline{0.01387} & \textbf{0.06870} \\
\midrule
\multirow{5}{*}{$(260,3)$} & \multirow{5}{*}{CUSUM} & \multirow{5}{*}{0.65113} & CNN-LSTM-ResNet & 0.64096 & -0.01017 & 0.63996 & 0.63969 & 0.01246 & 0.02671 \\*
 &  &  & CNN-Transformer & \textbf{0.68748} & \textbf{+0.03635} & \textbf{0.68669} & \textbf{0.68534} & \underline{0.01439} & 0.04702 \\*
 &  &  & TiRex & 0.65364 & +0.00251 & 0.66640 & 0.65119 & 0.01251 & 0.01511 \\*
 &  &  & Chronos-2 & 0.66765 & +0.01652 & 0.68145 & 0.67655 & 0.01390 & \underline{0.05728} \\*
 &  &  & MoE & \underline{0.68709} & \underline{+0.03596} & \underline{0.68653} & \underline{0.68464} & \textbf{0.01624} & \textbf{0.10745} \\
\midrule
\multirow{5}{*}{$(260,3)$} & \multirow{5}{*}{Entropy} & \multirow{5}{*}{0.51957} & CNN-LSTM-ResNet & 0.51749 & -0.00208 & 0.51327 & 0.51053 & 0.00049 & -0.04578 \\*
 &  &  & CNN-Transformer & 0.50873 & -0.01084 & 0.50384 & 0.49669 & -0.00357 & -0.04495 \\*
 &  &  & TiRex & 0.52689 & +0.00732 & \textbf{0.53575} & 0.52840 & \underline{0.00387} & 0.01689 \\*
 &  &  & Chronos-2 & \textbf{0.54262} & \textbf{+0.02305} & 0.51850 & \textbf{0.54635} & 0.00186 & \textbf{0.09575} \\*
 &  &  & MoE & \underline{0.54032} & \underline{+0.02075} & \underline{0.53449} & \underline{0.53270} & \textbf{0.00502} & \underline{0.07617} \\
\midrule
\multirow{5}{*}{$(260,3)$} & \multirow{5}{*}{MACD} & \multirow{5}{*}{0.60845} & CNN-LSTM-ResNet & \underline{0.68110} & \underline{+0.07265} & \underline{0.68016} & \underline{0.67288} & \underline{0.01590} & 0.11514 \\*
 &  &  & CNN-Transformer & 0.59828 & -0.01017 & 0.59624 & 0.59566 & 0.00833 & -0.04376 \\*
 &  &  & TiRex & 0.65226 & +0.04381 & 0.67150 & 0.65837 & 0.01566 & \underline{0.11616} \\*
 &  &  & Chronos-2 & 0.58646 & -0.02199 & 0.55618 & 0.57182 & 0.00688 & -0.10743 \\*
 &  &  & MoE & \textbf{0.72932} & \textbf{+0.12087} & \textbf{0.72887} & \textbf{0.71219} & \textbf{0.01815} & \textbf{0.15656} \\
\midrule
\multirow{5}{*}{$(260,3)$} & \multirow{5}{*}{RSI} & \multirow{5}{*}{0.64595} & CNN-LSTM-ResNet & 0.62647 & -0.01948 & 0.62523 & 0.62378 & 0.00990 & -0.08259 \\*
 &  &  & CNN-Transformer & \textbf{0.70020} & \textbf{+0.05425} & \underline{0.69884} & \underline{0.69564} & 0.01509 & \textbf{0.13522} \\*
 &  &  & TiRex & \underline{0.69912} & \underline{+0.05317} & \textbf{0.72579} & \textbf{0.70425} & \textbf{0.01933} & \underline{0.12511} \\*
 &  &  & Chronos-2 & 0.62876 & -0.01719 & 0.58143 & 0.60887 & 0.00937 & -0.04385 \\*
 &  &  & MoE & 0.67499 & +0.02904 & 0.67408 & 0.67162 & \underline{0.01555} & 0.05046 \\
\bottomrule
\end{tabular}%
}
\endgroup
\end{table*}

\clearpage
\begin{table*}[t]
\centering
\caption{Test-set performance across event types for Buy Long events under $(\beta,k)=(520,5)$.}
\label{tab:event_type_buy_long_b520_k5}
\begingroup
% \footnotesize
\fontsize{8.5pt}{10pt}\selectfont
\setlength{\tabcolsep}{2.7pt}
\renewcommand{\arraystretch}{0.93}
{%
\begin{tabular}{llclcccccc}
\toprule
$(\beta,k)$ & Event type & Baseline $\pi$ & Model & AP $\uparrow$ & $\Delta$AP $\uparrow$ & PR-AUC $\uparrow$ & PC-AUC $\uparrow$ & Return--Coverage AUC $\uparrow$ & Return IC $\uparrow$ \\
\midrule
\multirow{5}{*}{$(520,5)$} & \multirow{5}{*}{AMI} & \multirow{5}{*}{0.60504} & CNN-LSTM-ResNet & \textbf{0.64248} & \textbf{+0.03744} & \textbf{0.64049} & \textbf{0.63166} & 0.01312 & 0.04690 \\*
 &  &  & CNN-Transformer & 0.59271 & -0.01233 & 0.58725 & 0.58229 & 0.00798 & -0.03200 \\*
 &  &  & TiRex & 0.62281 & +0.01777 & \underline{0.62846} & 0.62068 & 0.01317 & 0.05626 \\*
 &  &  & Chronos-2 & \underline{0.63233} & \underline{+0.02729} & 0.58212 & \underline{0.63163} & \textbf{0.01452} & \underline{0.06746} \\*
 &  &  & MoE & 0.62517 & +0.02013 & 0.61952 & 0.61766 & \underline{0.01451} & \textbf{0.08875} \\
\midrule
\multirow{5}{*}{$(520,5)$} & \multirow{5}{*}{Bollinger} & \multirow{5}{*}{0.62925} & CNN-LSTM-ResNet & 0.63082 & +0.00157 & 0.63056 & 0.62970 & 0.02028 & -0.00223 \\*
 &  &  & CNN-Transformer & 0.63259 & +0.00334 & 0.63209 & 0.63186 & 0.01966 & 0.02226 \\*
 &  &  & TiRex & \textbf{0.64863} & \textbf{+0.01938} & \textbf{0.66952} & \textbf{0.64808} & 0.02115 & \underline{0.07141} \\*
 &  &  & Chronos-2 & 0.63780 & +0.00855 & \underline{0.65388} & \underline{0.64543} & \underline{0.02158} & 0.04500 \\*
 &  &  & MoE & \underline{0.63977} & \underline{+0.01052} & 0.63942 & 0.63914 & \textbf{0.02307} & \textbf{0.08688} \\
\midrule
\multirow{5}{*}{$(520,5)$} & \multirow{5}{*}{CS} & \multirow{5}{*}{0.60082} & CNN-LSTM-ResNet & 0.59924 & -0.00158 & 0.59744 & 0.59535 & 0.01394 & -0.00063 \\*
 &  &  & CNN-Transformer & 0.60808 & +0.00726 & 0.60662 & 0.60390 & 0.01686 & 0.00461 \\*
 &  &  & TiRex & \underline{0.62041} & \underline{+0.01959} & \textbf{0.63574} & \textbf{0.62366} & \textbf{0.02092} & \underline{0.08437} \\*
 &  &  & Chronos-2 & 0.59599 & -0.00483 & 0.58053 & 0.59073 & 0.01307 & -0.02696 \\*
 &  &  & MoE & \textbf{0.62317} & \textbf{+0.02235} & \underline{0.62156} & \underline{0.61887} & \underline{0.02078} & \textbf{0.08534} \\
\midrule
\multirow{5}{*}{$(520,5)$} & \multirow{5}{*}{CUSUM} & \multirow{5}{*}{0.65496} & CNN-LSTM-ResNet & 0.64793 & -0.00703 & 0.64735 & 0.64649 & 0.01840 & -0.00277 \\*
 &  &  & CNN-Transformer & \textbf{0.67820} & \textbf{+0.02324} & \underline{0.67730} & \textbf{0.67647} & 0.02066 & 0.06602 \\*
 &  &  & TiRex & 0.66105 & +0.00609 & \textbf{0.67731} & 0.65950 & \underline{0.02220} & \underline{0.10140} \\*
 &  &  & Chronos-2 & \underline{0.66255} & \underline{+0.00759} & 0.64750 & \underline{0.66398} & 0.01941 & 0.04886 \\*
 &  &  & MoE & 0.65896 & +0.00400 & 0.65831 & 0.65779 & \textbf{0.02296} & \textbf{0.13090} \\
\midrule
\multirow{5}{*}{$(520,5)$} & \multirow{5}{*}{Entropy} & \multirow{5}{*}{0.59449} & CNN-LSTM-ResNet & 0.58733 & -0.00716 & 0.58336 & 0.58149 & 0.01277 & -0.04351 \\*
 &  &  & CNN-Transformer & 0.56778 & -0.02671 & 0.56318 & 0.56109 & 0.01008 & -0.05426 \\*
 &  &  & TiRex & \textbf{0.62630} & \textbf{+0.03181} & \textbf{0.64130} & \textbf{0.62918} & \textbf{0.02105} & \textbf{0.14478} \\*
 &  &  & Chronos-2 & 0.59431 & -0.00018 & 0.53753 & 0.57561 & 0.01095 & -0.01766 \\*
 &  &  & MoE & \underline{0.60640} & \underline{+0.01191} & \underline{0.60138} & \underline{0.59897} & \underline{0.01549} & \underline{0.08693} \\
\midrule
\multirow{5}{*}{$(520,5)$} & \multirow{5}{*}{MACD} & \multirow{5}{*}{0.62788} & CNN-LSTM-ResNet & 0.61101 & -0.01687 & 0.61010 & 0.60772 & 0.01751 & -0.10019 \\*
 &  &  & CNN-Transformer & 0.62297 & -0.00491 & 0.62160 & 0.61958 & 0.01963 & 0.01634 \\*
 &  &  & TiRex & \textbf{0.67910} & \textbf{+0.05122} & \textbf{0.72652} & \textbf{0.69193} & \textbf{0.02794} & \textbf{0.11874} \\*
 &  &  & Chronos-2 & 0.61574 & -0.01214 & 0.53015 & 0.59140 & 0.01838 & -0.01264 \\*
 &  &  & MoE & \underline{0.62816} & \underline{+0.00028} & \underline{0.62698} & \underline{0.62608} & \underline{0.02244} & \underline{0.03238} \\
\midrule
\multirow{5}{*}{$(520,5)$} & \multirow{5}{*}{RSI} & \multirow{5}{*}{0.61681} & CNN-LSTM-ResNet & \textbf{0.63963} & \textbf{+0.02282} & \underline{0.63897} & \textbf{0.63298} & \textbf{0.02157} & -0.02239 \\*
 &  &  & CNN-Transformer & 0.57202 & -0.04479 & 0.56985 & 0.56609 & 0.01075 & -0.10771 \\*
 &  &  & TiRex & \underline{0.62847} & \underline{+0.01166} & \textbf{0.65201} & \underline{0.63049} & \underline{0.01962} & \underline{0.03255} \\*
 &  &  & Chronos-2 & 0.59192 & -0.02489 & 0.52457 & 0.55230 & 0.00841 & -0.08541 \\*
 &  &  & MoE & 0.61761 & +0.00080 & 0.61543 & 0.61384 & 0.01948 & \textbf{0.04066} \\
\bottomrule
\end{tabular}%
}
\endgroup
\end{table*}

\clearpage
\begin{table*}[t]
\centering
\caption{Test-set performance across event types for Buy Long events under $(\beta,k)=(780,7)$.}
\label{tab:event_type_buy_long_b780_k7}
\begingroup
% \footnotesize
\fontsize{8.5pt}{10pt}\selectfont
\setlength{\tabcolsep}{2.7pt}
\renewcommand{\arraystretch}{0.93}
{%
\begin{tabular}{llclcccccc}
\toprule
$(\beta,k)$ & Event type & Baseline $\pi$ & Model & AP $\uparrow$ & $\Delta$AP $\uparrow$ & PR-AUC $\uparrow$ & PC-AUC $\uparrow$ & Return--Coverage AUC $\uparrow$ & Return IC $\uparrow$ \\
\midrule
\multirow{5}{*}{$(780,7)$} & \multirow{5}{*}{AMI} & \multirow{5}{*}{0.59524} & CNN-LSTM-ResNet & 0.53871 & -0.05653 & 0.53350 & 0.51735 & -0.00114 & -0.10954 \\*
 &  &  & CNN-Transformer & \underline{0.63578} & \underline{+0.04054} & \textbf{0.63197} & \underline{0.62824} & 0.00982 & \underline{0.02993} \\*
 &  &  & TiRex & 0.60071 & +0.00547 & \underline{0.61781} & 0.60316 & \textbf{0.02042} & 0.02010 \\*
 &  &  & Chronos-2 & \textbf{0.64216} & \textbf{+0.04692} & 0.59503 & \textbf{0.63827} & \underline{0.01379} & \textbf{0.11215} \\*
 &  &  & MoE & 0.56645 & -0.02879 & 0.56087 & 0.55331 & 0.00698 & -0.01437 \\
\midrule
\multirow{5}{*}{$(780,7)$} & \multirow{5}{*}{Bollinger} & \multirow{5}{*}{0.67383} & CNN-LSTM-ResNet & 0.66682 & -0.00701 & 0.66638 & 0.66571 & 0.02442 & -0.02643 \\*
 &  &  & CNN-Transformer & \textbf{0.71774} & \textbf{+0.04391} & \underline{0.71776} & \underline{0.71408} & \textbf{0.03212} & 0.05280 \\*
 &  &  & TiRex & \underline{0.71039} & \underline{+0.03656} & \textbf{0.74165} & \textbf{0.71586} & \underline{0.03182} & \textbf{0.09364} \\*
 &  &  & Chronos-2 & 0.67996 & +0.00613 & 0.68849 & 0.68492 & 0.02903 & \underline{0.06035} \\*
 &  &  & MoE & 0.66199 & -0.01184 & 0.66163 & 0.65692 & 0.02525 & 0.04683 \\
\midrule
\multirow{5}{*}{$(780,7)$} & \multirow{5}{*}{CS} & \multirow{5}{*}{0.60890} & CNN-LSTM-ResNet & 0.58267 & -0.02623 & 0.57992 & 0.57243 & 0.01509 & -0.03150 \\*
 &  &  & CNN-Transformer & \textbf{0.66103} & \textbf{+0.05213} & \underline{0.65981} & \textbf{0.65428} & \underline{0.03026} & 0.04889 \\*
 &  &  & TiRex & \underline{0.65049} & \underline{+0.04159} & \textbf{0.66995} & \underline{0.65356} & \textbf{0.03575} & \underline{0.15537} \\*
 &  &  & Chronos-2 & 0.61587 & +0.00697 & 0.60435 & 0.61395 & 0.02700 & 0.04487 \\*
 &  &  & MoE & 0.62786 & +0.01896 & 0.62517 & 0.61684 & 0.02726 & \textbf{0.16938} \\
\midrule
\multirow{5}{*}{$(780,7)$} & \multirow{5}{*}{CUSUM} & \multirow{5}{*}{0.68099} & CNN-LSTM-ResNet & 0.68705 & +0.00606 & 0.68616 & 0.68351 & 0.02676 & 0.00691 \\*
 &  &  & CNN-Transformer & \textbf{0.71445} & \textbf{+0.03346} & \underline{0.71414} & \textbf{0.71206} & \underline{0.03288} & 0.05214 \\*
 &  &  & TiRex & \underline{0.70768} & \underline{+0.02669} & \textbf{0.73010} & \underline{0.71093} & \textbf{0.03607} & \underline{0.13992} \\*
 &  &  & Chronos-2 & 0.68706 & +0.00607 & 0.70480 & 0.69405 & 0.03207 & 0.05551 \\*
 &  &  & MoE & 0.68712 & +0.00613 & 0.68626 & 0.68215 & 0.03161 & \textbf{0.14415} \\
\midrule
\multirow{5}{*}{$(780,7)$} & \multirow{5}{*}{Entropy} & \multirow{5}{*}{0.61570} & CNN-LSTM-ResNet & \textbf{0.63116} & \textbf{+0.01546} & \underline{0.62547} & \textbf{0.62432} & 0.02010 & 0.02124 \\*
 &  &  & CNN-Transformer & \underline{0.63036} & \underline{+0.01466} & 0.62494 & 0.62024 & \underline{0.02432} & 0.09600 \\*
 &  &  & TiRex & 0.62799 & +0.01229 & \textbf{0.63109} & \underline{0.62255} & \textbf{0.02997} & \textbf{0.17377} \\*
 &  &  & Chronos-2 & 0.59298 & -0.02272 & 0.57185 & 0.57524 & 0.01662 & -0.02423 \\*
 &  &  & MoE & 0.60775 & -0.00795 & 0.60301 & 0.59657 & 0.02248 & \underline{0.13233} \\
\midrule
\multirow{5}{*}{$(780,7)$} & \multirow{5}{*}{MACD} & \multirow{5}{*}{0.73042} & CNN-LSTM-ResNet & 0.70843 & -0.02199 & 0.70780 & 0.70462 & 0.03758 & 0.01027 \\*
 &  &  & CNN-Transformer & \underline{0.76538} & \underline{+0.03496} & \underline{0.76499} & \underline{0.76262} & \underline{0.04196} & \underline{0.07690} \\*
 &  &  & TiRex & \textbf{0.76943} & \textbf{+0.03901} & \textbf{0.79315} & \textbf{0.77606} & \textbf{0.04358} & \textbf{0.09529} \\*
 &  &  & Chronos-2 & 0.72333 & -0.00709 & 0.72634 & 0.72023 & 0.03721 & -0.01643 \\*
 &  &  & MoE & 0.70506 & -0.02536 & 0.70385 & 0.70227 & 0.03711 & -0.03992 \\
\midrule
\multirow{5}{*}{$(780,7)$} & \multirow{5}{*}{RSI} & \multirow{5}{*}{0.64632} & CNN-LSTM-ResNet & 0.60848 & -0.03784 & 0.60658 & 0.59974 & 0.01181 & -0.10782 \\*
 &  &  & CNN-Transformer & \underline{0.66101} & \underline{+0.01469} & \underline{0.66008} & \underline{0.65708} & \underline{0.02375} & \underline{0.00499} \\*
 &  &  & TiRex & \textbf{0.66940} & \textbf{+0.02308} & \textbf{0.70700} & \textbf{0.67726} & \textbf{0.03317} & \textbf{0.05344} \\*
 &  &  & Chronos-2 & 0.59679 & -0.04953 & 0.53013 & 0.53527 & 0.01363 & -0.13237 \\*
 &  &  & MoE & 0.62038 & -0.02594 & 0.61894 & 0.60156 & 0.01865 & 0.00333 \\
\bottomrule
\end{tabular}%
}
\endgroup
\end{table*}

\clearpage
\begin{table*}[t]
\centering
\caption{Test-set performance across event types for Sell Short events under $(\beta,k)=(260,3)$.}
\label{tab:event_type_sell_short_b260_k3}
\begingroup
% \footnotesize
\fontsize{8.5pt}{10pt}\selectfont
\setlength{\tabcolsep}{2.7pt}
\renewcommand{\arraystretch}{0.93}
{%
\begin{tabular}{llclcccccc}
\toprule
$(\beta,k)$ & Event type & Baseline $\pi$ & Model & AP $\uparrow$ & $\Delta$AP $\uparrow$ & PR-AUC $\uparrow$ & PC-AUC $\uparrow$ & Return--Coverage AUC $\uparrow$ & Return IC $\uparrow$ \\
\midrule
\multirow{5}{*}{$(260,3)$} & \multirow{5}{*}{AMI} & \multirow{5}{*}{0.45355} & CNN-LSTM-ResNet & \textbf{0.47787} & \textbf{+0.02432} & \underline{0.48160} & \underline{0.46884} & \textbf{-0.00066} & \textbf{0.05720} \\*
 &  &  & CNN-Transformer & 0.46865 & +0.01510 & 0.46224 & 0.45770 & -0.00637 & 0.01497 \\*
 &  &  & TiRex & 0.46726 & +0.01371 & 0.45514 & 0.46151 & -0.00725 & -0.04342 \\*
 &  &  & Chronos-2 & 0.46450 & +0.01095 & \textbf{0.53182} & \textbf{0.47595} & -0.00280 & \underline{0.03842} \\*
 &  &  & MoE & \underline{0.46884} & \underline{+0.01529} & 0.45947 & 0.45714 & \underline{-0.00245} & 0.01700 \\
\midrule
\multirow{5}{*}{$(260,3)$} & \multirow{5}{*}{Bollinger} & \multirow{5}{*}{0.50360} & CNN-LSTM-ResNet & 0.46940 & -0.03420 & 0.47583 & 0.46358 & -0.00316 & \underline{-0.02442} \\*
 &  &  & CNN-Transformer & 0.46847 & -0.03513 & 0.46796 & 0.46537 & -0.00361 & -0.07502 \\*
 &  &  & TiRex & \textbf{0.52572} & \textbf{+0.02212} & \textbf{0.54108} & \textbf{0.52924} & \textbf{0.00040} & \textbf{0.01183} \\*
 &  &  & Chronos-2 & \underline{0.49402} & \underline{-0.00958} & 0.45033 & \underline{0.48008} & \underline{-0.00307} & -0.04627 \\*
 &  &  & MoE & 0.47741 & -0.02619 & \underline{0.47695} & 0.47543 & -0.00343 & -0.08441 \\
\midrule
\multirow{5}{*}{$(260,3)$} & \multirow{5}{*}{CS} & \multirow{5}{*}{0.46681} & CNN-LSTM-ResNet & 0.44349 & -0.02332 & \underline{0.45524} & 0.43834 & \underline{-0.00181} & \textbf{0.01855} \\*
 &  &  & CNN-Transformer & \underline{0.45528} & \underline{-0.01153} & 0.45253 & \underline{0.44959} & -0.00245 & -0.05696 \\*
 &  &  & TiRex & 0.43971 & -0.02710 & 0.42912 & 0.42761 & -0.00647 & -0.14526 \\*
 &  &  & Chronos-2 & 0.45271 & -0.01410 & 0.39588 & 0.43221 & -0.00413 & -0.04114 \\*
 &  &  & MoE & \textbf{0.46381} & \textbf{-0.00300} & \textbf{0.46034} & \textbf{0.45755} & \textbf{-0.00177} & \underline{-0.01164} \\
\midrule
\multirow{5}{*}{$(260,3)$} & \multirow{5}{*}{CUSUM} & \multirow{5}{*}{0.48434} & CNN-LSTM-ResNet & 0.47333 & -0.01101 & \underline{0.47785} & 0.47164 & \textbf{-0.00136} & \textbf{0.04539} \\*
 &  &  & CNN-Transformer & 0.44873 & -0.03561 & 0.44781 & 0.44551 & -0.00558 & -0.08280 \\*
 &  &  & TiRex & \textbf{0.48287} & \textbf{-0.00147} & \textbf{0.49762} & \textbf{0.48429} & -0.00332 & -0.04846 \\*
 &  &  & Chronos-2 & 0.46449 & -0.01985 & 0.44274 & 0.45377 & -0.00413 & -0.05611 \\*
 &  &  & MoE & \underline{0.47545} & \underline{-0.00889} & 0.47453 & \underline{0.47377} & \underline{-0.00226} & \underline{-0.00345} \\
\midrule
\multirow{5}{*}{$(260,3)$} & \multirow{5}{*}{Entropy} & \multirow{5}{*}{0.50760} & CNN-LSTM-ResNet & 0.50626 & -0.00134 & 0.51022 & 0.50079 & \underline{0.00006} & \underline{0.06623} \\*
 &  &  & CNN-Transformer & 0.48429 & -0.02331 & 0.48047 & 0.47616 & -0.00446 & -0.06623 \\*
 &  &  & TiRex & \textbf{0.54725} & \textbf{+0.03965} & \underline{0.54873} & \textbf{0.54431} & \textbf{0.00248} & \textbf{0.07191} \\*
 &  &  & Chronos-2 & \underline{0.51770} & \underline{+0.01010} & \textbf{0.57980} & \underline{0.52750} & -0.00040 & -0.00686 \\*
 &  &  & MoE & 0.51370 & +0.00610 & 0.51000 & 0.50754 & -0.00003 & -0.02744 \\
\midrule
\multirow{5}{*}{$(260,3)$} & \multirow{5}{*}{MACD} & \multirow{5}{*}{0.40320} & CNN-LSTM-ResNet & 0.35252 & -0.05068 & 0.37227 & 0.34038 & -0.01273 & -0.15189 \\*
 &  &  & CNN-Transformer & \textbf{0.42327} & \textbf{+0.02007} & \textbf{0.42011} & \textbf{0.41804} & \underline{-0.00679} & \textbf{-0.00540} \\*
 &  &  & TiRex & \underline{0.40889} & \underline{+0.00569} & 0.40835 & \underline{0.40854} & \textbf{-0.00521} & -0.02558 \\*
 &  &  & Chronos-2 & 0.39959 & -0.00361 & \underline{0.41206} & 0.39181 & -0.00780 & \underline{-0.00559} \\*
 &  &  & MoE & 0.37623 & -0.02697 & 0.37272 & 0.36993 & -0.00944 & -0.11859 \\
\midrule
\multirow{5}{*}{$(260,3)$} & \multirow{5}{*}{RSI} & \multirow{5}{*}{0.44705} & CNN-LSTM-ResNet & 0.41496 & -0.03209 & 0.42331 & 0.40968 & -0.00639 & -0.01765 \\*
 &  &  & CNN-Transformer & 0.42527 & -0.02178 & 0.42424 & 0.42244 & -0.00591 & -0.04295 \\*
 &  &  & TiRex & \textbf{0.46414} & \textbf{+0.01709} & \textbf{0.47425} & \textbf{0.46568} & \textbf{-0.00162} & \textbf{0.04235} \\*
 &  &  & Chronos-2 & 0.42552 & -0.02153 & 0.38402 & 0.40777 & -0.00645 & -0.05617 \\*
 &  &  & MoE & \underline{0.43666} & \underline{-0.01039} & \underline{0.43539} & \underline{0.43451} & \underline{-0.00357} & \underline{0.00289} \\
\bottomrule
\end{tabular}%
}
\endgroup
\end{table*}

\clearpage
\begin{table*}[t]
\centering
\caption{Test-set performance across event types for Sell Short events under $(\beta,k)=(520,5)$.}
\label{tab:event_type_sell_short_b520_k5}
\begingroup
% \footnotesize
\fontsize{8.5pt}{10pt}\selectfont
\setlength{\tabcolsep}{2.7pt}
\renewcommand{\arraystretch}{0.93}
{%
\begin{tabular}{llclcccccc}
\toprule
$(\beta,k)$ & Event type & Baseline $\pi$ & Model & AP $\uparrow$ & $\Delta$AP $\uparrow$ & PR-AUC $\uparrow$ & PC-AUC $\uparrow$ & Return--Coverage AUC $\uparrow$ & Return IC $\uparrow$ \\
\midrule
\multirow{5}{*}{$(520,5)$} & \multirow{5}{*}{AMI} & \multirow{5}{*}{0.43820} & CNN-LSTM-ResNet & \underline{0.50592} & \underline{+0.06772} & 0.49922 & 0.48842 & -0.00084 & 0.02972 \\*
 &  &  & CNN-Transformer & 0.37305 & -0.06515 & 0.36595 & 0.34671 & -0.01008 & -0.09210 \\*
 &  &  & TiRex & 0.48673 & +0.04853 & 0.46533 & 0.46944 & -0.00521 & 0.05911 \\*
 &  &  & Chronos-2 & 0.49541 & +0.05721 & \underline{0.50443} & \underline{0.49931} & \underline{0.00548} & \textbf{0.23531} \\*
 &  &  & MoE & \textbf{0.54268} & \textbf{+0.10448} & \textbf{0.53637} & \textbf{0.51869} & \textbf{0.00563} & \underline{0.16470} \\
\midrule
\multirow{5}{*}{$(520,5)$} & \multirow{5}{*}{Bollinger} & \multirow{5}{*}{0.45981} & CNN-LSTM-ResNet & 0.47377 & +0.01396 & 0.47339 & 0.47115 & -0.00468 & \underline{0.03466} \\*
 &  &  & CNN-Transformer & 0.46786 & +0.00805 & 0.46742 & 0.46663 & \underline{-0.00352} & \textbf{0.03601} \\*
 &  &  & TiRex & \underline{0.48011} & \underline{+0.02030} & \underline{0.49504} & \underline{0.48403} & -0.00659 & -0.03420 \\*
 &  &  & Chronos-2 & 0.46199 & +0.00218 & \textbf{0.50866} & 0.46523 & -0.00598 & -0.02219 \\*
 &  &  & MoE & \textbf{0.49068} & \textbf{+0.03087} & 0.49009 & \textbf{0.48821} & \textbf{-0.00348} & 0.01377 \\
\midrule
\multirow{5}{*}{$(520,5)$} & \multirow{5}{*}{CS} & \multirow{5}{*}{0.40662} & CNN-LSTM-ResNet & 0.40610 & -0.00052 & 0.40111 & 0.39865 & -0.01288 & -0.03174 \\*
 &  &  & CNN-Transformer & 0.42350 & +0.01688 & 0.42035 & 0.41755 & -0.01127 & 0.01546 \\*
 &  &  & TiRex & 0.38107 & -0.02555 & 0.36584 & 0.36495 & -0.02399 & -0.09018 \\*
 &  &  & Chronos-2 & \underline{0.42402} & \underline{+0.01740} & \textbf{0.59178} & \underline{0.42771} & \underline{-0.01096} & \underline{0.04454} \\*
 &  &  & MoE & \textbf{0.47419} & \textbf{+0.06757} & \underline{0.47207} & \textbf{0.45708} & \textbf{-0.00461} & \textbf{0.05465} \\
\midrule
\multirow{5}{*}{$(520,5)$} & \multirow{5}{*}{CUSUM} & \multirow{5}{*}{0.42732} & CNN-LSTM-ResNet & \textbf{0.46281} & \textbf{+0.03549} & \textbf{0.46203} & \textbf{0.45930} & \textbf{-0.00488} & \textbf{0.08676} \\*
 &  &  & CNN-Transformer & 0.43925 & +0.01193 & 0.43822 & 0.43712 & \underline{-0.00710} & \underline{0.06193} \\*
 &  &  & TiRex & 0.43133 & +0.00401 & 0.44175 & 0.43140 & -0.01152 & -0.04536 \\*
 &  &  & Chronos-2 & 0.43727 & +0.00995 & \underline{0.45847} & \underline{0.44153} & -0.00939 & -0.01032 \\*
 &  &  & MoE & \underline{0.44218} & \underline{+0.01486} & 0.44133 & 0.43982 & -0.00808 & -0.00205 \\
\midrule
\multirow{5}{*}{$(520,5)$} & \multirow{5}{*}{Entropy} & \multirow{5}{*}{0.43974} & CNN-LSTM-ResNet & \textbf{0.50875} & \textbf{+0.06901} & \textbf{0.50502} & \textbf{0.49525} & \textbf{0.00384} & \textbf{0.10998} \\*
 &  &  & CNN-Transformer & 0.44526 & +0.00552 & 0.43974 & 0.43787 & -0.00647 & -0.03419 \\*
 &  &  & TiRex & 0.45539 & +0.01565 & 0.44734 & 0.44799 & -0.00602 & 0.02132 \\*
 &  &  & Chronos-2 & \underline{0.46490} & \underline{+0.02516} & 0.42354 & \underline{0.46287} & -0.00477 & 0.06135 \\*
 &  &  & MoE & 0.45891 & +0.01917 & \underline{0.45368} & 0.45085 & \underline{-0.00251} & \underline{0.10322} \\
\midrule
\multirow{5}{*}{$(520,5)$} & \multirow{5}{*}{MACD} & \multirow{5}{*}{0.35642} & CNN-LSTM-ResNet & 0.35382 & -0.00260 & 0.35131 & 0.34467 & -0.01719 & -0.02289 \\*
 &  &  & CNN-Transformer & \textbf{0.39155} & \textbf{+0.03513} & \underline{0.38784} & \textbf{0.38421} & \textbf{-0.01056} & \textbf{0.07547} \\*
 &  &  & TiRex & 0.32159 & -0.03483 & 0.30399 & 0.30238 & -0.01766 & -0.13252 \\*
 &  &  & Chronos-2 & 0.33167 & -0.02475 & \textbf{0.53970} & 0.32314 & -0.01649 & -0.10965 \\*
 &  &  & MoE & \underline{0.38251} & \underline{+0.02609} & 0.37928 & \underline{0.37313} & \underline{-0.01263} & \underline{0.00067} \\
\midrule
\multirow{5}{*}{$(520,5)$} & \multirow{5}{*}{RSI} & \multirow{5}{*}{0.44049} & CNN-LSTM-ResNet & \underline{0.47760} & \underline{+0.03711} & 0.47670 & \underline{0.47316} & -0.00430 & \textbf{0.07193} \\*
 &  &  & CNN-Transformer & 0.40396 & -0.03653 & 0.40288 & 0.39710 & -0.00844 & -0.03205 \\*
 &  &  & TiRex & 0.45071 & +0.01022 & 0.45941 & 0.45128 & \underline{-0.00351} & -0.00289 \\*
 &  &  & Chronos-2 & 0.44525 & +0.00476 & \textbf{0.50504} & 0.45094 & -0.00387 & -0.00963 \\*
 &  &  & MoE & \textbf{0.50469} & \textbf{+0.06420} & \underline{0.50373} & \textbf{0.49613} & \textbf{0.00121} & \underline{0.05512} \\
\bottomrule
\end{tabular}%
}
\endgroup
\end{table*}

\clearpage
\begin{table*}[t]
\centering
\caption{Test-set performance across event types for Sell Short events under $(\beta,k)=(780,7)$.}
\label{tab:event_type_sell_short_b780_k7}
\begingroup
% \footnotesize
\fontsize{8.5pt}{10pt}\selectfont
\setlength{\tabcolsep}{2.7pt}
\renewcommand{\arraystretch}{0.93}
{%
\begin{tabular}{llclcccccc}
\toprule
$(\beta,k)$ & Event type & Baseline $\pi$ & Model & AP $\uparrow$ & $\Delta$AP $\uparrow$ & PR-AUC $\uparrow$ & PC-AUC $\uparrow$ & Return--Coverage AUC $\uparrow$ & Return IC $\uparrow$ \\
\midrule
\multirow{5}{*}{$(780,7)$} & \multirow{5}{*}{AMI} & \multirow{5}{*}{0.40964} & CNN-LSTM-ResNet & \textbf{0.48412} & \textbf{+0.07448} & \textbf{0.47844} & \textbf{0.46150} & \textbf{-0.00454} & 0.07879 \\*
 &  &  & CNN-Transformer & \underline{0.46773} & \underline{+0.05809} & \underline{0.46021} & \underline{0.45199} & -0.00661 & \underline{0.09410} \\*
 &  &  & TiRex & 0.44297 & +0.03333 & 0.45132 & 0.44205 & -0.00965 & 0.09315 \\*
 &  &  & Chronos-2 & 0.43931 & +0.02967 & 0.35557 & 0.43526 & \underline{-0.00586} & \textbf{0.17871} \\*
 &  &  & MoE & 0.44860 & +0.03896 & 0.43736 & 0.43354 & -0.00995 & 0.03386 \\
\midrule
\multirow{5}{*}{$(780,7)$} & \multirow{5}{*}{Bollinger} & \multirow{5}{*}{0.45147} & CNN-LSTM-ResNet & 0.44689 & -0.00458 & 0.44648 & 0.44288 & -0.00852 & 0.04875 \\*
 &  &  & CNN-Transformer & 0.44122 & -0.01025 & 0.44059 & 0.43990 & -0.01042 & -0.05957 \\*
 &  &  & TiRex & \underline{0.49812} & \underline{+0.04665} & \underline{0.52289} & \textbf{0.50484} & \underline{-0.00506} & \underline{0.05364} \\*
 &  &  & Chronos-2 & 0.45945 & +0.00798 & \textbf{0.54444} & 0.46530 & -0.00789 & 0.00327 \\*
 &  &  & MoE & \textbf{0.50561} & \textbf{+0.05414} & 0.50510 & \underline{0.49976} & \textbf{-0.00400} & \textbf{0.07115} \\
\midrule
\multirow{5}{*}{$(780,7)$} & \multirow{5}{*}{CS} & \multirow{5}{*}{0.40811} & CNN-LSTM-ResNet & \underline{0.43482} & \underline{+0.02671} & \underline{0.43182} & \underline{0.42368} & \underline{-0.01074} & \underline{0.07947} \\*
 &  &  & CNN-Transformer & \textbf{0.47733} & \textbf{+0.06922} & \textbf{0.47394} & \textbf{0.46497} & \textbf{-0.00812} & \textbf{0.08416} \\*
 &  &  & TiRex & 0.40294 & -0.00517 & 0.38538 & 0.39096 & -0.02628 & -0.01635 \\*
 &  &  & Chronos-2 & 0.40563 & -0.00248 & 0.34812 & 0.39674 & -0.02029 & 0.01168 \\*
 &  &  & MoE & 0.42590 & +0.01779 & 0.42075 & 0.41771 & -0.02024 & -0.02453 \\
\midrule
\multirow{5}{*}{$(780,7)$} & \multirow{5}{*}{CUSUM} & \multirow{5}{*}{0.40869} & CNN-LSTM-ResNet & \underline{0.43783} & \underline{+0.02914} & 0.43687 & 0.43394 & \textbf{-0.01003} & \textbf{0.09755} \\*
 &  &  & CNN-Transformer & 0.40641 & -0.00228 & 0.40505 & 0.40429 & -0.01630 & -0.06927 \\*
 &  &  & TiRex & 0.43587 & +0.02718 & \underline{0.45049} & 0.43903 & -0.01198 & \underline{0.05870} \\*
 &  &  & Chronos-2 & 0.42886 & +0.02017 & \textbf{0.48003} & \textbf{0.44046} & \underline{-0.01108} & 0.04723 \\*
 &  &  & MoE & \textbf{0.44410} & \textbf{+0.03541} & 0.44265 & \underline{0.44014} & -0.01135 & 0.04967 \\
\midrule
\multirow{5}{*}{$(780,7)$} & \multirow{5}{*}{Entropy} & \multirow{5}{*}{0.37931} & CNN-LSTM-ResNet & \underline{0.44991} & \underline{+0.07060} & 0.44661 & \textbf{0.43145} & \textbf{-0.00661} & \underline{0.09965} \\*
 &  &  & CNN-Transformer & 0.39298 & +0.01367 & 0.38713 & 0.38397 & -0.01924 & -0.05562 \\*
 &  &  & TiRex & 0.37380 & -0.00551 & 0.34160 & 0.34872 & -0.02050 & -0.04582 \\*
 &  &  & Chronos-2 & 0.39435 & +0.01504 & \textbf{0.49684} & 0.39518 & -0.01517 & -0.00472 \\*
 &  &  & MoE & \textbf{0.45055} & \textbf{+0.07124} & \underline{0.44687} & \underline{0.43120} & \underline{-0.00833} & \textbf{0.10151} \\
\midrule
\multirow{5}{*}{$(780,7)$} & \multirow{5}{*}{MACD} & \multirow{5}{*}{0.34120} & CNN-LSTM-ResNet & 0.37546 & +0.03426 & 0.37124 & 0.36359 & \underline{-0.01784} & \textbf{0.10934} \\*
 &  &  & CNN-Transformer & \underline{0.38473} & \underline{+0.04353} & 0.38106 & \underline{0.37492} & \textbf{-0.01735} & -0.01111 \\*
 &  &  & TiRex & 0.36468 & +0.02348 & 0.36508 & 0.35952 & -0.02084 & \underline{0.02671} \\*
 &  &  & Chronos-2 & 0.33789 & -0.00331 & \textbf{0.45668} & 0.33470 & -0.02459 & -0.06643 \\*
 &  &  & MoE & \textbf{0.40769} & \textbf{+0.06649} & \underline{0.40517} & \textbf{0.39127} & -0.02070 & 0.01968 \\
\midrule
\multirow{5}{*}{$(780,7)$} & \multirow{5}{*}{RSI} & \multirow{5}{*}{0.46256} & CNN-LSTM-ResNet & 0.50583 & +0.04327 & 0.50488 & 0.50024 & -0.00078 & \textbf{0.11167} \\*
 &  &  & CNN-Transformer & \underline{0.52027} & \underline{+0.05771} & 0.51902 & \underline{0.51344} & 0.00146 & 0.07991 \\*
 &  &  & TiRex & 0.47949 & +0.01693 & 0.49137 & 0.48294 & 0.00058 & 0.05021 \\*
 &  &  & Chronos-2 & 0.49445 & +0.03189 & \textbf{0.54889} & 0.50634 & \underline{0.00296} & \underline{0.10716} \\*
 &  &  & MoE & \textbf{0.53129} & \textbf{+0.06873} & \underline{0.53057} & \textbf{0.52353} & \textbf{0.00307} & 0.09475 \\
\bottomrule
\end{tabular}%
}
\endgroup
\end{table*}

\end{document}